\documentclass[11pt,a4paper]{amsart}
\usepackage[foot]{amsaddr}
\usepackage[T1]{fontenc}
\usepackage{amsmath,amssymb,mathtools,booktabs,enumitem}
\usepackage[tt=false]{libertine}

\usepackage{newtxmath}
\usepackage{microtype}
\usepackage[margin=1in]{geometry}
\usepackage[linesnumbered,ruled,vlined]{algorithm2e}
\SetKwProg{Proc}{Function}{:}{}
\SetKwInput{KwOracle}{Oracle access}
\SetKwInput{KwGlobal}{Global variables}
\SetAlFnt{\small}
\SetAlCapFnt{\small}
\SetAlCapNameFnt{\small}
\SetAlgoSkip{medskip}
\usepackage[section]{placeins}
\usepackage{xcolor}
\definecolor{linkblue}{RGB}{20,55,142}
\usepackage[colorlinks,allcolors=linkblue]{hyperref}
\usepackage[numbers]{natbib}
\hypersetup{pdftitle={Exact Local Sampling from Coupling Independence},
  pdfauthor={Hongyang Liu, Chunyang Wang, Yitong Yin, Can Zhou},bookmarksnumbered=true}
\newtheorem{theorem}{Theorem}[section]
\newtheorem{lemma}[theorem]{Lemma}

\newtheorem{proposition}[theorem]{Proposition}

\theoremstyle{definition}\newtheorem{definition}[theorem]{Definition}
\theoremstyle{remark}\newtheorem{remark}[theorem]{Remark}
\newcommand{\E}{\mathbb E}\newcommand{\TV}{d_{\mathrm{TV}}}

\newcommand{\one}{\mathbf1}
\newcommand{\defeq}{\triangleq}
\setlist{leftmargin=*,topsep=4pt,itemsep=2pt}
\makeatletter
\renewcommand{\paragraph}{\@startsection{paragraph}{4}{\z@}{0.65\baselineskip plus 2pt minus 2pt}{-0.5em}{\normalfont\bfseries}}
\makeatother
\title[Exact Local Sampling from Coupling Independence]
 {Exact Local Sampling from Coupling Independence}
\author{Hongyang Liu, Chunyang Wang, Yitong Yin, Can Zhou}
\address[Hongyang Liu]
{The University of Hong Kong, Hong Kong, China.
\textnormal{Email: \texttt{liuhy99@hku.hk}}}
\address[Chunyang Wang]
{National Institute of Informatics, Tokyo, Japan.
\textnormal{Email: \texttt{c\_wang@nii.ac.jp}}}
\address[Yitong Yin, Can Zhou]
{\raggedright School of Computer Science, State Key Laboratory for Novel Software
Technology, New Cornerstone Science Laboratory, Nanjing University,
Nanjing, China.\newline
\textnormal{Email: \texttt{yinyt@nju.edu.cn, bzy.cirno@smail.nju.edu.cn}}}
\begin{document}
\raggedbottom
\begin{abstract}
We give an exact local sampler for general spin systems satisfying
coupling independence.
With a fixed number of spin states, a bounded coupling-independence
constant, and a uniform positive lower bound on conditional marginals,
the sampler generates a specified spin under any pinning in expected
work polynomial in the maximum degree $\Delta$ and the local encoding
length, independently of the number of vertices.
The algorithm combines local predictions with recursive corrections,
using coupling independence to control the expected number of corrections
without requiring access to a coupling.

Specialized implementations of the same framework yield degree-independent
expected work per queried spin for the hard-core and Ising models.
For the hard-core model at uniform activity, the expected cost is
$O_{{\delta}}(1)$ throughout the tree-uniqueness regime with slack ${\delta}$.
For the Ising model with uniform interaction strength, the same bound
holds throughout the zero-field tree-uniqueness regime with slack
${\delta}$, uniformly over external fields, assuming unit-cost uniform
access to indexed neighbors.
Both bounds hold uniformly for arbitrarily large maximum degree and
require no uniform marginal lower bound; costs are measured in graph
and basic scalar operations.

For matchings at any fixed positive rational activity $\lambda$, we
answer $k$ edge queries online with the exact joint conditional distribution,
without preprocessing, in expected work
\[
k\exp\!\left(
  \frac{(\log\Delta)^2}{8\log 2}
  +O_\lambda(\log\Delta\log\log\Delta)
\right)
\qquad (\Delta\to\infty).
\]
The leading constant in the exponent is optimal, even for
constant-accuracy sampling of a single edge on a tree.
\end{abstract}
\hypersetup{pageanchor=false}
\maketitle
\pagenumbering{roman}
\thispagestyle{empty}
\clearpage
\setcounter{tocdepth}{2}
\hypersetup{bookmarksdepth=2,bookmarksopen=true,bookmarksopenlevel=2}
\begingroup
\small
\makeatletter
\def\l@section{\@tocline{1}{4pt}{1pc}{}{\bfseries}}
\def\l@subsection{\@tocline{2}{0pt}{3pc}{3pc}{}}
\makeatother
\tableofcontents
\endgroup
\thispagestyle{empty}
\clearpage
\hypersetup{pageanchor=true}
\pagenumbering{arabic}

\section{Introduction}\label{sec:intro}

Suppose that we want to know whether a given vertex belongs to a
random independent set, or whether a given edge belongs to a random
matching. One can sample the entire independent set or matching and
inspect the desired coordinate. Even a linear-time algorithm for this
task may be too expensive if we only ask for a few coordinates of a
large graph.

In \emph{local sampling}~\cite{bry,aj,fgwwy,lwy}, we are given
access to the graph through local queries, with no preprocessing.
Given a set $\Lambda$ of vertices, we seek an exact joint sample
of their spins, with expected work proportional to $|\Lambda|$ and
a cost per queried spin independent of the graph size. Taking
$\Lambda$ to be the whole vertex set recovers perfect sampling.
We also allow an arbitrary feasible partial assignment of the
other spins, accessible one vertex at a time. Since each sampled
spin can be added to the partial assignment before sampling the
next, it suffices to sample from the conditional marginal at a
single vertex.

Even when all interactions are local, this marginal may depend
on spins prescribed arbitrarily far away. The strength of this
dependence has a direct computational meaning. If changing one
prescribed spin changes the probability of some outcome at the
queried vertex by $\varepsilon$, then any exact sampler must
inspect that spin with probability at least $\varepsilon$, since
until it does so the two inputs are indistinguishable. Summing
these influences over the prescribed spins gives a lower bound
on the expected work of any local sampler. This observation
suggests a broader question.

\begin{center}
\emph{What determines the computational cost of generating one
coordinate of a Gibbs distribution?}
\end{center}

Our aim is to identify the properties of the distribution that
allow this cost to be bounded independently of the graph size and
to determine the optimal dependence on the maximum degree $\Delta$.
We call a sampler \emph{locally efficient} if its expected work per
query is independent of the graph size and polynomial in $\Delta$
and the local encoding length. In particular, we ask when local
efficiency is achievable and when the dependence on $\Delta$ can
be eliminated altogether.

Existing approaches relate this cost to different properties of
the system. The recursive sampler of Anand and Jerrum~\cite{aj}
exploits spatial mixing when the influence of a distant boundary
decays sufficiently fast compared with the growth of the boundary.
Another approach is to trace the updates of a Markov chain backwards
from the queried vertex~\cite{fgwwy,lwy}. Here the cost depends on
how many earlier spins must be inspected to determine the outcome
of each update.

We seek conditions for efficient local sampling stated directly in
terms of the Gibbs distribution and applicable to graphs of arbitrary
growth. Our starting point is \emph{coupling independence} (CI),
introduced by Chen and Zhang~\cite{cz} for two-state systems.
This condition has proved useful for approximate counting and
for the analysis of mixing times~\cite{cfgzz,cf}. Informally, if we
change one prescribed spin, there is a coupling of the two conditional
distributions in which only a bounded expected number of spins
disagree. Thus CI bounds the aggregate effect of a change at one
vertex, however rapidly its neighborhoods grow. It makes no reference
to a particular update rule. We ask to what extent the existence of
such couplings can be exploited for local sampling without access
to the couplings themselves.

\subsection{Our Results}\label{sec:results}
We show that bounded coupling independence and marginal
boundedness suffice for locally efficient exact sampling.
For pairwise spin systems with a fixed alphabet and fixed bounds
in these two distributional assumptions, the expected work per
queried spin is polynomial in the maximum degree and the encoding
length of the weights, independently of the graph size.
The algorithm requires no access to the couplings witnessing
coupling independence.

For global sampling, these two conditions are known to imply
rapid mixing of Glauber dynamics on bounded-degree graphs.
Indeed, bounded CI implies spectral independence~\cite{cz,cf},
a notion introduced by Anari, Liu, and Oveis Gharan~\cite{alo}.
Chen, Liu, and Vigoda~\cite[Definition~1.9 and Theorem~1.12]{clv}
showed that spectral independence and marginal boundedness give
$O(n\log n)$ mixing of Glauber dynamics on bounded-degree graphs
with positive weights and fixed parameters.

\paragraph{Spin systems and pinnings.}
Let $q\ge2$ be an integer. A \emph{$q$-spin system}
on a finite simple graph $G=(V,E)$ assigns a site
weight $w_v\in\mathbb R_{\ge0}^q$ to each vertex and an interaction
matrix $A_e=A_{uv}\in\mathbb R_{\ge0}^{q\times q}$ to each edge $e=uv$.
Write $n=|V|$, $N(v)$ for the neighbors of $v$, and
$\deg(v)=|N(v)|\le\Delta$, where $\Delta\ge1$.
A \emph{configuration} $x$ assigns a \emph{spin}
$x_v\in[q]=\{1,\ldots,q\}$ to each vertex. Its Gibbs probability is
\begin{equation}\label{eq:gibbs}
  \mu(x)\defeq Z^{-1}\prod_{v\in V}w_v(x_v)\prod_{e=uv\in
E}A_{uv}(x_u,x_v),
  \qquad x\in[q]^V .
\end{equation}
Here $Z>0$ is the normalizing constant. We allow
asymmetric interactions and set $A_{vu}=A_{uv}^{\top}$.
For $\Lambda\subseteq V$, write $\mu_\Lambda$
for the marginal of $\mu$ on $\Lambda$. A \emph{pinning}
is a partial configuration $\tau\in[q]^S$ on a set $S\subseteq V$,
identified with its set of \emph{pins} $(v,\tau(v))$. The vertices of $S$ are
\emph{pinned}, those of $V\setminus S$ are \emph{free}, and $\tau$ is
\emph{feasible} if $\mu_S(\tau)>0$. Write $\mu^\tau$ for the conditional
distribution, $\mu_\Lambda^\tau$ for its marginal on $\Lambda$, $\mu_v^\tau$
at a single vertex $v$, and $\mu^{\tau,v=c}\defeq\mu^{\tau\cup\{(v,c)\}}$ for a
free vertex $v$ and $c$ with $\mu_v^\tau(c)>0$. Write TV for total
variation distance (Section~\ref{sec:notation} collects further
notation).

\paragraph{Probe model and work.}
The algorithm knows $n$, a degree bound $\Delta$,
and, in Theorem~\ref{thm:main}, rational bounds on $C$ and $b$
from Definition~\ref{def:ci}. In one \emph{probe} at $v$, it can
read $\deg(v)$, the $i$th neighbor of $v$ for a specified
$1\le i\le\deg(v)$, or one entry of $w_v$ or $A_{vu}$ for
a neighbor $u$. A pin probe at $v$
returns $\tau(v)$ if $v$ is pinned and \emph{free} otherwise.
The algorithm receives no list of pinned vertices.

\emph{Work} counts probes, word-RAM operations, random bits, and bit
operations of exact arithmetic. Write $L$ for the maximum bit length
of a numerator or denominator of a weight. Vertex names and indices
fit in $O(1)$ words. We charge one unit per dictionary operation.
Our sequence of operations is independent of the dictionary's
private randomness, so conditional on the sequence, the expected
total cost is linear in its length~\cite{dkm94}. For multiple
queries we retain the dictionary of pins and answers and bound
the total expected work.

For hard-core and Ising we are given the activity
$\lambda$ or $\beta$. Each probe, arithmetic operation on the
supplied parameters or probed weights, comparison, coin flip of
explicit bias, or draw of a uniform neighbor index counts as one
\emph{operation}. Our lower bounds count only probes.

\paragraph{General spin systems.}
The probe lower bound concerns the influence
of the other spins on $v$, whereas CI controls the influence
of $v$ on the other spins. To relate these two quantities by
Bayes' rule, we also use a lower bound on the conditional
spin probabilities.

\begin{definition}[Coupling independence and marginal boundedness]\label{def:ci}
\leavevmode
\begin{itemize}
\item The system is \emph{$C$-coupling independent} if, for every feasible
pinning $\tau$, free vertex $i$, and spins
$c\ne c'$ such that $\tau\cup\{(i,c)\}$ and $\tau\cup\{(i,c')\}$ are feasible,
\begin{equation}\label{eq:ci}
\min_{\substack{X\sim\mu^{\tau,i=c}\\Y\sim\mu^{\tau,i=c'}}}
       \E\bigl[|\{j\in V:X_j\ne Y_j\}|\bigr]\le C .
\end{equation}
\item The system is \emph{$b$-marginally bounded} if
$\mu_i^\tau(c)\ge b$ for every feasible pinning $\tau$, free
vertex $i$, and spin $c\in[q]$.
\end{itemize}
\end{definition}

The minimum in~\eqref{eq:ci} is over joint distributions of
$(X,Y)$ and counts the changed vertex $i$. For $b>0$,
$b$-marginal boundedness implies that all weights $w_i(c)$ and $A_{ij}(c,c')$
are strictly positive. Indeed, each spin is possible at an
unpinned vertex and each pair of spins is possible by pinning
one endpoint first.

\begin{theorem}[Exact local sampling from coupling independence]\label{thm:main}
Fix $q\ge2$, $C\ge1$, and $0<b\le1/q$. On spin
systems~\eqref{eq:gibbs} with rational weights satisfying
Definition~\ref{def:ci} with bounds $C,b$, there is a randomized
algorithm that, given any feasible pinning $\tau$ and vertex $v\in V$,
terminates almost surely and returns a spin of
distribution $\mu_v^\tau$ in expected work
$\operatorname{poly}_{q,C,b}(2+\Delta,1+L)$, independently of $n$.
\end{theorem}

Theorem~\ref{thm:main} requires neither local
uniformity nor a growth condition on the graph. The algorithm
never constructs the couplings in~\eqref{eq:ci}.

\paragraph{Hard-core and Ising.}
The framework behind Theorem~\ref{thm:main} gives
exact local samplers for the hard-core and Ising models throughout
the strict tree uniqueness regime, matching the parameter ranges
of the global mixing results~\cite{cfyzanti,cfyz,clv}.
Furthermore, with fixed slack $\delta$ below the threshold, we
can sample each spin in $O_\delta(1)$ expected operations,
independently of $\Delta$.

For $\lambda\ge0$, the \emph{hard-core distribution}
$\mu_\lambda$ on $\{0,1\}^V$ is given by~\eqref{eq:gibbs} with
$w_u(0)=1$, $w_u(1)=\lambda$, and $A_e(c,c')=1-cc'$.
Spin $1$ denotes occupation. Since an occupied vertex forces
its neighbors to be vacant, Theorem~\ref{thm:main} does not apply
directly. We handle forced spins separately and rescale the remaining
occupation probabilities to keep them bounded away from zero and one.

For $\Delta\ge3$, the Gibbs measure on
the infinite $\Delta$-regular tree is unique exactly when
$\lambda\le\lambda_c(\Delta)$~\cite{kelly}, where the
\emph{tree uniqueness threshold} is
\[
 \lambda_c(\Delta)=\frac{(\Delta-1)^{\Delta-1}}{(\Delta-2)^\Delta}
 \sim\frac{\mathrm e}{\Delta}\qquad(\Delta\to\infty).
\]

\begin{theorem}[Exact local sampling for hard-core below the tree uniqueness threshold]\label{thm:ci-hardcore}
Fix $\delta\in(0,1)$, $\Delta\ge3$, and
$0\le\lambda\le(1-\delta)\lambda_c(\Delta)$. There is a randomized
algorithm that, given a graph $G=(V,E)$ of maximum degree at most
$\Delta$, a feasible pinning $\tau$, and a vertex $v\in V$, terminates
almost surely and samples exactly from the conditional marginal
$(\mu_\lambda)_v^\tau$ in $O_\delta(1)$ expected operations.
\end{theorem}

For fixed $\Delta\ge3$ and $0<\lambda<\lambda_c(\Delta)$,
we can apply the reduction of Chen, Chen, Liu, and Zhang~\cite[Theorem~1.4]{cclz}
to Theorem~\ref{thm:ci-hardcore}. For $0<\varepsilon<1$, we can
estimate the partition function within a factor of $\mathrm e^\varepsilon$
with probability at least $3/4$ in expected time
$\widetilde O(n^{2-x}\varepsilon^{-2(1-x)})$,
where $x=x(\Delta,\lambda)\in(0,1)$. This extends their bound
for $\lambda<1/(\Delta-1)$ to the strict uniqueness regime.

For $\beta>0$, the \emph{Ising distribution}
$\mu_{\beta,w}$ on $\{\pm1\}^V$ is given by~\eqref{eq:gibbs} with
positive site weights $w_u(\pm1)$ and $A_e(c,c')=\beta$ for equal
spins and $1$ otherwise. The field is zero if $w_u(+1)=w_u(-1)$
at every vertex.

The same rescaling works for arbitrary external fields.
We reach the full strict uniqueness range of the zero-field model
on the $\Delta$-regular tree~\cite{ccyz},
$(\Delta-2)/\Delta<\beta<\Delta/(\Delta-2)$, answering the question of
Liu, Wang, and Yin~\cite[Section~6]{lwy}.

\begin{theorem}[Exact local sampling for Ising with arbitrary external fields]\label{thm:ci-ising}
Fix $\delta\in(0,1)$, $\Delta\ge3$, and an edge
activity $\beta$ satisfying
\[
 \frac{\Delta-2+\delta}{\Delta-\delta}\le \beta \le
 \frac{\Delta-\delta}{\Delta-2+\delta}.
\]
There is a randomized algorithm that, given a graph $G=(V,E)$
of maximum degree at most $\Delta$, arbitrary positive site weights $w$,
a feasible pinning $\tau$, and a vertex $v\in V$, terminates almost
surely and samples exactly from the conditional marginal
$(\mu_{\beta,w})_v^\tau$ in $O_\delta(1)$ expected operations.
\end{theorem}

\begin{remark}[Joint and perfect sampling]\label{rem:joint}
To sample the spins at $m$ distinct vertices,
we query them in order using independent randomness and add each
sampled spin to the pinning. Since Theorems~\ref{thm:main}--\ref{thm:ci-ising}
apply under every feasible pinning, each spin has the correct
conditional distribution given the preceding spins. The chain
rule gives the exact joint conditional distribution, and the total expected
cost is $O(m)$ times the single-site bound.

If $V=[n]$ or a list of $V$ is given, taking
$m=n$ gives a perfect sample in $n\operatorname{poly}_{q,C,b}(2+\Delta,1+L)$
expected work in the general case and $O_\delta(n)$ expected
operations for hard-core and Ising.
\end{remark}

\paragraph{Lower bounds for hard-core and Ising.}
Although Glauber dynamics still mixes in polynomial
time at the threshold~\cite{ccyz}, the cost of a single local sampling
query can grow with $n$: on some graphs the absolute influences on one
spin sum to $\Omega_\Delta(\sqrt n)$~\cite{ccyz,jly}, and the probe
argument above then gives the same lower bound even with TV error $1/n$.

\begin{theorem}[Probe lower bound at the tree uniqueness
threshold]\label{thm:critical}
Fix $\Delta\ge3$. For hard-core with $\lambda=\lambda_c(\Delta)$
and for zero-field Ising with
$\beta=(\Delta-2)/\Delta$ or $\beta=\Delta/(\Delta-2)$,
any algorithm that samples a specified spin within TV error
$1/n$ under every feasible pinning on graphs of maximum degree at most
$\Delta$ requires $\Omega_\Delta(\sqrt n)$ expected pin probes in
the worst case, even if the graph is known.
\end{theorem}

Remark~\ref{rem:no-pins} extends the bound to unpinned
inputs, counting graph probes for hard-core and probes to arbitrary positive
site weights for Ising.

\paragraph{Without marginal boundedness.}
The improvement for hard-core and Ising relies
on the form of their interactions. Under bounded CI alone,
the cost per spin can be superpolynomial in $\Delta$.

\begin{theorem}[Bounded CI without a marginal lower
bound]\label{thm:obstruction}
For every fixed $C_*>2$ there exists a family of $C_*$-coupling
independent zero-field two-state spin systems with $\Delta\to\infty$ and two fixed
rational interaction matrices with strictly positive entries, on which
sampling the spin at a specified vertex within TV error $1/10$
under every feasible pinning requires
$\exp(\Omega_{C_*}((\log\Delta)^2))$ expected pin probes in
the worst case, even if the graph, interaction matrices,
and pin locations are known.
\end{theorem}

\paragraph{Matchings.}
An \emph{edge query} asks whether a specified edge
belongs to a random matching. At fixed activity, even one query
on a tree can require quasipolynomially many probes in $\Delta$.
Our sampler for general graphs attains the same leading constant
in the exponent.

We draw a set $M$ of vertex-disjoint edges with
probability proportional to $\lambda^{|M|}$ for fixed $\lambda>0$.
This is the hard-core model on the line graph of $G$, where two
edges are adjacent if they share an endpoint. The line graph can
have maximum degree $2\Delta-2$, so Theorem~\ref{thm:ci-hardcore}
covers only $\lambda=O(1/\Delta)$ in general.

A pin prescribes whether an edge belongs to $M$.
We answer queries \emph{online} if we return each answer before
receiving the next query. Miao and Yin~\cite[Section~7]{my} ask
whether we can answer $k$ queries online with the exact joint
distribution under any feasible pinning in expected
$\widetilde O_\lambda(k)$ work, allowing polylogarithmic factors
in $n$ and no dependence on $\Delta$.

We consider this question without preprocessing.
A probe reads a degree, an indexed neighbor, or the pin on an edge
specified by its endpoints. Here $\Delta$ bounds the degree of $G$.
Let $\varepsilon_\lambda\defeq\lambda/(16(1+\lambda))$.

\begin{theorem}[Local sampling of matchings with sharp degree dependence]
\label{thm:mat-local}
Fix a rational activity $\lambda>0$. On every graph of maximum
degree at most $\Delta$, under any feasible pinning, one can answer
$k$ edge queries online with the exact joint distribution
in expected work
\[
 k\exp\left(
   \frac{(\log\Delta)^2}{8\log 2}
   +O_\lambda(\log\Delta\log\log\Delta)
 \right)
 \qquad(\Delta\to\infty).
\]

Conversely, any algorithm that samples a specified edge
indicator within TV error $\varepsilon_\lambda$ on every unpinned tree of
maximum degree at most $\Delta$, even given all vertex degrees, requires
\[
 \exp\left(
   \frac{(\log\Delta)^2}{8\log 2}
   -O_\lambda(\log\Delta\log\log\Delta)
 \right)
 \qquad(\Delta\to\infty)
\]
expected probes in the worst case.
\end{theorem}

Theorem~\ref{thm:mat-lower} gives the corresponding $k$-query
lower bound on forests with joint TV error
$\varepsilon_\lambda$. Even on bipartite graphs
with $O(\Delta)$ vertices, one query can require
$\Omega_\lambda(\Delta)$ probes (Section~\ref{sec:mat-lower}).
Without preprocessing, this rules out the bound
in~\cite{my} even allowing polylogarithmic factors in $n$.
For pinned inputs the lower bounds hold even when only the pin
values are unknown.

\subsection{Technical Overview}\label{sec:overview}

Sampling a single spin may require samples at many other vertices.
To avoid paying for every query, we couple trials with different
answers to the same query and skip the query whenever they agree
on the output; this controls the cost of correcting approximate
samples by the \emph{total sensitivity} to the answers. For
matchings, we instead correct the first step of a walk directly.

\paragraph{Exact sampling by residual correction (Algorithm~\ref{alg:ci-compiler}).}
As in~\cite{aj,fgwwy}, we choose a lower bound $f(c)$ on the
probability of each spin $c$. With $\gamma=1-\sum_c f(c)>0$,
we define the \emph{residual distribution} $\rho$ by
\[
 \underbrace{\mu_v^\sigma(c)}_{\text{\textsc{Draw} returns $c$}}
 =
 \underbrace{f(c)}_{\text{immediate return}}
 +
 \underbrace{\gamma\,\rho(c)}_{\text{return after correction}} .
\]
\textsc{Draw} first calls \textsc{Base}, which returns $c$ with
probability $f(c)$ and $\star$ with probability $\gamma$.
On $\star$, \textsc{Draw} calls \textsc{Correct} to sample from $\rho$.

Each trial of \textsc{Correct} calls \textsc{Propose}, which
samples from $\mu_v^\sigma$ and may call \textsc{Correct}
recursively. If the probability of proposing $c$ without recursion
exceeds $f(c)$ by a known positive amount, we can reject exactly
$f(c)$ of the mass using samples alone (Section~\ref{subsec:correction}). This leaves
$\gamma\rho(c)$, so the first accepted spin has distribution $\rho$.

Let $X$ count direct recursive calls in a trial. We keep the
expected number of such calls per correction uniformly below one,
\[
 \underbrace{1/\gamma}_{\text{expected trials per correction}}
 \quad\cdot\quad
 \underbrace{\E[X]}_{\text{expected calls per trial}} < 1 .
\]

\paragraph{Constructing the proposal (Algorithm~\ref{alg:ci-step}).}
We use two procedures, applied to spins under CI and marginal
boundedness and to auxiliary coins for hard-core and Ising.
\begin{itemize}
\item \textsc{Approximate} samples from $\hat\mu_v^\sigma$ close
to $\mu_v^\sigma$. Using independent samples and a division test,
\textsc{Base} subtracts the same mass from each spin to make $\rho$
nearly uniform.
\item \textsc{Reduce} samples from $\mu_v^\sigma$ if each query
$(u,\tau)$ receives a sample from $\mu_u^\tau$ given earlier answers.
\end{itemize}

Answering each query by \textsc{Base} and calling \textsc{Correct}
on every $\star$ would give exact answers. But $\E[X]/\gamma$
would equal the expected query count, which can exceed one.

\emph{At the first $\star$,} we run a row of independent trials
for each possible answer, pausing each trial at its next $\star$.
We line up equal outputs across rows and choose a column uniformly.
If all its trials finished with the same spin, we return it.
Otherwise a residual sample selects the row and we finish the
chosen trial if needed. Permuting a row preserves its output
distribution under a uniform choice.

\emph{Total sensitivity.} Each answer gives an output distribution
with exact samples thereafter. The sensitivity of this query is the
minimum disagreement probability in a coupling of these distributions.
The expected sum over an exact run bounds $\E[X]/\gamma$ up to
errors from using finitely many trials and pausing some of them
(Section~\ref{subsec:reductions}).

\paragraph{General spin systems (Section~\ref{sec:general-ci}).}
CI and marginal boundedness give both procedures through the
\emph{same reversible updates}. Each round keeps some spins and
jointly resamples the rest.
\begin{itemize}
\item \textsc{Approximate} starts all free spins at $q$. As the
updates lose dependence on the initial spins, the marginal at $v$
approaches $\mu_v^\sigma$.
\item \textsc{Reduce} queries a sphere around $v$ in random order,
then its interior, conditioning on earlier answers. Keeping the
sphere fixed preserves the correct interior distribution while the
updates reduce sensitivity to the interior answers.
\end{itemize}

Bayes' rule and marginal boundedness relate the sensitivity of
a sphere query to the influence of $v$ on the queried vertex.
CI bounds the total influence on the remaining sphere by a power
of the probability that a walk from $v$ stops there. This probability
decays exponentially in the radius. When a random fraction $t$
of the sphere remains, the expected stopping probability also
drops by a factor $t$, allowing us to sum over the queries.

\paragraph{Evaluating one update (Appendix~\ref{sec:finiteblind})}
To evaluate $O(\log\Delta)$ rounds of these updates, we trace them
backwards~\cite{fgwwy}. To keep the expected work polynomial, each
spin should require only $O(1)$ spins from the preceding round in
expectation.

We choose a random interval of interaction strengths. We fix the
spins at vertices with large total strength in this interval and
remove the remaining edges in it. To preserve the distribution
we also fix the endpoints of a random subset of the removed edges.
The subgraph of stronger edges has bounded maximum degree. For the
weaker edges, CI bounds the field variance by a constant times the
largest strength.

\emph{Approximating weak fields.} On a sparse random set of free
vertices, rejection sampling takes few queries on average. We
increase the density in stages, each time keeping a random fraction
of the spins and resampling the rest with the preceding sampler.

Let $Y$ denote the spin indicators, $m=\E[Y]$, and $\hat m$ the
resulting approximate means. On a ball of strong edges we replace
exterior indicators in the weak fields by $\hat m$. At a fixed
reference boundary the linear response of the center marginal
to the field error is $\Gamma(Y-\hat m)$ for a matrix $\Gamma$.
Subtracting it leaves a remainder $g$ that we can estimate with
small sensitivity to the spins read. Averaging gives
\[
 (I-\Gamma)(m-\hat m)=\E[g]-\hat m .
\]
A row of $\Gamma$ can have absolute sum above one, making direct
recursion too expensive. The CI bound on the covariances of spin
indicators gives bounded absolute row sums for $(I-\Gamma)^{-1}$.

\emph{Interpolation through random pinnings.} In each round every
free vertex has a small probability of being pinned, until
eventually little weak interaction remains between free vertices;
at that point $I+\Gamma$ approximates the inverse, since every term
in the error $\Gamma^2$ uses such an interaction. Working backwards,
we average the approximate inverses from the next round. Because
each row of $I-\Gamma$ changes little on average, a single Newton
step squaring the error suffices to maintain accuracy.

\emph{Cancellation.} This gives an approximate inverse $\Pi$. The
recursion now has coefficient matrix $I-\Pi(I-\Gamma)$ with small
absolute row sums. We first draw the endpoint of a path, read the
spins needed there, and only then draw the weight conditional on the
endpoint. Thus weights of opposite signs cancel in the conditional
mean before we bound the sensitivity.

\paragraph{Hard-core and Ising (Section~\ref{sec:ci-native-binary}).}
Whenever both spins are possible, we factor one probability into a
known probability and the bias of a coin with both outcomes
bounded away from zero. Only this coin needs \textsc{Draw}.
In hard-core we scan neighbors only on heads of a coin of bias
$O(\lambda)=O(1/\Delta)$. In Ising we generate the indices of the selected neighbors
directly, each present with probability $O(1/\Delta)$.

On Weitz's self-avoiding-walk tree~\cite{weitz}, \textsc{Reduce}
queries coins at the leaves. With fixed slack below tree
uniqueness, the sum of the absolute derivatives of the root
bias with respect to the leaf biases decays exponentially with
depth. All occurrences of a leaf affect the root in the same
direction, so at the correct biases this sum equals the total
sensitivity. Integrating as the biases move to $1/2$ gives
\textsc{Approximate}, which runs the same recursion deeper
with fair leaf coins.

\paragraph{Sampling matchings (Section~\ref{sec:mat}).}
To test edge $vw$, \textsc{SampleEdge} samples the partner of
$v$. Relative to leaving $v$ unmatched, choosing $w$ has weight
$\lambda$ times its unmatched probability in $G-v$.

We correct \emph{one step of a walk} on the path tree~\cite{godsil1981,bgknt}.
The walk has a parameter $0<\rho<1$ and proposes a child together
with a bit string. Each proposal has a value $V$ such that
dividing its probability by $V$ and summing over strings gives
the same total for each child. For a child of unmatched weight
$m$, we obtain a bit $B$ with $\E[\rho^B]=m/V$. Accepting with
probability $\rho^B$ gives the desired relative weights. Passing
$1-B$ to the parent preserves this identity since $\rho^B\rho^{1-B}=\rho$.

We quadruple the activity from order $1/\Delta$ to $\lambda$,
then refine the walk at fixed activity until the expected number
of retries is smaller than the probability of accepting the leaf
for the unmatched choice. Each refinement appends one bit. A scaled
ratio of the values for the two bits increases in expectation to
one at a leaf. At quadrupling $j$ the expected calls per step to
the preceding walk are bounded by $2^j$ times the expected increase
up to polylogarithmic factors. Summing along the walk and multiplying
over $j$ gives the leading term in Theorem~\ref{thm:mat-local}.

\paragraph{Lower bounds (Section~\ref{sec:barriers}).}
On a tree of cliques, many disjoint sets of leaf pins can each
change the root marginal by a constant even under bounded coupling
independence. At the tree uniqueness threshold,
the absolute effects of individual pins already sum to
$\Omega_\Delta(\sqrt n)$ on suitable graphs~\cite{ccyz,jly}.

\paragraph{The matching lower bound (Section~\ref{sec:mat-lower}).}
We hide a bit in \emph{correlations among the leaves} of a tree.
Each leaf bit is fair under either encoding, yet the probability
of a specified edge differs by a constant.

Two players alternate moves down a tree of depth $2m$. Each
even-depth internal vertex has an independent fair sign $G$.
For two successive moves $i,j$, the increment is $G\chi(i)$ in
encoding $1$ and $G\chi(i)\chi(j)$ in encoding $0$, where $\chi$
assigns each sign to half the moves. Thus the first player for
$1$, or the second for $0$, makes the sum a simple random walk
by moving uniformly.

At each leaf the log odds of bit $1$ are proportional to the
sum along its path. The walk rarely ends near zero. With high
probability over the leaf bits, the uniform player reaches the
encoded bit with probability at least $1/2-o(1)$ even against
an opponent who knows all the bits.

We replace each leaf by an independent tree encoding its bit,
halving the depth at each stage. At each final leaf the bit
chooses which endpoint of an edge to join to the parent and
which to an extra leaf. One endpoint has many pendant neighbors.
Swapping these attachments preserves every vertex degree.

In the matching recursion a lower bound on the average unmatched
probability of the children gives an upper bound at the parent,
and upper bounds on all children give a lower bound. Applying
these bounds on alternate turns, we find that with high probability
the root has unmatched probability $o(1/\sqrt\Delta)$ for bit $1$
and $\omega(1/\sqrt\Delta)$ for bit $0$. Joining
$\lfloor\sqrt\Delta\rfloor$ identical copies to a common vertex
gives a constant gap for its pendant edge.

\emph{Adaptive queries.} A query of precision $x\in[0,1]$ returns
the correct bit with probability $(1+x)/2$ and costs $x^2$~\cite{bb}.
Before each query we couple the two prior sign distributions.
At each even-depth ancestor, equal signs match the increments
where $\chi(j)=1$ and opposite signs match the rest. We choose
between them in proportion to the costs in the two groups, including
the new query. The groups containing the queried leaf are nested.
Hence many expected mismatches are possible only for a query of
small cost relative to the total so far.

Changing the coupling matters most when earlier answers reveal a
sign. Given the other signs, its conditional mean is a martingale.
The choice of leaf probabilities limits the change in this mean
to $O(x(\log\Delta)^2/\sqrt m)$ per query. The more we spend
below a vertex, the better we may know its sign, but the less
the next query changes the proportions.

For up to $\lceil\exp((\log\Delta)^2/4)\rceil$ queries, the squared
Hellinger distance between the transcript distributions is
$O((\log\Delta)^8/m)$ times the expected cost averaged over
the two encodings (Appendix~\ref{app:mat-block}). Adapting
Ben-David and Blais~\cite{bb}, we simulate leaf queries exactly by
querying the encoded bit at this fraction of the expected cost
\emph{on each input}.
Starting at depth of order $\sqrt\Delta/(\log\Delta)^2$,
we multiply the cost ratios over all stages to obtain the
exponent $(\log\Delta)^2/(8\log 2)$.

\subsection{Related Work}\label{sec:related}

\paragraph{Local access.}
Local computation algorithms~\cite{rtvx} answer queries consistently
with a single global solution, and local access to random
objects~\cite{ggn,bry} further prescribes the underlying distribution.
Whereas Liu, Wang, and Yin~\cite{lwy} maintain consistency across
queries via public random bits, we instead condition directly on
earlier answers.

In the distributed \textsc{Local} model, Feng and Yin~\cite{fy}
sample a full hard-core configuration in $O(\log^3 n)$ rounds
at fixed $\Delta\ge3$ and $\lambda<\lambda_c(\Delta)$.
Failure is locally detectable and the output is exact conditional
on success. Above this threshold, Feng, Sun, and Yin~\cite{fsy}
exhibited graphs requiring $\Omega(\operatorname{diam}(G))$ rounds
even for sufficiently small constant TV error.

\paragraph{Local sampling.}
Anand and Jerrum~\cite{aj} sample a spin using the mass common
to all pinnings of a surrounding sphere, sampling the sphere
recursively only on failure. Exponential strong spatial mixing
and subexponential graph growth give constant expected time per spin.

Feng et al.~\cite{fgwwy} trace Glauber updates backwards.
At a vertex of degree $\Delta$, an update reads no neighbors
when it uses the mass common to all neighborhood configurations
and all $\Delta$ otherwise. It reads fewer than one on average
if the common mass exceeds $1-1/\Delta$. In zero-field Ising,
the remaining mass is $|\beta^\Delta-1|/(\beta^\Delta+1)$, so
this \emph{local uniformity} condition requires $|\beta-1|=O(\Delta^{-2})$.
Liu, Wang, and Yin~\cite{lwy} went beyond it using rejection sampling
for soft constraints and adaptive coupling for proper $q$-colorings
with $q\ge65\Delta$.

\paragraph{Counting and inference.}
For fixed relative error, the standard reduction from counting
to sampling~\cite{jvv} can use quadratically many marginal
samples~\cite{cclz}. Anand et al.~\cite{affgw} achieved subquadratic
time for hard-core when $\lambda<1/(\Delta^{1/2+c}(\Delta-1))$
for fixed $c>0$. Chen et al.~\cite{cclz} reduced subquadratic
counting to perfect marginal sampling in constant expected time for
antiferromagnetic two-state spin systems with fixed parameters and
strict uniqueness at every degree up to a fixed $\Delta$.

Derandomizing local samplers gives deterministic approximation schemes
for counting independent sets in hypergraphs~\cite{fgwwy}, solutions
to constraint satisfaction problems in a Lov\'asz local lemma
regime~\cite{hwysampling,hwycounting}, and sink-free orientations~\cite{afgww}.
Other applications include local inference~\cite{lwy} and learning
$\mathsf{AC}^0$ under the hard-core model at low activity and the
Ising model with weak interactions~\cite{fyyz}. For matchings,
Lelarge and Zhou~\cite{lz} bounded the probe complexity of estimating
a vertex's unmatched probability.

\paragraph{Coupling independence.}
Chen and Feng~\cite{cf} used CI to compare Glauber relaxation
times at unbounded degree. Shao and Shi~\cite{ss} used CI to
prove zero-freeness near $[0,1]$ for the antiferromagnetic Potts
model at fixed $\Delta\ge2$ and $q\ge11\Delta/6$.

Chen et al.~\cite{cfgzz} proved exponential decay of total
influence under CI. For fixed $q$ and bounded degree, they gave a
deterministic approximation scheme for the partition function of
\emph{permissive} systems with bounded CI and a uniform lower bound
on nonzero marginals. They allow every partial assignment, omitting
factors involving only assigned vertices. Permissivity means that
the remaining total weight is always positive.

\paragraph{Perfect sampling.}
For ferromagnetic Ising with fixed $\Delta\ge3$ and fixed
$1<\beta<\Delta/(\Delta-2)$, the monotone coupling of Mossel and
Sly~\cite{ms} gives $O(n\log n)$ expected updates for coupling from
the past~\cite{pw}. Feng, Guo, and Yin~\cite{fgy} obtained linear
expected time for permissive systems under exponential strong
spatial mixing and subexponential graph growth.

G\"obel et al.~\cite[Observation~4 and Algorithm~1]{glmp} correct
approximate samples by computing probabilities under both distributions.
For antiferromagnetic two-state spin systems with fixed parameters
and strict uniqueness at every degree up to a fixed $\Delta$, they
obtain $O(n^2)$ expected time~\cite[Corollary~20]{glmp}. Our
correction uses samples and a Bernoulli factory for division,
also used for colorings~\cite{lwy}.

\section{Preliminaries}\label{sec:prelim}

In this section, we collect notation, couplings, and recursion tools
for bounding expected work (Section~\ref{sec:notation}), together with
exact sampling primitives for rational coins, Poisson draws, and
Bernoulli factories for division (Section~\ref{sec:counts}).

\subsection{Notation, Couplings, and Recursion}\label{sec:notation}
We write $[m]\defeq\{1,\ldots,m\}$, $\one_A$ for
the indicator of $A$, and $\operatorname{Ber}(p)$ for the Bernoulli
distribution of mean $p$. Degree bounds $\Delta$ are integers.
We use natural logarithms unless specified otherwise. Subscripts
on asymptotic bounds indicate the parameters on which constants
and polynomial degrees may depend, and $\widetilde O$ hides
polylogarithmic factors.

We write $x_S$ for the restriction of $x$ to $S$, $x_{-i}$ for
$x$ with $i$ removed, and $\operatorname{dom}(\tau)$ for the set
pinned by $\tau$. We say $\sigma$ \emph{extends} $\tau$ if
$\tau\subseteq\sigma$. To \emph{absorb} a feasible pinning $\tau$ on $S$,
we delete $S$ and multiply each remaining site weight $w_u$ by
$\prod_{v\in N(u)\cap S}A_{uv}(\cdot,\tau(v))$. The resulting
distribution is $\mu_{V\setminus S}^\tau$.

When sampling multiple vertices sequentially, storing each sampled
spin as a pin gives exact joint samples even for adaptively chosen
vertices, by the chain rule (Remark~\ref{rem:joint}). We use the
dictionary of Section~\ref{sec:results} and undo temporary pins in
reverse order on return.

A \emph{coupling} of $P,P'$ is a joint distribution of
$X\sim P,Y\sim P'$. On a finite set, $\TV(P,P')\defeq\frac12\sum_y|P(y)-P'(y)|$
is the minimum of $\Pr[X\ne Y]$ over all couplings~\cite[Proposition~4.7
and Remark~4.8]{lp17}.

\paragraph{Expected work.}
Calls use independent randomness unless specified otherwise.
We use the following form of Wald's identity~\cite{wald1944}
(see also~\cite[Exercise~6.7]{lp17}). Suppose we decide whether to
make call $j$ before drawing its random bits. If its conditional
expected cost given all information available then is at most $m$,
the expected cost of $N$ calls is at most $m\E[N]$. Indeed, call
$j$ contributes at most $m\Pr[N\ge j]$ in expectation, even if its
cost and its answer are dependent.

\paragraph{Implementing an oracle by recursion.}
We use the local correctness argument of Huber~\cite[Theorem~1]{huberlocal}.
Suppose a procedure samples the target distribution on every input
when its oracle draws an independent sample for each requested input.
Suppose further that, uniformly over inputs, it makes at most
$\alpha<1$ queries in expectation and uses at most $W$ expected
work outside the oracle. Answering every query by a recursive call
then gives an exact sample in at most $W/(1-\alpha)$ expected work.

To see this, answer calls at depth $t$ by the exact oracle
at zero cost. The resulting procedure is exact for $t=0$.
If it is exact for $t$, then at depth limit $t+1$ each child
returns the prescribed distribution given the earlier calls.
Thus the parent sees the same answers as with the exact oracle.

By induction, the expected number of calls reaching the oracle
is at most $\alpha^t$, and the expected work is at most
$W/(1-\alpha)$. Indeed, at $t=0$ there is one oracle call and
no work. At $t+1$ we sum the bounds for the children as above.
There are at most $\alpha$ children in expectation, giving
$\alpha\cdot\alpha^t$ oracle calls and at most
$W+\alpha W/(1-\alpha)=W/(1-\alpha)$ work in expectation.

Using the same random bits, the unrestricted run agrees with the
depth-$t$ run up to the first call at depth $t$, which occurs with
probability at most $\alpha^t$. Since each depth-$t$ run terminates
almost surely, the unrestricted run terminates almost surely and has
TV error at most $\alpha^t$ for every $t$. Moreover, its work before
the first call at depth $t$ is at most the total work of the depth-$t$
run and increases to the full work as $t\to\infty$, so monotone
convergence gives the same expected work bound.

\subsection{Rational Coins and Bernoulli Factories}\label{sec:counts}
A \emph{$p$-coin} returns $1$ (heads) with probability
$p$, its \emph{bias}, and $0$ otherwise. We write $\textsc{Flip}(p)$
for one such draw.
We write $\operatorname{len}$ for binary length (at least one bit),
adding the lengths of numerator and denominator for nonintegral
rationals in lowest terms. For a known bias $m/n$, we repeatedly draw
$\lceil\log_2 n\rceil$ fair bits until the encoded integer is
below $n$ (zero if $n=1$). We return $1$ if this integer is below $m$.
Each attempt succeeds with probability at least $1/2$, giving
$O(\operatorname{len}(n))$ expected bit operations.

To sample proportionally to $d$ nonnegative
rational weights of at most $h$ bits each and positive sum, we
multiply by the product of the denominators. The resulting
integers and their sum have $O(dh)$ bits. We draw a uniform
integer below their sum as above and find its interval in the
cumulative sums. This takes $\operatorname{poly}(d,h)$ expected work.

\paragraph{Logarithms and Poisson draws.}
For $0<x\le2$, let $m$ count the tails before the first head
of independent $1/(1+x)$-coins. Flipping a $1/(m+1)$-coin gives
bias
\begin{equation}\label{eq:log-coin}
 \E\left[\frac1{m+1}\right]
 =\sum_{k\ge0}\frac{x^k}{(1+x)^{k+1}(k+1)}
 =\frac{\log(1+x)}x .
\end{equation}
Since $\Pr[m\ge k]\le(2/3)^k$, this takes a constant expected
number of flips.

To draw $Z\sim\mathrm{Pois}(1)$, we count the tails $m$ before the
first head of a fair coin and accept $m$ with probability $2^{m-1}/m!$,
restarting otherwise. For $m=0$ we use a fair coin. For $m\ge1$ we
require heads on independent $2/j$-coins for $2\le j\le m$. An attempt thus returns $m$ with probability $1/(4m!)$, which
normalizes to $\mathrm{Pois}(1)$. Each attempt costs constant expected
work by the geometric tail of $m$, and the acceptance probability
is $\mathrm e/4$. We add independent copies for integer means.

\paragraph{Bernoulli factories.}
A \emph{Bernoulli factory}~\cite{ko,pls}
uses coins of unknown biases to flip a coin whose bias is a
prescribed function of them. To \emph{compare} coins of biases
$p_1,p_2$ with $p_1+p_2>0$, we choose one uniformly and flip it, repeating both
steps until heads. The two ways to stop have probabilities $p_1/2,p_2/2$
per trial. Thus the first coin wins with
probability $p_1/(p_1+p_2)$ in $2/(p_1+p_2)$ expected flips.

Morina~\cite[Algorithm~9]{morina} gives a factory for division.
We adapt Huber's random walk~\cite{huber,huberlocal} to keep
the data produced by a successful flip, such as a sampled index.
\begin{lemma}[Division]\label{lem:division}
Given $f$- and $d$-coins with $d>0$ and a rational
$0<\kappa\le1-f/d$, we can flip an $(f/d)$-coin using
$O(1/(\kappa d))$ expected input flips and
$\operatorname{poly}(\operatorname{len}(\kappa))/(\kappa d)$
expected additional bit operations. If $f>0$, on success we
also return the data of an $f$-coin experiment given heads.
\end{lemma}
\begin{proof}
We construct a walk that hits zero with probability $f/d$.
We start at $i=1$ with $x=\kappa/2$ and keep $a\defeq1-\kappa/2$
fixed. Each stage has upper endpoint $m\defeq\lceil4/x\rceil$.
\begin{enumerate}
\item At $0<i<m$ we choose up or down with equal probability.
For down we flip a $(1-x)$-coin and an $f$-coin, and for up an
$a$-coin and a $d$-coin. We move one unit in the chosen
direction on two heads and stay at $i$ otherwise.
\item At $0$ we return $1$. At $m$ we flip $m$ independent
$(1-x)/(1-x/2)$-coins. Any tail gives output $0$. On all heads
we halve $x$ and continue from $i=m$ with the new upper endpoint.
\end{enumerate}

The drift is at least $(d-f)/4$ since
$ad-(1-x)f\ge d-f-\kappa d/2\ge(d-f)/2$. In any stage,
we stop at an endpoint or after $N$ steps. The expected displacement
is at least $(d-f)/4$ times the expected number of steps and
at most $m$. Thus the stage has finite mean duration. At $m$
the probability of continuing is at most
$\exp(-mx/2)\le\mathrm e^{-2}$, so the walk terminates almost surely.

To verify the probability of success, let
$r_x\defeq(1-x)f/(ad)<1$ (since $f/d\le1-\kappa<a$). We assign value $r_x^i$ to state
$(i,x)$, with $0^0=1$, and the returned bit to a terminal state.
The initial value is $f/d$. At an interior point the ratio of
down to up probabilities is $r_x$, so the expected changes
cancel. At the upper endpoint, the expected value after the test is
$((1-x)/(1-x/2))^m r_{x/2}^m=r_x^m$. The value thus remains
$f/d$ in expectation. It lies in $[0,1]$ and converges almost
surely to the returned bit, which therefore has mean $f/d$.
Only a downward step from $1$ gives output $1$. Given the past
and this step, the independent $f$-coin experiment is conditioned
only on heads. Averaging over the time of this step proves the
assertion about its outcome.

Let $P_s$ be the probability of hitting the upper endpoint
$m_s$ of stage $s\ge0$. This leads to failure with probability
at least $1-\mathrm e^{-2}$, so $P_0\le(1-f/d)/(1-\mathrm e^{-2})=(d-f)/((1-\mathrm e^{-2})d)$
and $P_{s+1}\le\mathrm e^{-2}P_s$. Counting zero for an unreached
stage, its expected displacement is at most $m_sP_s$, since
only an upper hit gives positive displacement. By the drift
bound, the factor $d-f$ cancels and stage $s$ takes at most
$4m_sP_s/(d-f)=O((2/\mathrm e^2)^s/(\kappa d))$ expected steps.
There are also at most $m_sP_s$ expected endpoint flips.
Summing gives both bounds, since each operation uses numbers
of $O(s+\operatorname{len}(\kappa))$ bits.
\end{proof}

\section{A General Framework for Exact Local Sampling}\label{sec:exactification}

In this section, we present the general framework for our local
sampler. \textsc{Draw} either returns a spin immediately or calls
\textsc{Correct} to sample from the remaining probability mass.
We give sufficient conditions for this correction to be efficient
and show how to meet them using approximate samples.

\subsection{Exact Sampling by Residual Correction}\label{subsec:correction}

Given a vertex $v$ and a feasible pinning $\sigma$, \textsc{Draw}
returns $\sigma(v)$ if $v$ is pinned. Otherwise we choose
$0\le f(c)\le\mu_v^\sigma(c)$ for each spin $c$ as in~\cite{aj,fgwwy}.
The unassigned mass $\gamma$ defines the \emph{residual distribution}
$\rho=\rho_v^\sigma$ by
\[
 \gamma\defeq1-\sum_{c\in[q]}f(c)>0,\qquad
 \mu_v^\sigma(c)=f(c)+\gamma\rho(c).
\]

We describe recursive calls by sampling oracles as in~\cite{fgwwy,lwy}.
A superscript specifies the oracle used by a procedure. Given
the caller's random bits and all earlier answers, a query $(u,\tau)$
returns a sample from the specified distribution at $(u,\tau)$.
The caller pays for forming the query and processing the answer.
For a family of coins, the input is the coin's index and the
target is a distribution on $\{0,1\}$. All the procedures below
apply with this substitution and with the pin test omitted.

\begin{definition}[Base draw and proposal]\label{def:residual}
At a free vertex $v$ under a feasible pinning $\sigma$ we use
the following two procedures.
\begin{itemize}
\item $\textsc{Base}(v,\sigma)$ returns each spin $c$ with
probability $f(c)$ and $\star\notin[q]$ with probability $\gamma$.
This \emph{base draw} uses no residual queries.
\item $\textsc{Propose}^{\mathcal O}(v,\sigma)$ makes $X$ queries
to a \emph{residual oracle} $\mathcal O$, which samples $\rho_u^\tau$
on input a free vertex $u$ and a feasible pinning $\tau$, and returns
a spin $Y$.
\end{itemize}
\end{definition}

Suppose $Y\sim\mu_v^\sigma$. To remove mass $f(c)$ we reject
only proposals of $c$ made without a residual query. If
$d(c)\defeq\Pr[Y=c,\,X=0]>f(c)$, the rejection probability
for such a proposal must be $f(c)/d(c)$.

We implement this test by Lemma~\ref{lem:division}.
An $f(c)$-coin tests whether an independent \textsc{Base} returns
$c$. A $d(c)$-coin runs an independent \textsc{Propose}, stopping
with $0$ at its first residual query, before answering it.
If there is no query, it tests whether the output is $c$.
Thus the test itself uses no residual queries.
Algorithm~\ref{alg:ci-compiler} combines \textsc{Base}, \textsc{Propose},
and this rejection test to implement \textsc{Draw} and \textsc{Correct}.

\begin{algorithm}[htbp]
\caption{\textsc{Draw} and \textsc{Correct} for residual correction}\label{alg:ci-compiler}
\KwIn{A vertex $v$, a feasible pinning $\sigma$, and a common rational lower bound $\kappa>0$ on $d(c)-f(c)$ over all free inputs and spins.}
\KwOracle{\textsc{Base} and $\textsc{Propose}^{\mathcal O}$ of Definition~\ref{def:residual}. In \textsc{Propose}, each call to $\mathcal O$ invokes \textsc{Correct} on the queried input.}
\KwOut{A sample from $\mu_v^\sigma$ for \textsc{Draw}, or from $\rho_v^\sigma$ for \textsc{Correct} at a free vertex.}
\textbf{\textsc{Draw}$(v,\sigma)$}\par
\Indp
\lIf{$v\in\operatorname{dom}(\sigma)$}{\Return $\sigma(v)$}
$a\gets\textsc{Base}(v,\sigma)$\;
\lIf{$a\ne\star$}{\Return $a$}
\Return $\textsc{Correct}(v,\sigma)$\;
\Indm
\textbf{\textsc{Correct}$(v,\sigma)$}\par
\Indp
\While{true}{
 $c\gets\textsc{Propose}^{\textsc{Correct}}(v,\sigma)$, counting its $X$ residual queries\;
 \lIf{$X>0$}{\Return $c$}
 \lIf{$\textsc{Flip}(f(c)/d(c))=0$ by Lemma~\ref{lem:division} with gap $\kappa$}{\Return $c$}
}
\Indm
\end{algorithm}

\begin{theorem}[Residual correction]\label{thm:correction}
Suppose that at every free vertex under every feasible pinning,
\textsc{Base} and \textsc{Propose} with the residual oracle each
use at most $\mathsf W\ge1$ expected work outside the oracle.
Assume that for a common known rational $\kappa>0$,
\[
 Y\sim\mu_v^\sigma,\qquad
 \Pr[Y=c,\,X=0]-f(c)\ge\kappa\quad(c\in[q]),\qquad
 \E[X]\le(1-\kappa)\gamma .
\]
In Algorithm~\ref{alg:ci-compiler}, \textsc{Correct} samples
$\rho_v^\sigma$ and \textsc{Draw} samples $\mu_v^\sigma$ exactly.
Each uses $\mathsf W\kappa^{-3}\operatorname{poly}(\operatorname{len}(\kappa))$
expected work.
\end{theorem}

\begin{proof}[Proof of Theorem~\ref{thm:correction}]
We first answer all queries in \textsc{Correct} with the residual
oracle. In a trial the probability of proposing and rejecting $c$
is $d(c)f(c)/d(c)=f(c)$. The probability of accepting $c$ is
therefore $\mu_v^\sigma(c)-f(c)=\gamma\rho(c)$. The trials are
independent, so the first accepted spin has distribution $\rho$.
Only the accepted trial can make residual queries, so their expected
number in the whole call is
$\E[X\mid\text{acceptance}]=\E[X]/\gamma\le1-\kappa$.

We test spin $c$ with probability $d(c)$ per trial. Since
$1-f(c)/d(c)\ge d(c)-f(c)\ge\kappa$, Lemma~\ref{lem:division}
gives $O(1/(\kappa d(c)))$ expected input flips per test.
Averaging and summing over $c$ gives $O(q/\kappa)$ per trial.
Each flip costs $O(\mathsf W)$ in expectation, including undoing
any changes when we stop early. Since $\gamma\ge\sum_c(d(c)-f(c))\ge q\kappa$,
Wald's identity over flips and trials gives expected work at most
$\mathsf W\kappa^{-2}\operatorname{poly}(\operatorname{len}(\kappa))$
outside the oracle, including the bit operations for division.

Applying the recursion argument of Section~\ref{sec:notation}
with $\alpha=1-\kappa$, we can answer residual queries by
\textsc{Correct} itself at a factor $1/\kappa$ in expected work.
Finally, \textsc{Draw} returns each $c$ with probability
$f(c)+\gamma\rho(c)=\mu_v^\sigma(c)$.
\end{proof}

\subsection{From Low-Sensitivity Reductions to Exact Samples}\label{subsec:reductions}

We implement \textsc{Base} and \textsc{Propose} using two procedures.
The first, \textsc{Approximate}, is an \emph{$\varepsilon$-approximate
oracle} that on input $(u,\tau)$ samples a fixed distribution
$\hat\mu_u^\tau$ with $\TV(\hat\mu_u^\tau,\mu_u^\tau)\le\varepsilon$.
The second uses a sampling oracle $\mathcal S$, called
\emph{exact} if it samples $\mu_u^\tau$ on each query $(u,\tau)$
given the computation so far.

\begin{definition}[Local reduction]\label{def:reduction}
At a free vertex $v$ under a feasible pinning $\sigma$, a \emph{local
reduction} $\textsc{Reduce}^{\mathcal S}(v,\sigma)$ queries free
vertices under feasible pinnings and samples $\mu_v^\sigma$ when
$\mathcal S$ is exact. It may use its random bits and all preceding
answers to decide whether to stop and which query to ask next.
\end{definition}

Consider a run with the exact oracle and let $T$ count its queries.
We assume each spin is possible at every free vertex under every
feasible pinning. At query $j$, fix the computation of \textsc{Reduce}
up to this query, including all random bits used and answers
received so far. Let $\mathcal K_j(a,c)$ be the probability of
output $c$ if we supply answer $a$ and use the exact oracle
thereafter. We average over all subsequent random choices.

\begin{definition}[Sensitivity]\label{def:experiment}
The \emph{sensitivity} of query $j$ and the \emph{total sensitivity}
at $(v,\sigma)$ are
\[
 D(\mathcal K_j)\defeq1-\sum_{c\in[q]}\min_{a\in[q]}\mathcal K_j(a,c),
 \qquad I_v^\sigma\defeq\E\left[\sum_{j=1}^T D(\mathcal K_j)\right],
\]
where the expectation is over the run with the exact oracle.
\end{definition}

In a coupling of the rows of $\mathcal K_j$, agreement on $c$
has probability at most $\min_a\mathcal K_j(a,c)$. Assigning
this mass to each $c$ and coupling the remainders arbitrarily
gives the minimum probability $D(\mathcal K_j)$ of disagreement.
We use this observation to couple the trial outputs below.

Fix a rational $0<b\le1/q$, an integer $M\ge1$, and a work
bound $\mathsf W\ge1$. We use accuracy $\varepsilon\defeq b/(64q^2M^2)$.

\begin{theorem}[Exact local sampling from approximate samples]\label{thm:exactification}
Suppose \textsc{Approximate} implements an $\varepsilon$-approximate
oracle and \textsc{Reduce} is a local reduction. Assume at each
free vertex $v$ under every feasible pinning $\sigma$ that
\begin{enumerate}[label=(R\arabic*)]
\item\label{cond:R1} $\mu_v^\sigma(c)\ge b$ for every spin $c$,
\item\label{cond:R2} $\E[T^2]\le M^2$ and $I_v^\sigma\le 1/(2q)$,
\item\label{cond:R3} \textsc{Approximate} takes at most $\mathsf W$
expected work. With the exact oracle, \textsc{Reduce} takes at most
$\mathsf W$ expected work outside the oracle.
\end{enumerate}
Then $\textsc{Draw}(v,\sigma)$ (Algorithms~\ref{alg:ci-compiler}
and~\ref{alg:ci-step}) samples $\mu_v^\sigma$ exactly in
$\operatorname{poly}_{q,b}(M)\mathsf W$ expected work.
\end{theorem}

To prove Theorem~\ref{thm:exactification}, we construct \textsc{Base}
and \textsc{Propose} in Algorithm~\ref{alg:ci-step} and verify the
hypotheses of Theorem~\ref{thm:correction}.

\paragraph{Reserving the same mass for every spin.}
We subtract $8\varepsilon$ from each approximate probability.
This leaves nearly equal residual probabilities, even for rare spins.
Indeed, writing $\hat\mu=\hat\mu_v^\sigma$, take
\[
 f(c)\defeq\hat\mu(c)-8\varepsilon,\qquad
 \gamma=8q\varepsilon,\qquad
 \mu_v^\sigma(c)-f(c)\in[7\varepsilon,9\varepsilon].
\]
Since $\hat\mu(c)\ge b-\varepsilon\ge16\varepsilon$ by~\ref{cond:R1},
we can use the rejection test of Section~\ref{subsec:correction}
in \textsc{Base}. Given an approximate sample $c$, we return
$\star$ with probability $8\varepsilon/\hat\mu(c)$, removing
exactly $8\varepsilon$ of its mass. To flip a $\hat\mu(c)$-coin
we test whether an independent approximate sample equals $c$.

\paragraph{Avoiding a residual query.}
In a \emph{reference run} of \textsc{Reduce}, we answer each query
by \textsc{Base}. If the result is $\star$, we call the query
\emph{selected} and supply a residual sample. The answer at
$(u,\tau)$ thus has distribution $\mu_u^\tau$ given the computation
so far. This costs $\gamma\E[T]$ residual queries in expectation.
To use fewer than $\gamma$, we couple trials for all possible
answers at the first selection, as detailed in Algorithm~\ref{alg:ci-step}.

\begin{algorithm}[htbp]
\caption{\textsc{Base} and \textsc{Propose} from a local reduction}\label{alg:ci-step}
\KwIn{A free vertex $v$, a feasible pinning $\sigma$, accuracy $\varepsilon=b/(64q^2M^2)$, and $N=(8q^2M)^2$.}
\KwOracle{\textsc{Approximate}, $\textsc{Reduce}^{\mathcal S}$, and a residual oracle $\mathcal O$ for \textsc{Propose}.}
\KwOut{A base draw for \textsc{Base} or a sample from $\mu_v^\sigma$ for \textsc{Propose}.}
\textbf{\textsc{Base}$(v,\sigma)$}\par
\Indp
$c\gets\textsc{Approximate}(v,\sigma)$\;
\lIf{$\textsc{Flip}(8\varepsilon/\hat\mu_v^\sigma(c))=1$ by Lemma~\ref{lem:division} with $\kappa=1/2$}{\Return $\star$}
\Return $c$\;
\Indm
\textbf{\textsc{Propose}$^{\mathcal O}(v,\sigma)$}\par
\Indp
Run \textsc{Reduce} at $(v,\sigma)$ using \textsc{Base} for each query, pausing at the first $\star$ (if any), on query $(u,\tau)$\;
\lIf{no $\star$ occurs}{\Return the output}
\ForEach{$a\in[q]$}{
 In row $a$, run $N$ independent trials from the pause with answer $a$. Answer further queries by \textsc{Base}, pausing each trial at its next $\star$ if any\;
}
For each $c\in[q]$, form as many columns as possible with one completed trial returning $c$ from every row. Fill the rest of each row arbitrarily\;
Choose $k\in[N]$ uniformly\;
\lIf{every entry in column $k$ has finished with the same spin $c$}{\Return $c$}
$a\gets\mathcal O(u,\tau)$ and select the trial in row $a$ of column $k$\;
\lIf{this trial has finished}{\Return its output}
Answer its pending query using $\mathcal O$; for each later query use \textsc{Base}, calling $\mathcal O$ on that query if \textsc{Base} returns $\star$\;
\Return the trial's output\;
\Indm
\end{algorithm}

\begin{proof}[Proof of Theorem~\ref{thm:exactification}]
We verify Theorem~\ref{thm:correction} with $\kappa\defeq\varepsilon$.

\emph{Output distribution.}
Algorithm~\ref{alg:ci-step} follows the reference run until
the first selection. Suppose this occurs at query $j$ and fix
the computation up to this point. For analysis, we draw the residual
answer $a$ in advance and complete all trials independently by
the reference rule, keeping the columns as arranged before
these completions. Even if we skip the query, we return the
output in row $a$ of a uniform column. This is a uniform trial
of that row and hence has distribution $\mathcal K_j(a,\cdot)$.
Averaging over $a$ and the computation before the pause, including
runs without a selection, gives $Y\sim\mu_v^\sigma$.

\emph{Later queries.}
Still conditioning on the computation at the pause, let $R$
count selections strictly after $j$ in all $qN$ trials completed
for the analysis. Each trial can be used only if its column
is chosen. Thus given the trials the expected number of residual
queries after $j$ is at most $R/N$.

For answer $a$, let $L_a$ be the expected number of further queries
with the exact oracle. Since each is selected with probability
$\gamma$ when reached,
\[
 \E[R/N]=\gamma\sum_a L_a
 \le\frac{\gamma}{b}\sum_a\mu_u^\tau(a)L_a .
\]
The last sum is the expected number of further queries if we
use the exact oracle also at $j$.

\emph{The first selected query.}
Let $\nu_a$ be the empirical distribution of the $N$ outputs
in the fully completed row $a$. If all outputs were available
for alignment, the fraction of columns in agreement would be
$\sum_c\min_a\nu_a(c)$. Each paused trial can cost at most one
such column, and at most $R$ trials were paused. Thus given
the trials, the probability of requesting a residual answer
at $j$ is at most
\[
 1-\sum_c\min_a\nu_a(c)+R/N
 \le D(\mathcal K_j)+\sum_c\max_a|\nu_a(c)-\mathcal K_j(a,c)|+R/N .
\]
Each minimum changes by at most the largest change among its entries.
Since the $N$ trials in each row are independent,
$\operatorname{Var}(\nu_a(c))\le\mathcal K_j(a,c)/N$.
Cauchy--Schwarz gives
\[
 \E\left[\sum_c\max_a|\nu_a(c)-\mathcal K_j(a,c)|\right]
 \le\sqrt{q\sum_{a,c}\operatorname{Var}(\nu_a(c))}\le\frac q{\sqrt N}.
\]

\emph{Total number of residual queries.}
Just before calling \textsc{Base} at a reached query $j$, both
terms $R/N$ have conditional mean at most
$(\gamma/b)\E[T-j\mid\text{computation so far}]$ if we start
the trials here. We start them with probability $\gamma$ if
no earlier query was selected and zero otherwise. Thus we can
sum the conditional bounds with factor $\gamma$ over all
queries of the reference run. Since $\sum_{j=1}^T(T-j)=T(T-1)/2$, we get
\[
 \frac{\E[X]}{\gamma}
 \le I_v^\sigma+\frac{q\E[T]}{\sqrt N}
      +\frac{\gamma}b\E[T(T-1)]
 \le\frac1{2q}+\frac1{8q}+\frac1{8q}=\frac3{4q} .
\]
Hence $\E[X]\le(1-\kappa)\gamma$ and
$d(c)-f(c)\ge7\varepsilon-\Pr[X>0]\ge7\varepsilon-3\gamma/(4q)=\kappa$.

\emph{Work outside the residual oracle.}
Given an approximate sample $c$, division in \textsc{Base} takes
$O(1/\hat\mu(c))$ expected input flips. Averaging gives $O(q)$
flips, each costing $O(\mathsf W+\operatorname{len}(\varepsilon))$
in expectation. Thus the reference run costs
$O(qM(\mathsf W+\operatorname{len}(\varepsilon)))$ in expectation.

At the first selection let $w_a$ be the expected remaining work
if we supply $a$. Since $\rho_u^\tau(a)\ge7/(8q)$, the expected
cost of completing all trials is at most
$N\sum_a w_a\le2qN\sum_a\rho_u^\tau(a)w_a$.
The weighted sum is the remaining cost of the reference run.

We can choose the uniform column before the trials and place paused
trials from right to left in order of arrival. Since the common
columns never exceed the number of completed trials in any row,
paused trials never collide with them, and the resulting row
permutations remain independent of the chosen column. For each row
we need only the completed counts by spin and the one paused trial,
if any, in the chosen column. The counts determine the common
columns and the remaining completed entries in spin order.

To restore the computation at the first selection, we record
and undo the writes of each trial, and when returning without
resuming a trial we likewise undo the recorded writes of the
prefix. Saving the suspended local state and reapplying the writes
of the chosen trial lets us resume it. This costs linear time in
the work recorded, plus polynomial work in $q,N$ for arranging
the rows. Since $N,\kappa^{-1}=O_{q,b}(M^2)$ and
$\varepsilon,\gamma,\kappa$ have $O_{q,b}(\log(1+M))$ bits,
Theorem~\ref{thm:correction} gives the claimed bound.
\end{proof}

\section{Local Sampling from Coupling Independence}\label{sec:general-ci}

In this section, we prove Theorem~\ref{thm:main} by instantiating
the framework of Section~\ref{sec:exactification} for general
$q$-spin systems under coupling independence.
Section~\ref{subsec:ci-plan} reduces both \textsc{Approximate} and
\textsc{Reduce} to local evaluation of a reversible update
(Theorem~\ref{thm:predictor}), and Section~\ref{sec:ci-influence}
establishes influence decay and sphere sensitivity to complete the
proof of Theorem~\ref{thm:main}. Sections~\ref{subsec:ci-update}
and~\ref{subsec:ci-work} then construct and analyze the reversible
update to prove Theorem~\ref{thm:predictor}.

\subsection{Approximation and Local Reduction}\label{subsec:ci-plan}

We use the same reversible updates for both procedures in
Theorem~\ref{thm:exactification}. For a system as in
Theorem~\ref{thm:main}, $\textsc{RunUpdates}(v,\tau,\varepsilon,X)$
returns the final spin at $v$ starting from $X$ on the free
vertices. It uses the accuracy only through
$k\defeq\lceil\log_2(1/\varepsilon)\rceil$. We charge one probe
per read of $X$.

\begin{theorem}[Local evaluation of the updates]\label{thm:predictor}
For any feasible pinning $\tau$, free $v$, and $0<\varepsilon<1/2$,
$\textsc{RunUpdates}(v,\tau,\varepsilon,X)$ samples $\mu_v^\tau$
exactly if $X$ is the restriction of a sample from $\mu^\tau$
to the free vertices.
For every fixed $X$ the TV error is at most $\varepsilon$ and
the expected work is $\operatorname{poly}_{q,C,b}(2+\Delta,1+L,1/\varepsilon)$.
\end{theorem}

We prove Theorem~\ref{thm:predictor} in Sections~\ref{subsec:ci-update}
and~\ref{subsec:ci-work}; taking it as given, we now specify the
procedures for Theorem~\ref{thm:exactification}.
Let $S$ and $\Lambda$ consist of the free vertices at distance
$R$ and less than $R$ from $v$ in $G$, respectively. The procedures
in Algorithm~\ref{alg:ci-reduce} differ in their initialization.
For approximation we fix all initial spins. For the reduction
we sample the boundary and start the interior in equilibrium.

\begin{algorithm}[htbp]
\caption{\textsc{ApproximateCI} and \textsc{ReduceCI} under coupling independence}\label{alg:ci-reduce}
\KwIn{A free vertex $v$, a feasible pinning $\sigma$, an integer radius $R\ge1$, and $0<\varepsilon<1/2$.}
\KwOracle{A sampling oracle $\mathcal S$ for conditional spins in \textsc{ReduceCI}.}
\KwOut{A sample from $\mu_v^\sigma$ within TV error $\varepsilon$ for \textsc{ApproximateCI}, and an exact sample for \textsc{ReduceCI} with an exact oracle.}
\textbf{\textsc{ApproximateCI}$(v,\sigma)$}\par
\Indp
\Return $\textsc{RunUpdates}(v,\sigma,\varepsilon,X)$ with $X_u=q$ at every free $u$\;
\Indm
\textbf{\textsc{ReduceCI}$^{\mathcal S}(v,\sigma)$}\par
\Indp
List $S$ and $\Lambda$, and set $\tau\gets\sigma$\;
Draw a uniform random ordering $(u_1,\ldots,u_{|S|})$ of $S$ and fix an ordering $(u_{|S|+1},\ldots,u_{|S|+|\Lambda|})$ of $\Lambda$\;
\For{$j\gets1$ \KwTo $|S|+|\Lambda|$}{
 $X_{u_j}\gets\mathcal S(u_j,\tau)$ and $\tau\gets\tau\cup\{(u_j,X_{u_j})\}$\;
}
Reset $\tau\gets\sigma\cup X_S$, treating all remaining free vertices outside $\Lambda$ as pinned to $q$\;
\Return $\textsc{RunUpdates}(v,\tau,\varepsilon,X_\Lambda)$\;
\Indm
\end{algorithm}

We implement the extra pins using the dictionaries for $\sigma,S$,
and $\Lambda$ (checking $\sigma$, then $S$, then $\Lambda$ as free,
and defaulting to $q$ otherwise). Rounding $C$ up and $b$ down to
rational bounds if necessary, we choose
\[
 K\defeq2q(q-1)\lceil\log_2(1/b)\rceil,\qquad
 r\defeq\lceil64KC\rceil,\qquad
 R\defeq\left\lceil r\log_2(16qCr/b)\right\rceil .
\]
For $M\defeq(1+\Delta)^R$, the ball contains at most
$\sum_{a=0}^R\Delta^a\le M$ vertices. We use
$\varepsilon=b/(64q^2M^2)$ as in Section~\ref{subsec:reductions}.

\paragraph{Output distribution.}
Every neighbor of $\Lambda$ outside it is pinned by $\sigma\cup X_S$.
Thus pinning the rest of the exterior to $q$ leaves the interior
distribution unchanged. With the exact oracle, the chain rule
gives $X_S\sim\mu_S^\sigma$ and, given $X_S$,
$X_\Lambda\sim\mu_\Lambda^{\sigma\cup X_S}$. By
Theorem~\ref{thm:predictor}, \textsc{RunUpdates} preserves this
marginal at $v$, so the output has distribution $\mu_v^\sigma$.

The same argument applies after any partial reveal of the sphere.
Let $i_j$ be the $j$th sphere query and $\tau_j$ extend $\sigma$
by the previous answers. The updates use independent randomness
after the last query. Thus even for a fixed order, forcing $a$
at $i_j$ and using exact answers thereafter gives
\[
 \mathcal K_j(a,c)=\mu_v^{\tau_j,i_j=a}(c).
\]

\subsection{Influence Decay and Sensitivity of the Reduction}\label{sec:ci-influence}

Under CI, total influence decays exponentially with
distance~\cite{cfgzz}. To bound sensitivity in a random order we
also need to control the influence on a random subset of the sphere,
using a random walk independent of the pinning weighted by the
interaction strengths below.

\begin{definition}[Interaction strengths]\label{def:interaction-bounds}
Nonnegative numbers $t_{ij}=t_{ji}$ are \emph{interaction strengths}
with row sums at most $K$ if $t_{ij}=0$ for $ij\notin E$,
$\sum_{j\in V}t_{ij}\le K$ for all $i\in V$, and
\[
 \left|\log\frac{A_{ij}(c_i,c_j)A_{ij}(c'_i,c'_j)}
                {A_{ij}(c_i,c'_j)A_{ij}(c'_i,c_j)}\right|\le t_{ij}
 \qquad(ij\in E,\ c_i,c'_i,c_j,c'_j\in[q]).
\]
\end{definition}

Marginal boundedness yields efficiently computable interaction
strengths with bounded row sums.

\begin{lemma}[Computable interaction strengths]\label{lem:caps}
Every $b$-marginally bounded system admits interaction strengths
with row sums at most $2q(q-1)\lceil\log_2(1/b)\rceil$. For rational
weights we can choose each $t_{ij}$ rational with $O(1+L)$ bits
and compute it from $A_{ij}$
alone in $\operatorname{poly}_q(1+L)$ bit operations.
\end{lemma}
\begin{proof}
For each pair of spins at $i$, the conditional log odds given
the neighbors are a constant plus a sum of functions of individual
neighbor spins. Every assignment to the neighbors is feasible.
Thus the ranges of these functions sum to the range of the log
odds, at most $2\log(1/b)$. The range for $j$ is the largest
absolute log ratio in Definition~\ref{def:interaction-bounds}
for this pair.

Let $\chi_{ij}$ be the largest cross ratio in the definition.
Swapping the spins at $i$ inverts the ratio. Summing the range
bound over the $\binom q2$ pairs gives
$\sum_{j\in N(i)}\log\chi_{ij}\le q(q-1)\log(1/b)$.
We write $\chi_{ij}=2^a(1+x)$ with integer $a\ge0$ and $0\le x<1$.
Since $(a+x)/2\le\log\chi_{ij}\le a+x$, the choice
$t_{ij}\defeq a+x$ satisfies the claimed row bound. It requires
only rational arithmetic and binary shifts on $O(1+L)$-bit numbers.
\end{proof}

For any such strengths and row bound $K\ge1$, let $P_{ij}\defeq t_{ij}/(2K)$ for
$j\ne i$ and $P_{ii}\defeq1-\sum_{j\ne i}P_{ij}$. At each step
the walk stops with probability $1/2$ and otherwise moves according to $P$. The probability of stopping
at $i$ from $v$ is $Q_{vi}$, where
\begin{equation}\label{eq:walk-Q}
 Q\defeq\sum_{k\ge0}2^{-k-1}P^k.
\end{equation}
For $z\ge0$ we write $z^r$ for entrywise powers.

\begin{lemma}[Weighted influence bound]\label{lem:weighted}
For every integer $r\ge32KC$, feasible pinning $\tau$, free
vertex $v$, spins $c,c'\in[q]$, and $z\in\mathbb R_{\ge0}^V$,
\[
 \sum_{i\in V}\TV(\mu_i^{\tau,v=c},\mu_i^{\tau,v=c'})\,z_i
 \le 4C\bigl((Qz^r)_v\bigr)^{1/r}.
\]
\end{lemma}

Appendix~\ref{app:ci-influence} proves the lemma.
For $z=\one_S$, the right side is $4C Q(v,S)^{1/r}$,
where $Q(v,S)\defeq\sum_{i\in S}Q_{vi}$. If $S$ is at distance at least
$R$ from $v$, the walk must take at least $R$ steps to reach $S$.
Hence $Q(v,S)\le 2^{-R}$. General weights will control the change of conditional means.

\paragraph{Queries in a uniformly random order.}
We use the formula for $\mathcal K_j$ in
Section~\ref{subsec:ci-plan} for any set $S$ of free vertices
other than $v$. We fix an assignment $x_S$ and reveal it in a
uniformly random order.

For the analysis, we assign each $i\in S$ an independent uniform
time $s_i\in[0,1]$ and write $U_t\defeq\{i\in S:s_i\le t\}$.
In decreasing order of times, $U_{s_i}$ is the remaining set just
before we reveal $i$. For any function $h(i,U)$ and $0\le p\le1$,
\begin{equation}\label{eq:random-order}
 \E\left[\sum_{i\in U_p}h(i,U_{s_i})\right]
 =\int_0^p\E\left[\sum_{i\in U_t}h(i,U_t)\right]\frac{\mathrm dt}{t}.
\end{equation}
Indeed, given $s_i=t$, the set $U_t$ has the same distribution
as given $i\in U_t$, an event of probability $t$ for $t>0$.

\begin{lemma}[Sensitivity in a uniformly random order]\label{lem:reveal}
For every assignment $x_S$ and integer $r\ge32KC$,
\[
 \TV(\mu_v^\sigma,\mu_v^{\sigma\cup x_S})
 \le \E\left[\sum_{j=1}^{|S|} D(\mathcal K_j)\right]
 \le\frac{4Cr}{b}\,Q(v,S)^{1/r}.
\]
\end{lemma}
\begin{proof}
At each reveal the old marginal is a mixture of the rows of
$\mathcal K_j$ and the new marginal is one row. They share mass
at least $1-D(\mathcal K_j)$. This gives the first inequality
by the triangle inequality.

For remaining set $U$ and next vertex $i$, let
$\tau\defeq\sigma\cup x_{S\setminus U}$, $p_c\defeq\mu_v^\tau(c)$,
and $\mathcal K_{i,U}\defeq\mathcal K_j$ for this reveal.
Bayes' rule gives
$\mathcal K_{i,U}(a,c)=p_c\mu_i^{\tau,v=c}(a)/\mu_i^\tau(a)$.
Since $\mu_i^\tau=\sum_{c'}p_{c'}\mu_i^{\tau,v=c'}$ and
$\mu_i^\tau(a)\ge b$, we obtain
\[
 D(\mathcal K_{i,U})
 =\sum_c p_c\max_a\frac{\mu_i^\tau(a)-\mu_i^{\tau,v=c}(a)}{\mu_i^\tau(a)}
 \le\frac1b\sum_{c,c'}p_cp_{c'}\TV(\mu_i^{\tau,v=c'},\mu_i^{\tau,v=c}).
\]

Lemma~\ref{lem:weighted} with $z=\one_U$ bounds the sum over
$i\in U$ by $(4C/b)Q(v,U)^{1/r}$. Since
$\E[Q(v,U_t)]=tQ(v,S)$, \eqref{eq:random-order} with $p=1$
and Jensen's inequality give
\[
 \E\left[\sum_{j=1}^{|S|}D(\mathcal K_j)\right]
 \le\frac{4C}b Q(v,S)^{1/r}\int_0^1 t^{1/r-1}\,\mathrm dt
 =\frac{4Cr}b Q(v,S)^{1/r}.
\]
\end{proof}

Combining Theorem~\ref{thm:predictor} and Lemma~\ref{lem:reveal}
with Theorem~\ref{thm:exactification} now proves Theorem~\ref{thm:main}.

\begin{proof}[Proof of Theorem~\ref{thm:main}]
We verify Theorem~\ref{thm:exactification}. Marginal boundedness
gives~\ref{cond:R1}. Theorem~\ref{thm:predictor} gives the
required accuracy for \textsc{ApproximateCI}.

\emph{Sensitivity.}
The reduction makes $T=|S|+|\Lambda|\le M$ queries.
With the exact oracle we may first draw $X_S\sim\mu_S^\sigma$
and reveal it in an independent uniform order, so
Lemma~\ref{lem:reveal} bounds the sphere contribution.

Once $X_S$ is fixed, the pinning $\tau$ passed to
\textsc{RunUpdates} is the same for all $X_\Lambda$.
For every such start the output is within TV distance $\varepsilon$
of $\mu_v^\tau$ by Theorem~\ref{thm:predictor}. Thus for any
interior query, averaging over later answers gives
$\mathcal K_j(a,c)\ge\mu_v^\tau(c)-\varepsilon$ for all $a,c$,
so $D(\mathcal K_j)\le q\varepsilon$.
Together with $Q(v,S)\le2^{-R}$ this gives
\[
 I_v^\sigma\le
 \underbrace{\frac{4Cr}{b}2^{-R/r}}_{\text{sphere}}
 +\underbrace{qM\varepsilon}_{\text{interior}}
 \le\frac1{4q}+\frac{b}{64qM}\le\frac1{2q},
\]
which gives~\ref{cond:R2}.

\emph{Work.}
We list the ball by breadth-first search in $O(M(1+\Delta))$
probes. Since $\varepsilon^{-1}=O_{q,b}(M^2)$, Theorem~\ref{thm:predictor}
gives~\ref{cond:R3} with
$\mathsf W=\operatorname{poly}_{q,C,b}(M,1+L)$ for both procedures.
As $R$ depends only on $q,C,b$, \textsc{Draw} samples
$\mu_v^\sigma$ exactly in $\operatorname{poly}_{q,C,b}(2+\Delta,1+L)$
expected work.
\end{proof}
\subsection{Reversible Updates and Their Local Evaluation}\label{subsec:ci-update}

We now construct \textsc{RunUpdates} for Theorem~\ref{thm:predictor}.
In each round of \textsc{RunUpdates} we keep some spins and
resample the rest jointly, choosing the kept spins so that
computing one new spin requires $O_{q,C,b}(1)$ old spins in expectation.

With reference spin $q$, define the \emph{normalized fields}
and \emph{normalized interactions}
\[
 h_i(c)\defeq\log\frac{w_i(c)}{w_i(q)}
        +\sum_{j\in N(i)}\log\frac{A_{ij}(c,q)}{A_{ij}(q,q)},
 \qquad
 J_{ij}(c,c')\defeq\log\frac{A_{ij}(c,c')A_{ij}(q,q)}{A_{ij}(c,q)A_{ij}(q,c')},
\]
with $J_{ij}\defeq0$ for $ij\notin E$. Up to an additive constant, the log
weight of $x$ is $\sum_i h_i(x_i)+\sum_{ij\in E}J_{ij}(x_i,x_j)$.
We have $h_i(q)=J_{ij}(c,q)=J_{ij}(q,c')=0$ and $J_{ji}(c',c)=J_{ij}(c,c')$.
Since $h_i(c)$ is the log odds of $c$ against $q$ when all neighbors have
spin $q$, $|h_i(c)|\le\log(1/b)$. Also $|J_{ij}(c,c')|\le t_{ij}$ for any
interaction strengths.

We use the strengths from Lemma~\ref{lem:caps} and the bound
$K$ in Section~\ref{subsec:ci-plan}, so $\|h\|_\infty\le K$.
For $e=ik$ write $t_e\defeq t_{ik}$ and $J_e(x)\defeq J_{ik}(x_i,x_k)$.
A \emph{field bit} at $(i,c)$ and an \emph{edge bit} at
$(i,k,c,c')$ have respective means
\[
 \tfrac12+h_i(c)/(4K),\qquad \tfrac12+J_{ik}(c,c')/(4t_{ik})
 \quad(t_{ik}>0).
\]
Repeated requests use independent bits.

\paragraph{Separating strong and weak interactions.}
For every fixed $d$, Theorem~\ref{thm:twoband} in
Appendix~\ref{sec:finiteblind} gives a threshold such that if
the edges above it have maximum degree at most $d$, we can
sample a spin exactly using $O_{q,C,b,d}(1)$ expected queries
for pins, field bits, and edge bits. The expected work outside
these oracles is $\operatorname{poly}_{q,C,b,d}(2+\Delta,1+L)$.
We create this separation by removing one interval of strengths.
To preserve the target distribution, we sometimes keep both
spins of a removed edge.

We set
\[
 \beta\defeq 2^{\lceil32Cr/b\rceil},\qquad
 t_*\defeq\frac{b^2}{32C},\qquad
 s\defeq\left\lceil\frac{2K\beta^r}{t_*}\right\rceil .
\]
Starting with $\theta_0\defeq K$, we let $d_j\defeq\lceil K/\theta_{j-1}\rceil$
for $j=1,\ldots,s$ and choose each dyadic $\theta_j\in(0,\theta_{j-1}/2]$
at most the threshold in Theorem~\ref{thm:twoband} for
$(2C,b/2,2K,d_j)$.

Interval $j$ consists of the edges with $\theta_j<t_e\le\theta_{j-1}$.
Let $a_{ij}$ be the total strength of these edges incident to $i$.
We keep the spins on $H_j\defeq\{i:a_{ij}\ge t_*\}$.
Let $E_j$ consist of the edges in the interval with neither
endpoint in $H_j$. Setting $J_e=0$ for $e\in E_j$ gives
\[
 \pi_j(x)\propto\mu(x)\prod_{e\in E_j}\mathrm e^{-J_e(x)},\qquad
 \sum_{e\in E_j:\,i\in e}t_e\le t_* .
\]
After absorbing the pins on $H_j$ and deleting $E_j$, each
remaining edge has strength at most $\theta_j$ or above
$\theta_{j-1}$. Since $\theta_j$ is at most the threshold of
Theorem~\ref{thm:twoband} and the row sums are at most $K$, every
strong remaining edge has strength above $\theta_{j-1}$, so at most
$d_j$ strong edges meet any vertex.

\paragraph{The reversible update.}
We adapt the field dynamics of Chen et al.~\cite{cfyz} and the
event update of Chen et al.~\cite[Remark~1.5]{cjmyz}. To see which spins
to keep, consider a distribution
$\nu'(x)\propto\nu(x)\prod_a\phi_a(x_{S_a})$ with positive factors.

Given $X\sim\nu'$, we select each factor $a$ independently with
probability $1-\min\phi_a/\phi_a(X_{S_a})$. If $I$ is the set of
selected factors, then
\begin{equation}\label{eq:reweight}
 \Pr[X=x,I=A]\propto\nu(x)
 \prod_{a\in A}\bigl(\phi_a(x_{S_a})-\min\phi_a\bigr)
 \prod_{a\notin A}\min\phi_a .
\end{equation}
Given $I$ and the spins in the selected sets, every factor
on the right is fixed except $\nu(x)$. Thus $X$ has distribution
$\nu$ conditioned on those spins.

Since $1-\mathrm e^{-t}\le t$, the probability of selecting $a$
is at most the range of $\log\phi_a$. For $e\in E_j$ the factor
$\phi_e=\mathrm e^{J_e}$ gives
$p_e(x)\defeq1-\exp(\min J_e-J_e(x))\le2t_e$.
Algorithm~\ref{alg:ci-refresh} specifies one round of this update.

\begin{algorithm}[htbp]
\caption{One round $\textsc{Update}(\tau,x)$ of conditional resampling}\label{alg:ci-refresh}
\KwIn{A pinning $\tau$ and a configuration $x$ extending it.}
\KwOut{An updated configuration distributed as $\mu^\tau$ if $x\sim\mu^\tau$.}
Draw $j$ uniformly in $[s]$ and form $I\subseteq E_j$ by including each $e\in E_j$ independently with probability $p_e(x)$\;
$H\gets H_j\cup\bigcup_{e\in I}e$\;
\Return a sample from $\pi_j$ given $\tau\cup x_H$\;
\end{algorithm}

For fixed $j$, let $X\sim\mu^\tau$. By~\eqref{eq:reweight} with
$\nu=\pi_j^\tau$, given the selection and the kept spins, $X$
has distribution $\pi_j$ conditioned on $\tau\cup X_H$.
Resampling from this conditional distribution makes $X$ and
$X'$ conditionally independent and identically distributed.
Thus the update is reversible and preserves $\mu^\tau$.

Conversely, applying~\eqref{eq:reweight} with factors
$\mathrm e^{-J_e}$ expresses $\pi_j$ as a mixture of conditional
distributions of $\mu$. Appendix~\ref{app:ci-influence} uses
this representation to prove the following lemma.

\begin{lemma}[Removing the interactions on $E_j$]\label{lem:pred-edit}
Each $\pi_j$ is $2C$-coupling independent and $b/2$-marginally
bounded, with the original interaction strengths $(t_{ik})$.
\end{lemma}

\paragraph{Computing one spin.}
Let $X^0$ extend $\tau$ by the supplied free spins $X$ and
let $X^a$ be the configuration after $a$ rounds of
Algorithm~\ref{alg:ci-refresh}. To evaluate $X^a_u$,
Algorithm~\ref{alg:ci-lazy} requests spins of $X^{a-1}$ only
as needed. To make the answers consistent, we use one interval
per round and store its edge decisions and sampled spins.
We use $\ell\defeq r(k+\log_2\beta)$ rounds, so
$\beta\,2^{-\ell/r}=2^{-k}$.

\begin{algorithm}[htbp]
\caption{\textsc{RunUpdates} and \textsc{EvalSpin} for one vertex}\label{alg:ci-lazy}
\KwIn{A vertex $v$, a pinning $\tau$, and $0<\varepsilon<1/2$ determining $\ell$.}
\KwOracle{Read access to the initial free spins $X$.}
\KwOut{The spin $X^\ell_v$ after $\ell$ rounds of \textsc{Update}.}
\textbf{\textsc{RunUpdates}$(v,\tau,\varepsilon,X)$}\par
\Indp
Draw $j_1,\ldots,j_\ell$ independently and uniformly in $[s]$. Initialize empty spin tables $T_a$ and edge tables for $a\in[\ell]$\;
\Return $\textsc{EvalSpin}(\ell,v)$\;
\Indm
\textbf{\textsc{EvalSpin}$(a,u)$}\par
\Indp
\lIf{$u\in\operatorname{dom}(\tau)$}{\Return $\tau(u)$}
\lIf{$a=0$}{\Return $X_u$}
\lIf{$u\in\operatorname{dom}(T_a)$}{\Return $T_a(u)$}
\lIf{$u\in H_{j_a}$}{\Return $\textsc{EvalSpin}(a-1,u)$}
Sample $T_a(u)$ from the marginal at $u$ of $\pi_{j_a}$ given $\tau$, the kept spins, and $T_a$, using Theorem~\ref{thm:twoband} with the pin, field, and edge oracles of Section~\ref{subsec:ci-update}. Answer each request for $X^{a-1}_i$ by $\textsc{EvalSpin}(a-1,i)$\;
\Return $T_a(u)$\;
\Indm
\end{algorithm}

\paragraph{Implementing the three oracles.}
At round $a$, let $j\defeq j_a$ and $x\defeq X^{a-1}$.
We absorb $x_{H_j}$ in $\pi_j$ and apply Theorem~\ref{thm:twoband}
on the graph
\[
 \bigl(V\setminus H_j,\ \{ik\in E\setminus E_j:i,k\notin H_j\}\bigr).
\]
Adding $x_{H_j}$ to any pinning on this graph gives a pinning of
$\pi_j$. Thus Lemma~\ref{lem:pred-edit} gives coupling bound $2C$
and marginal lower bound $b/2$. The new fields are
\[
 h'_i(c)\defeq h_i(c)+\sum_{u\in N(i)\cap H_j}J_{iu}(c,x_u),
 \qquad |h'_i(c)|\le 2K .
\]
\begin{itemize}
\item \emph{Pins.}
At a remaining vertex $u$ we first check $\tau$ and $T_a$.
Otherwise we test the edges of $E_j$ incident to $u$ until we
find a selected edge or exhaust the list. In the former case
$u$ is pinned to $x_u$, and in the latter it is free.
On the first test of $e=ui$ we flip a $(2t_e)$-coin (valid since
$2t_e\le2t_*<1$). Only on heads do we read $x_u,x_i$ and select $e$
with probability $p_e(x)/(2t_e)$. We store the decision for both endpoints and
also their spins if selected. The tests use independent
randomness across edges and rounds.
\item \emph{Fields.}
With probability $1/2$ we return the original field bit.
For each $u\in N(i)\cap H_j$ with $t_{iu}>0$, we use probability
$t_{iu}/(2K)$ to read $x_u$ and return the edge bit at $(i,u,c,x_u)$.
With the remaining probability we return a fair bit. The resulting
mean is $1/2+h'_i(c)/(8K)$, and we read at most one old spin.
\item \emph{Edges.}
We use the original edge bits for the remaining edges of positive strength.
\end{itemize}

\emph{Correctness of the simulation.}
We fix the intervals. Round zero reads $X^0$ directly.
Suppose that all requests in round $a-1$ reveal a single
configuration $x=X^{a-1}$, which we may regard as drawn in advance.
Given $x$, the independent edge tests select each $e$ with
probability $2t_e\cdot p_e(x)/(2t_e)=p_e(x)$, so we may also
draw the selections in advance.

Given $x$ and the selections, the kept spins are fixed.
At each new vertex outside $H_j$, Theorem~\ref{thm:twoband}
uses independent randomness and conditions on the stored spins
$T_a$ as well as the kept spins and $\tau$. By the chain rule,
the answers reveal a single $X^a$ with the required conditional
distribution, even when earlier answers determine the next vertex.

\subsection{Convergence and Expected Work}\label{subsec:ci-work}

We now prove rapid convergence of the reversible updates
(Lemma~\ref{lem:ci-contract}) and bound the expected work of
Algorithm~\ref{alg:ci-lazy}, completing the proof of
Theorem~\ref{thm:predictor}. To track convergence, we measure
relative changes of a density even where it vanishes.
For a nonnegative vector $w$ let
\[
 \omega(w)\defeq\min\{d\in[0,1]: \min w\ge(1-d)\max w\}.
\]
Thus $|y-z|=\omega(y,z)\max(y,z)$ even if $y=z=0$. A common
bound on $\omega(y,z)$ holds for averages of the pairs with
the same weights. The triangle inequality follows from
$(1-d)(1-d')\ge1-d-d'$ for $d,d'\in[0,1]$.

Fix a pinning $\sigma$ and a nonnegative function $f$ on its
extensions with $\E_{\mu^\sigma}[f]>0$.
Let $\omega_i f$ be the largest $\omega(f(x),f(y))$ for configurations
differing only at $i$. Since an update keeps a random set of spins,
we also consider all further pinnings and define
\[
 \mathcal L_i(f)\defeq
 \max_{\substack{\tau\supseteq\sigma\\ i\text{ free under }\tau}}
 \ \omega_{c\in[q]}\bigl(\E_{\mu^{\tau,i=c}}[f]\bigr).
\]
We set both quantities to zero at pinned vertices. Let $\nu$
be proportional to $f\mu^\sigma$. For a finitely supported random
function $f$, the norm $\|Z\|_r\defeq(\E[|Z|^r])^{1/r}$ averages
over the choice of $f$.

\begin{lemma}[Relative changes of conditional means]\label{lem:pred-tilt}
For any interaction strengths with row sums at most $K\ge1$
and any integer $r\ge32KC$,
\[
 \TV(\nu_i,\mu_i^\sigma)\le\mathcal L_i(f),\qquad
 \max_i\|\mathcal L_i(f)\|_r
 \le \mathrm e^{4Cr/b}\max_i\|\omega_i f\|_r .
\]
\end{lemma}

Appendix~\ref{app:ci-influence} proves this lemma by freeing
vertices in a uniformly random order. For $\mu$ and every
$\pi_j$ we may use $2C,b/2$ in place of $C,b$ and
$r=\lceil64KC\rceil$. The factor is at most
$\mathrm e^{16Cr/b}\le\beta$.

Appendix~\ref{sec:finiteblind} uses a second update. In each
round we draw a set $H$ independently of the current spins and
earlier rounds. We keep $X_H$ and resample the remaining spins
from $\mu^\tau$ given $X_H$.

\begin{lemma}[Convergence of the updates]\label{lem:ci-contract}
For every feasible pinning $\tau$, vertex $v$, and integer $m\ge0$,
from any initial distribution on extensions of $\tau$, after $m$
rounds of Algorithm~\ref{alg:ci-refresh} the TV distance at $v$
from $\mu_v^\tau$ is at most $\beta\,2^{-m/r}$.
The same bound holds for the second update for any interaction
strengths of row bound $K\ge1$ and the corresponding $r,\beta$,
provided $\Pr[i\in H]\le1/(2\beta^r)$ for each $i$ in each round.
\end{lemma}
\begin{proof}
We show that one round contracts the relative changes of the
density in $L^r$. Given the first $a$ interval choices, let $f_a$
be the density of $X^a$ relative to $\mu^\tau$. We average over
these choices in $Z_a\defeq\max_i\|\omega_i f_a\|_r$. We have
$Z_0\le1$ and will prove $Z_{a+1}^r\le Z_a^r/2$.

For a fixed next interval $j$, let $f\defeq f_a$ and let $u_i$
denote $\mathcal L_i(f)$ for $\pi_j$ with base pinning $\tau$.
Since $\pi_j^\tau$ and $\mu^\tau$ have the same support,
$\E_{\pi_j^\tau}[f]>0$. Lemma~\ref{lem:pred-tilt} gives
$\|u_i\|_r\le\beta Z_a$ for each $i$.

Let $X\sim\mu^\tau$ and let $X'$ be its update. If we reweight
$X$ by $f$, the density of $X'$ relative to $\mu^\tau$ becomes
\[
 f'(x)=\E[f(X)\mid X'=x]=\E[f(X')\mid X=x].
\]
The second equality uses reversibility for the fixed $j$.
Thus $f'(x)$ averages $g\defeq\E_\rho[f]$ over the edge
selections from $x$, where $\rho$ is $\pi_j$ given $\tau$ and
the kept spins.

Pinning a free vertex $i$ to $c$ replaces $g$ by
$g_c\defeq\E_\rho[f\mid X_i=c]$. By definition $\omega_{c\in[q]}(g_c)\le u_i$.
Since $g$ averages the $g_c$ with weights $\rho_i(c)\ge b/2$,
we also have $\omega(g,g_c)\le u_i$ and $g_c\le2g/b$.

\emph{Vertices in $H_j$.}
Changing $x_i$ leaves all edge selections unchanged. For each
selection the two means have relative change at most $u_i$.
Averaging gives $\omega_i f'\le u_i$.

\emph{Vertices outside $H_j$.}
If we omit all edges of $E_j$ incident to $i$ from the selection,
the average of $g$ is independent of $x_i$. We restore these edges
one at a time. With the other decisions fixed, selecting $ik$
adds at most two pins. The new mean $\tilde g$ satisfies
$\tilde g\le4g/b^2$ and $\omega(g,\tilde g)\le u_i+u_k$.
Writing $p\defeq p_{ik}(x)\le2t_{ik}$, we have
\[
 |g-((1-p)g+p\tilde g)|
 =p\,\omega(g,\tilde g)\max(g,\tilde g)
 \le 8b^{-2}t_{ik}(u_i+u_k)g.
\]
Since $g\le\max(g,(1-p)g+p\tilde g)$, the relative change is at most
$8b^{-2}t_{ik}(u_i+u_k)$, also after averaging over the other decisions.

For two values of $x_i$ we start from the same average with all
incident edges omitted. Summing the bounds for both sequences of
restorations by the triangle inequality gives
\[
 \omega_i f'\le 16b^{-2}\sum_{k:\,ik\in E_j}t_{ik}(u_i+u_k).
\]

\emph{Averaging over the intervals.}
For $i\notin H_j$, the triangle inequality in $L^r$ bounds
$\|\omega_i f'\|_r$ by $32b^{-2}a_{ij}\beta Z_a$.
Since $32b^{-2}\le1/t_*$ and $i\in H_j$ exactly when
$a_{ij}\ge t_*$, the two cases give
\[
 \|\omega_i f'\|_r\le\beta Z_a\min\{1,a_{ij}/t_*\}.
\]
The interval is uniform and independent of $f_a$. Averaging
the $r$th powers and using $\min\{1,a_{ij}/t_*\}^r\le a_{ij}/t_*$
together with $\sum_j a_{ij}\le K$ gives
\[
 Z_{a+1}^r\le\frac{\beta^r Z_a^r}{s}
   \max_i\sum_{j=1}^s\frac{a_{ij}}{t_*}\le Z_a^r/2.
\]

\emph{The second update.}
We condition on the sets $H$ in place of the intervals. With $u_i$
now defined for $\mu$, we have $\omega_i f'\le\one_{\{i\in H\}}u_i$,
since the conditional mean depends only on $x_H$. Independence of
$H$ from earlier choices gives
$Z_{a+1}^r\le\beta^r(\max_i\Pr[i\in H])Z_a^r\le Z_a^r/2$.

In either case $Z_m\le2^{-m/r}$. By convexity of TV
and Lemma~\ref{lem:pred-tilt} for $\mu^\tau$, the error at $v$
after averaging over the choices is at most
$\E[\mathcal L_v(f_m)]\le\beta Z_m\le\beta\,2^{-m/r}$.
\end{proof}

Combining Lemma~\ref{lem:ci-contract} with a recursive call-count
and bit-cost analysis now proves Theorem~\ref{thm:predictor}.

\begin{proof}[Proof of Theorem~\ref{thm:predictor}]
Each round preserves $\mu^\tau$. From any fixed start,
Lemma~\ref{lem:ci-contract} bounds the TV error by
$\beta\,2^{-\ell/r}\le2^{-k}\le\varepsilon$.

\emph{Number of calls.}
Let $B\ge1$ bound the expected number of oracle queries in
Theorem~\ref{thm:twoband} over all $s$ intervals. The bound holds
at entry to each call of \textsc{EvalSpin}, even given the preceding
configuration and the selected edges. Indeed, these fix the kept
spins, and the sampler uses independent randomness under the
resulting pinning extended by $T_a$.

To count calls to the preceding round we condition only on the
information available just before each query. The interval and
input alone determine the remaining graph and strengths. An edge
bit uses no old spin and a field bit uses at most one. In a pin query
at $u$, a previously tested edge requires no reads. Each untested
incident edge $e\in E_j$ requires two reads only on heads of an
independent $(2t_e)$-coin. Thus a pin query makes at most
\[
 4\sum_{e\in E_j:\,u\in e}t_e\le4t_*\le1
\]
calls to the preceding round in conditional expectation. By
Wald's identity, each call makes at most $B$ direct recursive
calls in expectation. This also covers a vertex of $H_j$, where
we make at most one such call.

Let $N_a$ count calls at round $a$. We have $N_\ell=1$.
Applying the conditional bound at entry to each call at round $a$
gives $\E[N_{a-1}]\le B\,\E[N_a]$ for $1\le a\le\ell$. Hence
\[
 \E\left[\sum_{a=0}^\ell N_a\right]\le
 \sum_{a=0}^\ell B^a=(1/\varepsilon)^{O_{q,C,b}(1)}.
\]

\emph{Bit cost.}
To list the neighbors of a remaining vertex, we scan its original
list and omit neighbors in $H_j$ and edges in $E_j$. We can test
membership in $H_j$ by summing the incident strengths in interval
$j$. The strengths have $O(1+L)$ bits by Lemma~\ref{lem:caps},
so we can sum them and sample a field summand as in
Section~\ref{sec:counts}. For $e\in E_j$ both $2t_e$
and $p_e(x)/(2t_e)$ have $O(1+L)$ bits, since $\mathrm e^{J_e(x)}$
is a ratio of products of entries of the interaction matrix.

For a field or edge bit we need bias $1/2+(\log y)/(4D)$
with $D=K$ or $t_e$ and $|\log y|\le D$. Multiplying the
rational factors gives $y$ with $O((1+\Delta)(1+L))$ bits.
Write $\max\{y,1/y\}=2^m(1+x)$ with integer $m\ge0$ and $0\le x<1$.
Then $m+x\le2D$ since $\log(1+x)\ge x/2$ on $[0,1]$.
We choose $z=1$ with probability $m/(2D)$ and $z=x$ with probability
$x/(2D)$. If we choose $z$ and the coin in~\eqref{eq:log-coin}
with argument $z$ gives heads, we return $\one_{\{y>1\}}$;
in all other cases we return a fair bit. The shift from $1/2$ is
$\operatorname{sgn}(\log y)(m\log 2+\log(1+x))/(4D)$, as required.

Thus each oracle query takes $\operatorname{poly}_{q,C,b}(2+\Delta,1+L)$
expected work apart from recursive calls. Wald's identity
and Theorem~\ref{thm:twoband} give the same bound per call.
Including the cost of indexing the $\ell$ rounds and summing
over calls using the bounds on $\E[N_a]$ proves the work bound.
\end{proof}

\section{Local Sampling for Hard-Core and Ising Models}\label{sec:ci-native-binary}

In this section, we prove Theorems~\ref{thm:ci-hardcore}
and~\ref{thm:ci-ising}. After handling forced spins, we apply
\textsc{Draw} to a rescaled spin coin on Weitz's self-avoiding-walk
tree~\cite{weitz,ms,lly}, ensuring that both outcomes have probability
bounded away from zero. Stopping the recursion at two different depths
gives \textsc{ReduceBinary} and \textsc{ApproximateBinary} for
Algorithm~\ref{alg:ci-step} (Section~\ref{subsec:bin-reduction}); we
analyze their operation counts in Section~\ref{subsec:bin-work} and
their sensitivity and approximation error in
Section~\ref{subsec:bin-sens}.

\subsection{Sampling Spins and Rescaled Coins on the Tree}\label{subsec:bin-reduction}

We assume the hypotheses of Theorem~\ref{thm:ci-hardcore}
or~\ref{thm:ci-ising} and write $A$ for the common edge matrix
of the model. Fix a feasible pinning $\tau$. A pinned vertex has
its prescribed spin. At a free vertex we return $0$ for hard-core
with $\lambda=0$, or sample from the normalized site weights for
Ising with $\beta=1$.

In the remaining cases ($\lambda>0$ for hard-core and $\beta\ne1$
for Ising), our reference spin $o_v$ is $0$ for hard-core and a
maximizer of $w_v$ for Ising, breaking ties toward $+1$. We write
$\bar o_v$ for the other spin. The site weights $w_v$, neighbors
$N(v)$, and degrees $d_v\defeq\deg(v)$ always refer to the original
graph.

\paragraph{The tree recursion.}
Each node of the recursion tree is a path $s$ of distinct free
vertices ending at a vertex $v$.
To define its distribution $\mu_s$, we absorb $\tau$ and delete
the vertices preceding $v$ on $s$. A deleted vertex $u$ with
successor $w$ supplies spin $\bar o_u$ toward each remaining
neighbor $i<w$ in vertex name order and $o_u$ toward the others.
We multiply the remaining site weights by the corresponding edge
factors. Thus a deleted vertex may supply different spins along
different edges. In hard-core the all-vacant assignment of the
remaining vertices has positive weight. In Ising all weights are
positive. For $p_s\defeq\mu_s(X_v=\bar o_v)$ we have
$p_{(v)}=\mu_v^\tau(\bar o_v)$ at the root.

Let $F_s$ be the set of \emph{fixed} neighbors of $v$, namely
the pinned and deleted neighbors. For $i\in F_s$, let $\xi_i$
be the pin or the spin supplied toward $v$, respectively. Each
$i\in N(v)\setminus F_s$ gives a child $s_i$ obtained by appending
$i$. A path is \emph{blocked} if we are in hard-core and
$\xi_i=1$ for some $i\in F_s$. Then $p_s=0$. All remaining
paths are \emph{unblocked}.

Let $c_v$ maximize $A(\bar o_v,c)/A(o_v,c)$ over
neighbor spins $c$. The two models use the following parameters.
\[
\begin{array}{c|ccc}
 & c_v & \alpha & \lambda_v \\ \hline
 \text{hard-core} & 0 & 0 & \lambda \\[2pt]
 \text{Ising} & \operatorname{sgn}(\beta-1)\bar o_v & \min\{\beta,\beta^{-1}\}
 & \alpha^{-d_v}w_v(\bar o_v)/w_v(o_v)
\end{array}.
\]
For $i\in F_s$ we set $z_i\defeq\one_{\{\xi_i=c_v\}}$.
For each other neighbor we set $z_i\defeq\mu_{s_i}(X_i=c_v)$. Then
\begin{equation}\label{eq:bin-odds}
 \frac{p_s}{1-p_s}=\lambda_v P_s,\qquad
 P_s\defeq\prod_{i\in N(v)}\bigl[\alpha^2+(1-\alpha^2)z_i\bigr].
\end{equation}
On blocked paths $P_s=p_s=0$. Otherwise we compare the
partition functions with $X_v=\bar o_v$ and $X_v=o_v$. We delete $v$
and switch its spin from $o_v$ to $\bar o_v$ in the incident factors
in increasing order of neighbor name. In hard-core all fixed
neighbors are vacant, so the all-vacant assignment still has
positive weight throughout. Just before switching a nonfixed $i$,
precisely the neighbors preceding $i$ use $\bar o_v$. This gives
the distribution $\mu_{s_i}$ on the remaining vertices.

The ratio of partition functions for this switch is the mean of
$A(\bar o_v,X_i)/A(o_v,X_i)$, using the fixed spin if applicable.
This is $z_i$ in hard-core and
$\alpha^{-1}[\alpha^2+(1-\alpha^2)z_i]$ in Ising. Multiplying
the ratios and including $w_v(\bar o_v)/w_v(o_v)$ gives~\eqref{eq:bin-odds}.

\paragraph{Rescaling the spin probability.}
A \emph{trial} independently selects each neighbor with probability
$1-\alpha^2$ and tests whether all selected spins equal $c_v$.
We sample independently at the child paths, even on repeated visits
to a child. The trial succeeds with probability $P_s$.

Even at an unblocked path, $p_s$ can be arbitrarily small and
$P_s$ can equal one. To meet the marginal lower bound in
Theorem~\ref{thm:exactification}, we rescale $p_s$ as follows.
\begin{equation}\label{eq:bin-extra}
 \pi_v\defeq\frac{2\lambda_v}{1+2\lambda_v},\qquad
 u_s\defeq\frac{p_s}{\pi_v}
     =\frac{(\lambda_v+1/2)P_s}{1+\lambda_vP_s}.
\end{equation}
Since $p_s=\pi_v u_s$, \textsc{Spin} (Algorithm~\ref{alg:ci-binary})
needs a $u_s$-coin only on heads of a $\pi_v$-coin. In hard-core we
postpone even the scan for a blocking neighbor until the first coin
gives heads.

Let $K$ be the sum of a fair bit and, independently, the number
of heads before the first tail in a sequence of independent
$\lambda_v/(1+\lambda_v)$-coins. We return $1$ if at least one of
$K$ independent trials succeeds. A trial with no selected neighbors
succeeds, and $K=0$ gives output $0$. The failure probability is
\[
 \E[(1-P_s)^K]
 = (1-P_s/2)\sum_{k\ge0}
     \frac{\lambda_v^k(1-P_s)^k}{(1+\lambda_v)^{k+1}}
 = \frac{1-P_s/2}{1+\lambda_v P_s}=1-u_s .
\]

\paragraph{Bounds on the coin biases.}
Let $h\defeq\Delta-2\ge1$. The function $(1+a/h)^{h+a}$ decreases in $h$
for $a>0$, since the derivative of its logarithm is
$\log(1+a/h)-a/h<0$. In hard-core
$\lambda\le(1+1/h)^{h+1}/h\le4/h$, so $\Delta\lambda\le12$.
In Ising, Theorem~\ref{thm:ci-ising} gives
$\alpha^{-1}=\max\{\beta,\beta^{-1}\}\le1+2/h$,
so $\alpha^{-\Delta}\le27$ and $\Delta(\alpha^{-1}-1)\le6$.
Since $w_v(\bar o_v)\le w_v(o_v)$ in Ising and $\lambda\le4/h\le4$
in hard-core, $\lambda_v\le27$ in both models.

At an unblocked path each factor of $P_s$ is at least
$(1+2/h)^{-2}$. Indeed, each hard-core child is vacant with probability
at least $1/(1+\lambda)$ by~\eqref{eq:bin-odds}, and
$1+\lambda\le1+4/h\le(1+2/h)^2$. In Ising each factor is at
least $\alpha^2$. Thus $P_s\ge(1+2/h)^{-2\Delta}\ge1/729$.
By~\eqref{eq:bin-extra}, $u_s\ge P_s/2$, while
$1-u_s\ge\Pr[K=0]=1/(2+2\lambda_v)\ge1/56$.
We use $b\defeq1/(2\cdot729)$, so $b\le u_s\le1-b$.

\paragraph{Stopping the recursion.}
The inputs to \textsc{Draw} are now unblocked paths $s$, and
the target at $s$ is a $u_s$-coin. The reduction queries the oracle
$\mathcal S$ after $t$ extensions of the input path. For approximation
we continue to depth $t'$ and use the oracle $\mathcal F$ that
returns independent fair bits. Algorithm~\ref{alg:ci-binary}
specifies the resulting procedures, using the coin-family convention
of Section~\ref{subsec:correction}. Let $\theta\defeq\sqrt{1-\delta/5}$
denote the per-level contraction factor proved in
Lemma~\ref{lem:bin-sens}.

\begin{algorithm}[htbp]
\caption{Sampling spins and rescaled coins on the self-avoiding-walk tree}\label{alg:ci-binary}
\KwIn{A path $s$ ending at $v$, unblocked for \textsc{ReduceBinary} and \textsc{ApproximateBinary}, and depths $t,t'\ge0$.}
\KwOracle{A sampling oracle $\mathcal S$ on unblocked paths $r$, exact if it flips a $u_r$-coin. The oracle $\mathcal F$ returns independent fair bits.}
\KwOut{With the exact oracle, \textsc{Spin} samples $X_v$ under $\mu_s$ and \textsc{ReduceBinary} flips a $u_s$-coin. The bias of \textsc{ApproximateBinary} differs from $u_s$ by at most $(2/b)\theta^{t'}$.}
\textbf{\textsc{Spin}$^{\mathcal S}(s)$}\par
\Indp
\lIf{$\textsc{Flip}(\pi_v)=0$}{\Return $o_v$}
\lIf{$\alpha=0$ and $\exists i\in F_s,\ \xi_i=1$}{\Return $o_v$}
\lIf{$\mathcal S(s)=1$}{\Return $\bar o_v$}
\Return $o_v$\;
\Indm
\textbf{\textsc{ApproximateBinary}$(s)$}\par
\Indp
\Return $\textsc{ReduceBinary}^{\mathcal F}(s,t')$\;
\Indm
\textbf{\textsc{ReduceBinary}$^{\mathcal S}(s,t)$}\par
\Indp
\lIf{$t=0$}{\Return $\mathcal S(s)$}
Let $\mathcal S_{t-1}(r)$ make an independent call to $\textsc{ReduceBinary}^{\mathcal S}(r,t-1)$\;
$K\gets\textsc{Flip}(1/2)$\;
\While{$\textsc{Flip}(\lambda_v/(1+\lambda_v))=1$}{$K\gets K+1$\;}
\For{$j\gets1$ \KwTo $K$}{
 Include each $i\in N(v)$ independently in $S_j$ with probability $1-\alpha^2$\;
 \lIf{$\exists i\in S_j\cap F_s$ with $\xi_i\ne c_v$}{\textbf{continue}}
 $\mathrm{ok}\gets\mathrm{true}$\;
 \ForEach{$i\in S_j\setminus F_s$ in generated order}{
  \lIf{$\textsc{Spin}^{\mathcal S_{t-1}}(s_i)\ne c_v$}{$\mathrm{ok}\gets\mathrm{false}$; \textbf{break}}
 }
 \lIf{$\mathrm{ok}$}{\Return $1$}
}
\Return $0$\;
\Indm
\end{algorithm}

For the analysis we may run all $K$ trials and all child tests in
Algorithm~\ref{alg:ci-binary} even after the output is determined.
We call this the \emph{full evaluation} and write $T_{\mathrm{all}}$
for its number of oracle queries.

With the exact oracle the depth-zero answer has bias $u_s$.
If the reduction is exact at depth $t-1$, then \textsc{Spin}
samples each child spin independently with the required bias.
Hence each trial succeeds with probability $P_s$, giving bias
$u_s$ at depth $t$. Thus \textsc{ReduceBinary} is a local reduction
for the family of $u_s$-coins. The next two lemmas, proved in
Sections~\ref{subsec:bin-work} and~\ref{subsec:bin-sens}, bound its
operation count, sensitivity, and approximation error.

\begin{lemma}[Operations]\label{lem:bin-work}
At depth $t$ we have $\E[T_{\mathrm{all}}^2]\le160^{2t}$. With any
oracle, \textsc{ReduceBinary} uses $O_t(\Delta)$ expected operations
outside the oracle for hard-core and $O_t(1)$ for Ising. Moreover,
flipping a $\pi_v$-coin in Ising takes $O(1)$ expected operations.
\end{lemma}

\begin{lemma}[Effect of the leaves]\label{lem:bin-sens}
The depth-$t$ reduction has total sensitivity at most
$(4/b)\theta^t$. With the fair oracle $\mathcal F$ its TV error
is at most $(2/b)\theta^t$.
\end{lemma}

\begin{proof}[Proof of Theorems~\ref{thm:ci-hardcore} and~\ref{thm:ci-ising}]
Pinned vertices and the cases $\lambda=0$ and $\beta=1$ take $O(1)$
operations as noted above. In the remaining cases we use
\textsc{ReduceBinary} and \textsc{ApproximateBinary} in
Algorithm~\ref{alg:ci-step}, choosing the depths in order so that
\[
 (4/b)\theta^t\le1/4,\qquad M\defeq160^t,\qquad
 (2/b)\theta^{t'}\le\varepsilon\defeq b/(256M^2) .
\]
Both depths depend only on $\delta$. For unblocked paths the
bounds on $u_s$ give~\ref{cond:R1}. Lemmas~\ref{lem:bin-work}
and~\ref{lem:bin-sens} give~\ref{cond:R2} and the required
accuracy. By Lemma~\ref{lem:bin-work} and Cauchy--Schwarz, the fair
oracle uses at most $\E[T_{\mathrm{all}}]\le160^{t'}$ expected flips.
Since \textsc{Draw} treats \textsc{ApproximateBinary} and
\textsc{ReduceBinary} as black boxes and all framework parameters
($q,b,M,\varepsilon$, and hence the internal parameters of
Section~\ref{sec:exactification}) depend only on $\delta$, the
framework overhead is $O_\delta(1)$ operations. Thus~\ref{cond:R3}
and Theorem~\ref{thm:exactification} give an exact $u_s$-coin by
\textsc{Draw} in $O_\delta(\Delta)$ expected operations for
hard-core and $O_\delta(1)$ for Ising.

At a free vertex $v$, we call $\textsc{Spin}^{\textsc{Draw}}((v))$ in
Algorithm~\ref{alg:ci-binary}. At a blocked root this returns $0$.
Otherwise the probability of returning $\bar o_v$ is
$\pi_v u_{(v)}=\mu_v^\tau(\bar o_v)$. For Ising the initial
$\pi_v$-coin also takes $O(1)$ expected operations by
Lemma~\ref{lem:bin-work}. For hard-core only heads require a scan of
the neighbors or a call to \textsc{Draw}; since $\pi_v\le2\lambda$,
the expected cost is $O_\delta(1+\lambda\Delta)=O_\delta(1)$.
In particular, both samplers terminate almost surely.
\end{proof}

\subsection{Work of the Reduction}\label{subsec:bin-work}

We bound the query count of \textsc{ReduceBinary} via its full
evaluation and implement its coin flips and neighbor sampling in
$O(1)$ expected operations for Ising using Poisson thinning.

\begin{proof}[Proof of Lemma~\ref{lem:bin-work}]
\emph{Number of queries.}
We bound the queries and calls of the full evaluation; since the
early-stopping run executes a subset of these calls and the full
evaluation's internal choices do not depend on oracle answers, the
resulting upper bounds hold for any oracle $\mathcal S$. The two
independent summands of $K$ give
$\E[K]=\lambda_v+1/2\le28$ and
$\operatorname{Var}(K)=\lambda_v(1+\lambda_v)+1/4=\E[K]^2$.
Given $K$, each nonfixed neighbor $i$ in each trial is selected
and gives heads in \textsc{Spin} with probability
$(1-\alpha^2)\pi_i$. Let $N$ count these heads
and $m\defeq\E[N]$. In hard-core $(\lambda+1/2)\pi_i=\lambda$
gives $m\le\Delta\lambda\le12$. In Ising $\alpha\ge1-2/\Delta$
gives $m\le\E[K]\Delta(1-\alpha^2)\le28\cdot4=112$.

Given $K$, the indicators are independent with
total mean $mK/\E[K]$ and total variance at most this mean. Since
$\E[K^2]=2\E[K]^2$, we have $\E[N^2]\le m+2m^2\le160^2$.

At depth zero $T_{\mathrm{all}}=1$. For $t\ge1$ we condition on $K$,
the trial sets, and the $\pi_i$-coins at the current path.
For the $j$th head, let $T_j$ be zero if its child is blocked
and otherwise the number of queries of the independent
depth-$(t-1)$ reduction at that child. By Cauchy--Schwarz and
the induction hypothesis,
\[
 \E[T_{\mathrm{all}}^2]\le\E\left[N\sum_{j=1}^N T_j^2\right]
 \le\E[N^2]\,160^{2(t-1)}\le160^{2t}.
\]
Since $\E[N]\le112$, the expected number of calls to
\textsc{ReduceBinary} at depth $j$ below the starting path is at
most $112^j$, giving $O_t(1)$ calls in all.

\emph{Cost of one call.}
We store the path in the dictionary of Section~\ref{sec:notation}.
When we descend from $v$ to $i$, we record $v$ with successor $i$
and reference spin $o_v$, undoing this change on return.
A lookup and a pin probe determine whether a neighbor lies in $F_s$
and, if so, its fixed spin. Thus passing a path to the oracle
takes $O(1)$ operations, independently of its length.

In hard-core all coin biases are explicit. Each trial scans the
neighbor list, and only the $N$ heads can require further scans
to check for blocking. Since both $\E[K]$ and $\E[N]$ are bounded,
each call uses $O(\Delta)$ expected operations outside its child calls.

In Ising we test membership in $F_s$ only for selected neighbors.
We need coins of biases $\pi_v$ and $\lambda_v/(1+\lambda_v)$.
We compare a $w_v(\bar o_v)/w_v(o_v)$-coin with an $\alpha^{d_v}/2$-coin
(an $\alpha^{d_v}$-coin ANDed with an independent fair coin) or an
$\alpha^{d_v}$-coin, respectively. Since $\alpha^{d_v}\ge1/27$,
either comparison takes $O(1)$ expected flips.

Both the $\alpha^{d_v}$-coin and $S_j$ can be generated without
scanning the neighbor list. For $r=1,2$ we select each neighbor
independently with probability $1-\alpha^r$. For $r=1$ we test
whether the set is empty, and for $r=2$ we use it as $S_j$.
At an isolated vertex both sets are empty.

For $d_v>0$, let $x\defeq\alpha^{-1}-1$, so $0<x\le2$ and $d_vx\le6$.
We draw $Z\sim\mathrm{Pois}(6r)$ as in Section~\ref{sec:counts}.
For each of the $Z$ draws, we flip a $(d_vx/6)$-coin and the
coin in~\eqref{eq:log-coin} independently, and on two heads we record
a uniform neighbor index. By Poisson thinning the counts at
distinct indices are independent Poisson variables of mean
\[
  6r\cdot\frac{d_vx}{6}\cdot\frac{\log(1+x)}{x}
     \cdot\frac1{d_v}=r\log(1/\alpha).
\]
Thus each index is absent with probability $\alpha^r$. Keeping
only the first occurrence of each index takes $O(Z^2)$ comparisons,
hence $O(1)$ expected operations.

In particular, a $\pi_v$-coin or a $\lambda_v/(1+\lambda_v)$-coin
in Ising uses $O(1)$ expected operations, so generating $K$ takes
$O(1+\E[K])=O(1)$ expected operations by Wald's identity. Generating
the $K$ sets $S_j$ likewise costs $O(\E[K])=O(1)$ expected operations,
and testing membership in $F_s$ and flipping $\pi_i$ for each
selected neighbor $i\in S_j$ costs $O(1)$ expected operations per
selected neighbor, with $\E\bigl[\sum_{j=1}^K|S_j|\bigr]\le\E[K]\Delta(1-\alpha^2)\le112$.
Hence each call in Ising takes $O(1)$ expected operations outside its
child calls. Applying Wald's identity (Section~\ref{sec:notation}) over
the $O_t(1)$ expected calls in the full evaluation yields the claimed
bounds for both models.
\end{proof}

\subsection{Sensitivity and Approximation Error}\label{subsec:bin-sens}

We bound the effect of changing the leaf biases using log odds for
Ising and the potential of Li, Lu, and Yin~\cite{lly} for hard-core.

\begin{proof}[Proof of Lemma~\ref{lem:bin-sens}]
Starting at the given unblocked path, we extend only to
unblocked children. At each leaf $r$ reached after $t$ extensions
we answer queries by independent coins of bias $x_r\in(0,1)$.
Let $x_s$ be the resulting output mean at each unblocked internal
path $s$. We regard $p_s$ and $z_i$ as functions of the leaf
biases. At an unblocked path ending at $v$ we have $p_s=\pi_v x_s$,
and on blocked paths $p_s=0$. For a child $s_i$, $z_i$ equals
$p_{s_i}$ if $c_v=\bar o_i$ and $1-p_{s_i}$ otherwise. Fixed
neighbors keep their indicators.
The trial calculation gives~\eqref{eq:bin-odds} at each internal
path, with $0<x_s<1$ on unblocked paths.

\emph{Sensitivity as a derivative.}
In the full evaluation each trial is the AND of its tests and
the reduction is the OR of its trials. A test of a child coin
uses its bit if $c_v=\bar o_i$ and negates it otherwise. All
occurrences of a leaf $r$ therefore affect the output in the
same direction $e_r\in\{\pm1\}$, the product of the signs along
the path, with $-1$ for each negation.

We assign independent random choices to each trial and each child
occurrence in the full evaluation, revealing them only as needed.
A bit is \emph{pivotal} if flipping it changes the output.
Every pivotal bit is queried, since changing an unread bit leaves
the execution unchanged. At query $j$ we compare both answers using
the same choices at every other occurrence. The outputs differ
exactly when this bit is pivotal, always in direction $e_r$.
Thus $D(\mathcal K_j)$ is its conditional pivotal probability.
Summing and averaging gives the expected number of pivotal bits.

We set $x_r=u_r+e_r\eta$, use a dot for differentiation in $\eta$,
and fix all random choices in the full evaluation except the oracle
bits. The conditional output mean is multilinear in their individual
biases. Each partial derivative is the difference of the means with
that bit set to $1$ and $0$, hence $e_r$ times its conditional pivotal
probability. By the chain rule, the conditional derivative in $\eta$
is the conditional expected number of pivotal occurrences. For
$|\eta|<b$ we have $x_r\in(0,1)$ and this derivative lies in
$[0,T_{\mathrm{all}}]$. Since $\E[T_{\mathrm{all}}]\le160^t<\infty$
by Lemma~\ref{lem:bin-work} and Cauchy--Schwarz, dominated convergence
gives $\dot x_{\mathrm{root}}(0)=\E\bigl[\sum_{j=1}^T D(\mathcal K_j)\bigr]$.

\emph{Contraction.}
We now allow arbitrary differentiable changes in the leaf biases.
At each unblocked path we measure the rate of change by
\[
 L_s\defeq\frac{|\dot x_s|}{x_s^a(1-p_s)},\qquad
 a\defeq\begin{cases}1&\text{in Ising},\\1/2&\text{in hard-core}.\end{cases}
\]
Below $i$ ranges over unblocked children. We write $p_i,L_i$
for $p_{s_i},L_{s_i}$.
In Ising $L_s$ is the absolute derivative of the log odds
in~\eqref{eq:bin-odds}. Since $z_i$ equals $p_i$ or $1-p_i$, we have
$|\dot z_i|=|\dot p_i|=z_i(1-z_i)L_i$, and therefore
\[
 L_s\le\sum_i
 \frac{(1-\alpha^2)z_i(1-z_i)}{\alpha^2+(1-\alpha^2)z_i}\, L_i .
\]
By $(\alpha-(1+\alpha)z_i)^2\ge0$, each coefficient is at most
$(1-\alpha)/(1+\alpha)=|\beta-1|/(\beta+1)$. The interval in
Theorem~\ref{thm:ci-ising} is equivalent to
$(\Delta-1)|\beta-1|/(\beta+1)\le1-\delta$.
Thus any group of at most $\Delta-1$ coefficients sums to at most
$1-\delta\le\theta$.

In hard-core, $L_s$ is $\sqrt{x_s}$ times the absolute derivative
of the log odds. Differentiating $\log\lambda+\sum_i\log(1-p_i)$ and using that
$\pi_v$ is common to all vertices gives
\[
 L_s\le\sqrt{x_s}\sum_i\frac{|\dot p_i|}{1-p_i}
     =\sum_i\sqrt{p_s p_i}\,L_i .
\]
For any group of at most $d\defeq\Delta-1$ children we pad the
probabilities $p_1,\ldots,p_d$ with zeros. Then
$R\defeq p_s/(1-p_s)\le\lambda\prod_{i=1}^d(1-p_i)$ (since any
omitted child factors $1-p_j$ are at most $1$).
The $d+1$ numbers $d\sum_i p_i-1$ and $d(1-p_i)$
for $i\in[d]$ have average $d-1$. If the first is nonnegative,
AM--GM and the threshold assumption give
\[
 \Bigl(d\sum_{i=1}^d p_i-1\Bigr)R
 \le\lambda\,\frac{(d-1)^{d+1}}{d^d}
 =\frac{\lambda}{\lambda_c(\Delta)}\le1-\delta .
\]
If the first number is negative, the left side is nonpositive.
Since $p_s=R/(1+R)$, Cauchy--Schwarz and
$R\le\lambda\le4$ now give
\begin{align*}
 \left(\sum_{i=1}^d\sqrt{p_s p_i}\right)^2
 &\le p_s d\sum_{i=1}^d p_i
 =\frac{R+R(d\sum_{i=1}^d p_i-1)}{1+R}\\
 &\le 1-\frac{\delta}{1+R}\le\theta^2 .
\end{align*}

\emph{From the leaves to the root.}
The bound below holds trivially for $t=0$ since $4/b>1$, so assume
$t\ge1$. Every nonroot path has at most $\Delta-1$ children since
its predecessor is fixed. Thus $L_s$ is at most $\theta$ times the
largest child value, or zero at an internal path with no unblocked
children. At the root we split the children into at most two such
groups, giving a factor $2\theta$. At a leaf with $x_r\in[b,1-b]$ we
have $x_r^a(1-p_r)\ge x_r(1-x_r)\ge b/2$. Iterating from depth
$t$ to the root gives, with an empty maximum taken to be zero,
\[
 |\dot x_{\mathrm{root}}|\le L_{\mathrm{root}}
 \le(4/b)\theta^t\max_r|\dot x_r|.
\]
At the exact biases the directions $e_r$ give the claimed
sensitivity bound.

By~\eqref{eq:bin-odds}--\eqref{eq:bin-extra}, $x_{\mathrm{root}}$ is
a smooth rational function of the finitely many leaf biases on $(0,1)$
with $x_{\mathrm{root}}(0)=u_{\mathrm{root}}$. Along
$x_r=(1-\eta)u_r+\eta/2$ for $0\le\eta\le1$, every leaf stays in
$[b,1-b]$ and has speed at most $1/2$. Since
$\TV(\operatorname{Ber}(p),\operatorname{Ber}(q))=|p-q|$,
integrating gives the TV error bound $(2/b)\theta^t$ for fair answers.
\end{proof}
\section{Local Sampling for Matchings}\label{sec:mat}

In this section, we prove Theorem~\ref{thm:mat-local}. To test
whether a queried edge $vw$ is matched, we sample the partner of $v$
by correcting the first step of a walk on Godsil's path
tree~\cite{godsil1981}. Section~\ref{subsec:mat-reduce} formulates
the path-tree walk (constructed in Appendix~\ref{app:mat-predict}),
and Section~\ref{subsec:mat-exact} corrects its first step to obtain
an exact online sampler.

\subsection{A Walk on the Path Tree}\label{subsec:mat-reduce}

Given a feasible pinning $\sigma$, let $G$ be the graph obtained by
deleting edges pinned to $0$ and both endpoints of edges pinned to $1$.
Restoring the forced edges multiplies all weights by the same factor.
Hence it suffices to sample a matching of $G$. We implement these
deletions locally. Testing whether a vertex survives takes one scan
of its incident edges for a pin to $1$, so listing its neighbors in
$G$ takes $O(\Delta^2)$ probes.

For $s=(G,v)$, let $m_s(u)$ be the probability that $v$ is unmatched
at activity $u>0$. Relative to leaving $v$ unmatched, matching it to
$v_i$ has weight $u m_{s_i}(u)$, where $s_i=(G-v,v_i)$, since
$v_i$ must be unmatched in $G-v$. This gives the recursion of
Bayati et al.~\cite[Proposition~3.1]{bgknt}
\begin{equation}\label{eq:mat-vac}
 m_s(u)=\frac1{1+u\sum_{v_i\in N_G(v)}m_{s_i}(u)} .
\end{equation}

Each descent deletes a vertex, so unrolling the recursion gives
a finite path tree. We add a leaf $w$ of weight
$m_w(u)\defeq1/u$ for the unmatched choice at every node,
including isolated vertices, so every original node $(G',v')$ is
internal and every leaf is an added unmatched leaf. For each child
$w$ we now have
\begin{equation}\label{eq:mat-choice}
 m_s(u)=\frac1{u\sum_w m_w(u)},\qquad
 \Pr[\text{choose }w]=u m_s(u)m_w(u).
\end{equation}
The walk carries a nonempty bit string at each visited node $s$.
We include the string in $s$ and denote its last bit by $t_s$.
When the walk proposes a child together with its string, we
write $i$ for the pair and $\bar i$ for the child alone.

\begin{definition}[Walk on the path tree]\label{def:mat-level}
For $u>0$ and $0<\rho<1$, a walk specifies an initial nonempty bit
string for the root and, at every reachable internal node $s$
(including its bit string, with last bit $t_s$), a procedure
$\textsc{WalkStep}(s)$ proposing a child-string pair $i$ (with
child $\bar i$) with probability $Q_s(i)$. We require positive
values $V_s$ on reachable nodes satisfying
\begin{equation}\label{eq:mat-normalization}
 V_s=\frac{\rho^{-t_s}}u\quad\text{at leaves},\qquad
 \sum_{i:\bar i=w}\frac{Q_s(i)}{V_i}=u\rho V_s
 \quad\text{for each child }w\text{ of an internal node }s.
\end{equation}
\end{definition}

Dividing by $V_i$ gives each child the same total weight.
We use $V$ only in the analysis. Appendix~\ref{app:mat-predict}
constructs the walk and its initial string by \textsc{BuildWalk}.

\begin{lemma}[Constructing the walk]\label{lem:mat-predict}
For fixed rational $\lambda>0$ and integer $\Delta\ge1$,
$\textsc{BuildWalk}(\lambda,\Delta)$ constructs a walk at $u=\lambda$
with rational $\rho$ satisfying
\[
 \frac1\rho-1\le\frac1{2(1+\lambda\Delta)} .
\]
On any graph of maximum degree at most $\Delta$, the construction
work (in particular $\operatorname{len}(\rho)$) and the expected
work of any single step, uniformly over reachable internal nodes,
are at most
\[
 \exp\left(\frac{(\log\Delta)^2}{8\log 2}
         +O_\lambda\bigl(\log(2+\Delta)\log\log(3+\Delta)\bigr)\right).
\]
\end{lemma}

\subsection{Correcting the First Step}\label{subsec:mat-exact}

Write $m_s\defeq m_s(\lambda)$, independent of the string.
By~\eqref{eq:mat-normalization}, accepting proposal $i$ with
probability $m_i/V_i$ would give the weights in~\eqref{eq:mat-choice}
after normalization. To implement this test we ask $i$ for a bit
$B_i$ with $\E[\rho^{B_i}]=m_i/V_i$. We accept with probability
$\rho^{B_i}$ and pass the complementary bit to the parent.
Algorithm~\ref{alg:sample-edge} implements this procedure.

\begin{algorithm}[htbp]
\caption{\textsc{SampleEdge} and \textsc{Choose} for matchings}\label{alg:sample-edge}
\KwIn{An edge $e=vw$, rational activity $\lambda>0$, and degree bound $\Delta\ge1$.}
\KwOracle{Degree, indexed neighbor, and edge pin probes for a feasible pinning $\sigma$ augmented by earlier answers.}
\KwOut{The inclusion bit of $e$ given $\sigma$.}
\textbf{\textsc{SampleEdge}$(e,\sigma)$}\par
\Indp
\lIf{$e\in\operatorname{dom}(\sigma)$}{\Return $\sigma(e)$}
\If{$\{v,w\}\not\subseteq V(G)$}{
 $\sigma(e)\gets0$\;
 \Return $0$\;
}
$(\mathcal L,\rho)\gets\textsc{BuildWalk}(\lambda,\Delta)$\;
$s\gets((G,v),\text{initial string of }\mathcal L)$\;
$(i,\cdot)\gets\textsc{Choose}(s)$\;
$\sigma(e)\gets\one_{\{\bar i=(G-v,w)\}}$\;
\Return $\sigma(e)$\;
\Indm
\textbf{\textsc{Choose}$(s)$}\par
\Indp
\lIf{$s$ is a leaf}{\Return $(s,t_s)$}
\While{true}{
 $i\gets\mathcal L.\textsc{WalkStep}(s)$\;
 $(\cdot,B_i)\gets\textsc{Choose}(i)$\;
 \lIf{$\textsc{Flip}(\rho^{B_i})=1$}{\Return $(i,1-B_i)$}
}
\Indm
\end{algorithm}

In Algorithm~\ref{alg:sample-edge}, we maintain temporary vertex
deletions in the dictionary of Section~\ref{sec:notation} and undo
them in reverse order on return using a stack; each retry uses
independent randomness at the same node. We now prove
Theorem~\ref{thm:mat-local}.

\begin{proof}[Proof of Theorem~\ref{thm:mat-local}]
\emph{Exactness.}
If $e\in\operatorname{dom}(\sigma)$ or an endpoint of $e$ is already
matched by a $1$-pin, \textsc{SampleEdge} immediately returns the
forced bit. Otherwise we prove by induction up the path tree that
\textsc{Choose} in Algorithm~\ref{alg:sample-edge} terminates almost
surely and returns a bit $B_s$ with $\E[\rho^{B_s}]=m_s/V_s$. At a
leaf this ratio is $\rho^{t_s}$. At an internal node, conditional on
proposal $i$, the induction hypothesis ensures that the child call
terminates almost surely and gives acceptance probability $m_i/V_i$.
Thus one trial proposes and accepts child $w$ with probability
\[
 \sum_{i:\bar i=w} Q_s(i)\frac{m_i}{V_i}
 =\lambda\rho V_s m_w .
\]
Summing over $w$ gives the acceptance probability
$a_s\defeq\lambda\rho V_s\sum_w m_w=\rho V_s/m_s$.
Each trial succeeds with probability at least $\rho$ (since
$\rho^{B_i}\ge\rho$ in Algorithm~\ref{alg:sample-edge}), so the
call terminates almost surely. For either value of $B_i$, the
product $\rho^{B_i}\rho^{1-B_i}$ equals $\rho$. Conditioning
on acceptance therefore gives
\[
 \E[\rho^{B_s}]=\frac{\rho}{a_s}=\frac{m_s}{V_s},\qquad
 \Pr[\bar i=w]=\frac{\lambda\rho V_s m_w}{a_s}=\lambda m_s m_w .
\]
By~\eqref{eq:mat-choice} the root call thus samples the partner
of $v$. We store only the queried edge bit, as required for the
chain rule in Section~\ref{sec:notation}.

\emph{Expected work.}
Each trial makes at most one call at an internal child. The
accepted trial makes none when it chooses the added leaf, with
probability $m_s\ge1/(1+\lambda\Delta)$. The expected number
of calls at internal children is therefore at most
\[
 \frac1{a_s}-m_s\le\frac1\rho-m_s
 \le1-\frac1{2(1+\lambda\Delta)} .
\]
Let $W$ bound the expected work of one call to \textsc{Choose}
apart from its internal children. Each of the at most $1/\rho$
expected trials uses one walk step, and constructing the walk covers
writing $\rho$ for the acceptance test; by Wald's identity, $W$
satisfies the bound of Lemma~\ref{lem:mat-predict} up to a polynomial
factor in $2+\Delta$. The recursion work argument of
Section~\ref{sec:notation} bounds the total expected work of
\textsc{Choose} by $2(1+\lambda\Delta)W$, and \textsc{SampleEdge}'s
initial $O(\Delta)$ endpoint check and single \textsc{BuildWalk} call
add at most $O(\Delta)+W$. Polynomial factors add only
$O_\lambda(\log(2+\Delta))$ to the exponent, and costs add over the
$k$ queries. The lower bound is the $k=1$ unpinned case of
Theorem~\ref{thm:mat-lower} in Section~\ref{sec:mat-lower}.
\end{proof}

\section{Lower Bounds}\label{sec:barriers}

In this section, we prove our probe lower bounds: without marginal
boundedness (Theorem~\ref{thm:obstruction}, Section~\ref{sec:obstruction}),
at the hard-core and Ising tree uniqueness thresholds
(Theorem~\ref{thm:critical}, Section~\ref{sec:critical}), and for
matchings (Theorem~\ref{thm:mat-lower} and the $O(\Delta)$-vertex
bounds, Section~\ref{sec:mat-lower}). We begin with a general
probe-charging lemma used throughout.

We charge probes to changes in the requested marginal. Fix a
query and a reference input. For each $i$ consider two inputs
agreeing with the reference on all public data and outside a
set $D_i$ of probe entries. Let $P_i,Q_i$ be their target
distributions. On the reference input let $N$ count distinct
entries probed in $\bigcup_iD_i$.

\begin{lemma}[Probe bound]\label{lem:probe}
If each entry belongs to at most $r$ sets $D_i$ and the TV
error on each input is at most $\varepsilon$, then
\begin{equation}\label{eq:probe-sets}
 r\E[N]\ge\sum_i\bigl(\TV(P_i,Q_i)-2\varepsilon\bigr).
\end{equation}
\end{lemma}
\begin{proof}
For each $i$ we use the same random bits on the reference input
and both alternatives. All three executions agree unless the
reference execution probes $D_i$. The probability that it probes
$D_i$ is at least the TV distance between the two output
distributions, hence at least $\TV(P_i,Q_i)-2\varepsilon$.
Summing counts the expected number of sets hit, at most $r\E[N]$.
\end{proof}

\subsection{Coupling Independence without a Marginal Lower Bound}\label{sec:obstruction}

To prove Theorem~\ref{thm:obstruction}, we construct a model on spins
$\{0,1\}$ in which changing one pin causes few disagreements in
expectation, yet many disjoint sets of pins can each change the root
marginal by a constant. We join all siblings in a complete $m$-ary
tree of height $h\ge2$, with $m\ge2$ even; since each non-root
internal vertex has $1$ parent, $m-1$ siblings, and $m$ children,
the maximum degree is $\Delta=2m$. Both spins have unit site weight.
Disagreements have weight one, and agreements have weight $1/2$
between siblings and $s\in(0,1)\cap\mathbb Q$ between parent and child.

Let $\Gamma\defeq\log4$ and $a\defeq-2\log s$. If the parent has spin $P$
and $K$ children have spin $1$, there are
$\binom K2+\binom{m-K}2$ agreeing sibling pairs and
$m/2+(2P-1)(K-m/2)$ agreeing parent--child pairs.
Thus each such configuration has clique weight proportional to
\begin{equation}\label{eq:ci-unit}
 \exp\!\left(-\frac{\Gamma}{2}\Bigl(K-\frac{m}{2}\Bigr)^2
             -\frac{a}{2}(2P-1)\Bigl(K-\frac{m}{2}\Bigr)\right).
\end{equation}
With the parent free, let $Z\defeq K-m/2$. Comparing the two
weights for each configuration of the children gives
\begin{equation}\label{eq:ci-parent}
 \frac{\Pr[P=0]}{\Pr[P=1]}=B\,\E[\mathrm e^{aZ}\mid P=1].
\end{equation}
Here $B$ is the ratio of exterior partition functions for parent
spins $0$ and $1$, including edges from the parent to the exterior
of its subtree. Thus $B=1$ when we work only in this subtree.
Both identities hold with arbitrary other pins.

\begin{lemma}[Coupling independence of the tree of cliques]\label{lem:ci-clique-tree}
If $a<1/4$, then for all even $m\ge2$ and all $h\ge2$ the model is
$2/(1-4a)$-coupling independent.
\end{lemma}

We first prove Theorem~\ref{thm:obstruction} assuming
Lemma~\ref{lem:ci-clique-tree}. For the prescribed $C_*>2$ we fix
$s$ sufficiently close to $1$ that $a<1/4$ and $2/(1-4a)\le C_*$.
For height $h$ we take
\[
 \theta\defeq a/4,\qquad k\defeq\lceil\theta^{-2h}\rceil,\qquad
 m\defeq4k^2,\qquad \Delta=2m .
\]

We pin all leaves, labeling spin $1$ by $+1$ and spin $0$ by $-1$.
Working upwards, we give a parent label $+1$ if exactly $m/2-k$
children have label $+1$, and label $-1$ if exactly $m/2+k$ do.
A pinning is \emph{balanced} if every vertex receives a label.
Either root label is possible by choosing the child labels down the tree.

\begin{proof}[Proof of Theorem~\ref{thm:obstruction}]
A balanced pinning predicts the root spin, and many disjoint
changes reverse this prediction.

\emph{Effect of the labels.}
Let $u_v$ be the log odds of spin $1$ at $v$ in its subtree with
the given leaf pins. At height $j\in[h]$, we claim that $u_v$ has
the sign of the label and magnitude at least $ak\theta^{j-1}$.
At height one, $u_v=-a(K-m/2)=\pm ak$ by~\eqref{eq:ci-unit}.

Suppose the claim holds at height $j<h$ and let $D\defeq ak\theta^{j-1}$.
By spin symmetry it suffices to consider a parent $v$ of label $-1$.
Its $m/2+k$ children of label $+1$ have log odds $u_i\ge D$.
In the subtree at $v$ we condition on $P=1$.
Flipping such a child $i$ from $0$ to $1$ multiplies the weight
of the child configuration by $\exp(u_i-\Gamma(Z+1/2)-a/2)$
by~\eqref{eq:ci-unit}. Pairing configurations thus gives
\[
 \E[\mathrm e^{-\Gamma Z}\one_{\{X_i=0\}}\mid P=1]
 =\mathrm e^{-u_i+(\Gamma+a)/2}\Pr[X_i=1\mid P=1].
\]
If all $m/2+k$ children of label $+1$ have spin $1$, then
$Z\ge k$. Otherwise at least one of the indicators on the
left equals one. Summing therefore gives
\[
 \E[\mathrm e^{-\Gamma Z}\mid P=1]
 \le \mathrm e^{-\Gamma k}+m\mathrm e^{-D+(\Gamma+a)/2}
 \le \mathrm e^{-D/2}
\]
for large $h$, since $a\sqrt k\le D\le ak$ and $m=4k^2$.
Applying Jensen's inequality to $\mathrm e^{-\Gamma Z}$ gives
$\E[Z\mid P=1]\ge D/(2\Gamma)$. By~\eqref{eq:ci-parent} and Jensen's
inequality again, since $2\Gamma=4\log 2<4$,
\[
 -u_v=\log\E[\mathrm e^{aZ}\mid P=1]
 \ge a\E[Z\mid P=1]\ge aD/(2\Gamma)\ge\theta D .
\]
This proves the claim. The root probabilities of spin $1$ under
opposite labels differ by at least $\tanh(ak\theta^{h-1}/2)>3/4$
for large $h$.

\emph{Disjoint changes.}
We fix a balanced leaf pinning. At each internal vertex, among
its $m/2+k$ children with the majority label we choose $k$
disjoint groups of size $2k$. Reversing one group interchanges
the two counts and reverses the parent's label.
For each word in $[k]^h$, we retain the root and, at each retained
vertex of depth $j-1$, the group indexed by the $j$th letter.
Flipping the retained leaves reverses one group at each retained
parent of leaves. Repeating the argument up the tree reverses
every retained label while preserving balance. The $k^h$ leaf sets
are disjoint since two words separate at their first differing letter.

By Lemma~\ref{lem:ci-clique-tree} the system is $C_*$-coupling
independent. We pair the original pinning with each of the flips.
The graph, weights, and pin locations are unchanged.
Thus Lemma~\ref{lem:probe} gives at least
$(3/4-2/10)k^h=\exp(\Omega_{C_*}((\log\Delta)^2))$ expected pin
probes, since $\log\Delta=\Theta(\log k)$ and $h=\Theta_{C_*}(\log k)$.
\end{proof}

\paragraph{Coupling the siblings.}
To prove Lemma~\ref{lem:ci-clique-tree}, we first couple two sets
of children of spin $1$ by rearranging only the children on which
they disagree.
For $\ell\ge0$, $z\in(0,\infty)^\ell$, and $t\in\mathbb R$, let
$S_t$ be a random subset of $[\ell]$, with each $S$ of weight
$\exp(t|S|-\frac{\Gamma}{2}|S|^2)\prod_{i\in S}z_i$.
By~\eqref{eq:ci-unit}, given the parent spin $P$, the set of free
children of spin $1$ has this distribution with $t=a(1-P)$. Here $z$
absorbs the linear terms independent of $P$, the pinned children,
and the subtrees of the free children.

\begin{lemma}[Sibling spins under a common field]\label{lem:ci-siblings}
For $0\le u\le\Gamma$ we can couple $S_{t-u}\subseteq S_t$
so that they differ by at most one element and
$\Pr[S_{t-u}\ne S_t]\le u$.
\end{lemma}
\begin{proof}
We first draw $S,S'$ independently at fields $t,t-u$. Fix their
intersection $I$ and symmetric difference $D$ and write $n\defeq|D|$.
In the product of the two weights each $z_i$ occurs a fixed
number of times. Thus $J\defeq|S|-|S'|$ has conditional masses
\[
 p_j\propto\binom n{(n+j)/2}\exp(-\Gamma j^2/4+uj/2)
 \quad(j=-n,-n+2,\ldots,n).
\]
For positive $j$ in the support,
\[
 \frac{p_j}{p_{-j}}=\mathrm e^{uj}\ge1,\qquad
 \frac{p_j}{p_{2-j}}=\frac{n+2-j}{n+j}\,\mathrm e^{(u-\Gamma)(j-1)}\le1.
\]
Pairing masses across $0$ and $1$, respectively, shows that
$J$ stochastically dominates $-J$ and is dominated by $2-J$.
A common uniform quantile therefore gives $X\sim J$ and
$Y\sim-J$ with $Y\le X\le Y+2$.

To $I$ we now add the first $(n+X)/2$ and $(n+Y)/2$ elements
of a common uniform permutation of $D$, respectively. Each set
has the correct conditional distribution since, given its size,
the part in $D$ was uniform. The sets are nested and differ by
at most one element.

The same comparisons bound the variance. For the original
independent draws at $u=0$, we have $\Gamma=\log 4$ so
$p_j/p_{2-j}\le 4^{-(j-1)}$ for $j>0$. By symmetry and
$j^2\le4^{j-1}$,
\[
 \tfrac12\E[J^2\mid I,D]=\sum_{j>0}j^2p_j
 \le\sum_{j>0}p_{2-j}\le1 .
\]
Since $\operatorname{Var}(K_t)=\tfrac12\E[J^2]$ for
$K_t\defeq|S_t|$, this bounds $\operatorname{Var}(K_t)$ by one.
Differentiating its mean gives
$\frac{\mathrm d}{\mathrm dt}\E[K_t]=\operatorname{Var}(K_t)$.
Since the coupled sizes differ by zero or one, integration gives
$\Pr[S_{t-u}\ne S_t]=\E[K_t]-\E[K_{t-u}]\le u$.
\end{proof}

\begin{proof}[Proof of Lemma~\ref{lem:ci-clique-tree}]
We first couple the clique containing the changed vertex.
Let $C$ be the largest minimum coupling cost in~\eqref{eq:ci}
over all pinnings and free vertices of this tree. Fix a maximizing
pinning $\tau$ and vertex $v$, and compare $X_v=c$ for $c=0,1$.

Unless $v$ is the root, we first couple its parent and siblings.
Given $c$ and the parent spin $P$, the free siblings of spin $1$
have the distribution of $S_{a(1-P)-\Gamma c}$, with $z$ independent
of $P,c$ by~\eqref{eq:ci-unit}. Let $P_c$ be the parent spin given $X_v=c$.

Suppose the parent is free and $r$ siblings are pinned to $1$.
Given $P=1$ and $X_v=c$, the count of children of spin $1$ is
$K^{(c)}\defeq r+c+|S_{-\Gamma c}|$. Lemma~\ref{lem:ci-siblings} couples
these counts so that $0\le K^{(1)}-K^{(0)}\le1$. Thus the expectation
in~\eqref{eq:ci-parent} increases by a factor in $[1,\mathrm e^a]$
when $v$ changes from $0$ to $1$. Since $B$ stays fixed, the
parent's log odds of spin $1$ decrease by an amount in $[0,a]$.

A common uniform draw couples the parent spins $P_1\le P_0$
with $\Pr[P_1\ne P_0]\le a/4$, since the logistic function has
derivative at most $1/4$. For a pinned parent we have $P_1=P_0$.
Given this pair, the field for the siblings decreases by
$\Gamma+a(P_1-P_0)\in[0,\Gamma]$. Lemma~\ref{lem:ci-siblings}
then gives at most one sibling disagreement.

At most two spins among $v$ and its siblings disagree.
Given these spin pairs we couple their children independently
across parents. At a disagreement Lemma~\ref{lem:ci-siblings}
with $u=a$ gives at most $a$ expected disagreements among the
children. At an agreement we use identical samples.

Each remaining part attaches through one exposed vertex $w$,
either the parent of $v$ or one of these children. Given the exposed
spins we couple these parts independently. At an agreement we again
use identical samples. At a disagreement we restrict an optimal
coupling under $\tau,w=0$ and $\tau,w=1$ to this part, including
$w$. This costs at most $C$ and gives the required marginals by
conditional independence given $w$. We have at most $a/4$ expected
disagreements at the parent and $2a$ among the children. Hence
\[
 C\le 2+(a/4+2a)C\le2+4aC ,
\]
which proves the lemma.
\end{proof}
\subsection{Probe Lower Bounds at the Tree Uniqueness Threshold}\label{sec:critical}

We now prove Theorem~\ref{thm:critical}, note the necessity of the
$\delta$-dependence in Theorem~\ref{thm:ci-ising}, and extend the
critical lower bound to unpinned inputs in Remark~\ref{rem:no-pins}.
For two states, Lemma~\ref{lem:probe} yields a column sum bound on
the \emph{influence matrix}. For hard-core with $\lambda>0$ or
zero-field Ising, let $X\sim\mu$ with the spins labeled $0,1$
and define
\[
 \mathcal I_\mu(u,v)\defeq
 \Pr[X_v=1\mid X_u=1]-\Pr[X_v=1\mid X_u=0].
\]
Including the diagonal ones shifts the eigenvalues in the convention
of Anari, Liu, and Oveis Gharan~\cite{alo} up by one.

Let $N_v$ count the distinct pin probes when sampling $v$ without
pins. For $u\ne v$, the marginals at $v$ under pins $X_u=0$ and
$X_u=1$ differ by $|\mathcal I_\mu(u,v)|$ in TV. Only the pin probe at
$u$ distinguishes the two inputs. For TV error at most
$\varepsilon$ under every feasible pinning, Lemma~\ref{lem:probe} gives
\begin{equation}\label{eq:read}
 \E[N_v]\ge\sum_{u\ne v}|\mathcal I_\mu(u,v)|-2\varepsilon(n-1).
\end{equation}

The critical eigenvalue lower bounds follow from Ju, Liu, and
Yin~\cite[Theorem~1.10]{jly} for hard-core (for every $n\ge\Delta+1$)
and from Chen, Chen, Yin, and Zhang~\cite[Theorem~5.2 and
Corollary~5.3, arXiv~v3]{ccyz} for zero-field Ising (for even $n$,
where their critical inverse temperatures $\pm\tfrac12\log(\Delta/(\Delta-2))$
correspond to $\beta=\Delta/(\Delta-2)$ or its reciprocal; for odd $n$
we add an isolated vertex, preserving the original block).

\begin{proposition}[Critical influence eigenvalues~\cite{jly,ccyz}]\label{prop:critical-eigs}
Fix an integer $\Delta\ge3$ and either the critical hard-core model
$\lambda=\lambda_c(\Delta)$ or the critical zero-field Ising model
$\beta\in\{\Delta/(\Delta-2),(\Delta-2)/\Delta\}$. For every
sufficiently large $n$, there exists an $n$-vertex graph of maximum
degree at most $\Delta$ whose influence matrix $\mathcal I_\mu$ has
an eigenvalue $\rho=\Omega_\Delta(\sqrt n)$.
\end{proposition}

\begin{proof}[Proof of Theorem~\ref{thm:critical}]
The maximum absolute column sum of a matrix bounds the modulus
of every eigenvalue. Applying this to $\mathcal I_\mu-I$ on
the graph of Proposition~\ref{prop:critical-eigs} gives a vertex $v$
with $\sum_{u\ne v}|\mathcal I_\mu(u,v)|\ge|\rho-1|$.
At $\varepsilon=1/n$ the error term in~\eqref{eq:read} is at most
two, leaving $\Omega_\Delta(\sqrt n)$ expected pin probes.
\end{proof}

\paragraph{Dependence on $\delta$.}
The dependence on $\delta$ in Theorem~\ref{thm:ci-ising} is
necessary even at zero field. Consider a complete $d$-ary tree of
height $h$ with $d\defeq\Delta-1$.
Each child agrees with its parent with probability $\beta/(1+\beta)$,
since flipping the whole subtree preserves its internal weights.
By spin symmetry, $\mathcal I_\mu(u,v)=\mathcal I_\mu(v,u)$, and
each edge multiplies the absolute influence by
$|\beta-1|/(\beta+1)=(1-\delta)/d$ at either endpoint in
Theorem~\ref{thm:ci-ising}. Summing over the $d^j$ vertices at
distance $j$ from the root $v$,~\eqref{eq:read} gives for exact sampling
$\E[N_v]\ge\sum_{j=1}^h(1-\delta)^j\to(1-\delta)/\delta$ as $h\to\infty$.

\begin{remark}[Sampling without pins]\label{rem:no-pins}
Suppose the sampler has TV error at most $1/n$ on every
unpinned input. Fix the critical graph of
Proposition~\ref{prop:critical-eigs} and the vertex $v$ above.
For each $u\ne v$, let $s_u$ be the TV change at $v$ under the
following modification, with all public parameters fixed.

\emph{Hard-core.}
We delete the edges incident to $u$, preserving the
order of all remaining lists. This has the same effect at $v$ as
conditioning on $X_u=0$. Hence
$s_u=\Pr[X_u=1]|\mathcal I_\mu(u,v)|$.
Each neighbor is vacant with conditional probability at least
$1/(1+\lambda)$ given any earlier vacancies. When all are vacant,
$u$ is occupied with probability $\lambda/(1+\lambda)$.
Thus $\Pr[X_u=1]\ge\lambda(1+\lambda)^{-\Delta-1}$, which depends
only on $\Delta$ since $\lambda=\lambda_c(\Delta)$.
A probe at $w$ can detect this change only for $u\in\{w\}\cup N(w)$.

\emph{Ising.}
At zero field a fair coin suffices, so we allow arbitrary positive
site weights and count probes to them. Starting at zero field we
change the weight ratio of spins $1$ and $0$ at $u$ from
$1:1$ to $3:1$. By spin symmetry the probability
of spin $1$ rises from $1/2$ to $3/4$, and the conditional
distributions given $X_u$ stay fixed. Thus
$s_u=|\mathcal I_\mu(u,v)|/4$. Each weight probe checks just one vertex.

Thus $\sum_{u\ne v}s_u=\Omega_\Delta(\sqrt n)$ in either case.
We pair each modified input with the original. By Lemma~\ref{lem:probe}
with $r=\Delta+1$ ($r=1$ for Ising) and $\varepsilon=1/n$, the
expected number of probes on the original input is at least
$(\sum_{u\ne v}s_u-2)/(\Delta+1)=\Omega_\Delta(\sqrt n)$.
\end{remark}
\subsection{Quasipolynomial Probe Lower Bound for Matchings}\label{sec:mat-lower}

One edge marginal distinguishes two distributions on trees
whose individual leaves reveal no information. We fix $\lambda>0$
and recall $\varepsilon_\lambda=\lambda/(16(1+\lambda))$. On unpinned
forests all degrees are given and we count graph probes. On
pinned forests the graph and pin locations are given and we
count pin probes.

\begin{theorem}[Quasipolynomial probe lower bound for matchings]\label{thm:mat-lower}
In either setting, any sampler answering $k\ge1$ edge queries at
activity $\lambda$ with joint TV error at most $\varepsilon_\lambda$ makes at least
$k\exp\bigl(\frac{(\log\Delta)^2}{8\log 2}-O_\lambda(\log\Delta\log\log\Delta)\bigr)$
expected probes on some forest of maximum degree at most $\Delta$
as $\Delta\to\infty$. For $k=1$ the forest can be a tree.
\end{theorem}

\paragraph{Noisy queries.}
To compose trees we use the noisy queries of Ben-David and
Blais~\cite{bb}. A \emph{noisy query} of precision
$\varsigma\in[0,1]$ costs $\varsigma^2$ and returns the requested
bit with probability $(1+\varsigma)/2$, using independent noise.
Precision $1$ gives an exact query.
The algorithm chooses each bit and precision using its randomness
and earlier answers. Its \emph{transcript} records the queries,
precisions, answers, and output. We write $T$ for the total query
cost. Computation is free, including exact transition probabilities.
We use the following parameters for sufficiently large $\Delta$,
\[
 \ell\defeq\tfrac12\log\Delta,\qquad
 B\defeq2\lfloor\Delta/4\rfloor,\qquad
 Q\defeq\lceil\exp(\ell^2)\rceil .
\]

\paragraph{AND--OR tree gadgets.}
On a complete $B$-ary AND--OR tree~\cite{sw}, MAX moves at even
depths and seeks leaf bit $1$. MIN moves at odd depths and seeks
leaf bit $0$. For $d\in\{0,1\}$ we call the player seeking $d$
the $d$-player.

\begin{definition}[Winning probability]\label{def:mat-win}
For fixed leaf bits and $d\in\{0,1\}$, the \emph{winning probability}
$p_v$ is the probability of reaching a leaf of bit $d$ from $v$ when
the $d$-player moves uniformly and the opponent minimizes this
probability.
\end{definition}
Thus $p_v=\one_{\{b=d\}}$ at a leaf of bit $b$, while at an internal
node we take the average over children on the $d$-player's turn and
the minimum on the opponent's.

For an integer $\ell^{10}\le m\le\sqrt\Delta$ a \emph{gadget for $d$}
is a distribution on the leaf bits of a complete $B$-ary tree of
depth $2m$. We write $\Pr_d,\E_d$ for probability and expectation
given $d$. A \emph{leaf query} is a noisy query of any precision to
one leaf. All queries use the same assignment of leaf bits.

\begin{lemma}[AND--OR tree gadgets]\label{lem:mat-block}
For every integer $\ell^{10}\le m\le\sqrt\Delta$ there are gadgets
for $d=0,1$ such that in gadget $d$ the $d$-player has
$p_{\mathrm{root}}\ge1/2-1/\ell$ with probability at least
$1-\exp(-B/2)$.

Given noisy access to $d$, a single simulator answers up to $Q$
adaptive leaf queries online with their exact joint distribution
under gadget $d$. It makes at most one query to $d$ per leaf query.
If the total cost of the leaf queries is $T$, the expected cost
of querying $d$ is at most $(C_0\ell^8/m)\E_d[T]$ on either
input for an absolute constant $C_0$.
\end{lemma}

Appendix~\ref{app:mat-block} proves the lemma. The winning
probability controls the matching marginal, while the simulation
bounds the work needed to distinguish the two root bits.

\paragraph{Composing the gadgets.}
To compensate for a factor close to two lost in the marginal
bound at each level, we halve the depth. Let
\[
 M\defeq\lceil\ell^{10}\rceil,\qquad
 J\defeq\left\lfloor\log_2\frac{\sqrt\Delta}{M\ell^2}\right\rfloor,
 \qquad m_j\defeq 2^{J-j}M\quad(1\le j\le J).
\]
Level $0$ is a uniform bit $d$. At level $j$ we independently
replace each leaf of bit $b$ by a gadget for $b$ of depth $2m_j$.
All $m_j$ lie in the range of Lemma~\ref{lem:mat-block}.

For an algorithm making exact queries to the final leaves,
let $t$ be its expected number of queries for uniform $d$,
and $g\defeq|\Pr_1[\text{output}=1]-\Pr_0[\text{output}=1]|$.

\begin{lemma}[Distinguishing the root bits]\label{lem:mat-distinguish}
For every such algorithm,
\begin{equation}\label{eq:mat-query-lb}
 g^2\le t\exp\left(-\frac{\ell^2}{2\log 2}+O(\ell\log\ell)\right).
\end{equation}
\end{lemma}

We first deduce Theorem~\ref{thm:mat-lower} from
Lemma~\ref{lem:mat-distinguish} and then prove the lemma.

\begin{proof}[Proof of Theorem~\ref{thm:mat-lower}]
We realize the composed tree as a matching problem in two ways.
In either construction let $x_v$ be the probability that $v$ is
unmatched in its subtree with the parent edge deleted.

\emph{Encoding the leaves.}
For the unpinned tree we replace each final leaf of bit $b$ by
an edge $r_0r_1$ with $B$ pendant leaves at $r_1$. We join the
parent to $r_b$ and an extra leaf to $r_{1-b}$. Thus
$\deg(r_0)=2$ and $\deg(r_1)=B+2$ for either bit. We identify the
original leaf with $r_b$.
At an original leaf~\eqref{eq:mat-vac} gives
$1/x_v=1+\lambda/(1+\lambda(B+1))<2$ for $b=0$, while
$x_v\le1/(1+\lambda B)$ for $b=1$.

For the lower bound with a known graph and known pin
locations, we attach a pendant edge at each original leaf instead and
pin it to $b$. Then $x_v=1-b$. When $b=1$ the original leaf is
deleted, so it contributes zero to the sum at its parent
in~\eqref{eq:mat-vac}.

\emph{From winning to unmatched probabilities.}
Conditional on earlier levels, each gadget has probability at most
$\mathrm e^{-B/2}$ of failing the winning probability bound. For
either root bit, the probability that any gadget fails is at most
$J B^{2\sum_jm_j}\mathrm e^{-B/2}=o(1)$, since
$\sum_jm_j\le\sqrt\Delta/\ell^2$. We derive the marginal bounds
on success. All query simulations use the original distributions.

In each gadget for $d$ we compute $p_v$ on its original leaves
and $x_v$ in the full subtree. Even gadget depths preserve the
players' turns. We propagate the bounds
\begin{equation}\label{eq:mat-A-rec}
 p_v\le Hx_v\quad\text{at opponent moves},\qquad
 \lambda Bp_vx_v\le H\quad\text{at $d$-player moves}.
\end{equation}
Since gadget depths are even, leaves are MAX nodes (opponent moves
for $d=0$ and $d$-player moves for $d=1$), so at the final leaves
we can take $H=2$ by the two bounds for $b=d$. When $b\ne d$ we
have $p_v=0$.

Suppose the bounds hold with $H$ at the children $v_i$ of $v$.
At an opponent move $p_v\le p_{v_i}$, so~\eqref{eq:mat-vac} gives
\[
 p_v=x_vp_v\Bigl(1+\lambda\sum_i x_{v_i}\Bigr)
 \le x_v\Bigl(1+\lambda\sum_i p_{v_i}x_{v_i}\Bigr)\le(1+H)x_v.
\]
At a $d$-player move we average, giving
\[
 \lambda Bp_vx_v=\lambda x_v\sum_i p_{v_i}
 \le H\lambda x_v\sum_i x_{v_i}=H(1-x_v)\le H .
\]

At an opponent move $H$ therefore increases by one, and at a
$d$-player move it stays unchanged. In a level-$j$ gadget each
path contains $m_j$ opponent moves. At its root
$p_v\ge c\defeq1/2-1/\ell$ by Lemma~\ref{lem:mat-block}.
Thus $(H+m_j)/c$ suffices for~\eqref{eq:mat-A-rec} with $p_v$
replaced by $1$. This is exactly what the preceding gadget
requires at that leaf if it encodes the same bit. For the other
bit the leaf has winning probability zero.

Iterating from level $J$ back to level $1$ gives, at the overall
root with $p_v$ replaced by $1$,
\[
 H=\frac{2}{c^J}+\sum_{j=1}^J\frac{m_j}{c^j}
   =O(2^J(1+JM))=O(\sqrt\Delta/\ell).
\]
Indeed, $c^{-j}=O(2^j)$ since $j\le J=O(\ell)$, and
$2^JM\le\sqrt\Delta/\ell^2$.

\emph{One queried edge.}
We join a center to the roots of $\lfloor\sqrt\Delta\rfloor$ copies
with identical leaf bits, and attach a pendant edge at the center.
All degrees are at most $\Delta$. The pendant edge has probability
\[
 \frac{\lambda}{1+\lambda+\lambda\lfloor\sqrt\Delta\rfloor x_{\mathrm{root}}}
 =
 \begin{cases}
 o(1) & (d=0),\\
 \lambda/(1+\lambda)-o(1)& (d=1).
 \end{cases}
\]
Indeed, $\sqrt\Delta\,x_{\mathrm{root}}\ge\sqrt\Delta/H\to\infty$
for $d=0$, whereas for $d=1$ we have
$\sqrt\Delta\,x_{\mathrm{root}}\le\sqrt\Delta\,H/(\lambda B)=o(1)$.

\emph{Counting probes.}
We generate $k$ independent components with independent fair root bits
and query the pendant edge in each. We fix a component and call
its root bit $d$. We can simulate the other components internally.
For either root bit the exceptional assignments affect the
edge marginal by at most $o(1)$ on average. The joint TV bound
allows error at most $\varepsilon_\lambda$ on this edge for
every assignment. Thus the two probabilities of returning $1$
differ by at least
$\lambda/(1+\lambda)-2\varepsilon_\lambda-o(1)=14\varepsilon_\lambda-o(1)$.

In all copies within this component we reuse the same leaf bits.
In the unpinned tree, we give each pair $r_0,r_1$ consecutive
labels larger than all parent and extra leaf labels. Even in
sorted lists each entry then depends on at most one bit. The same
holds for each pin probe on the known graph. Thus each counted
probe can be answered by at most one exact leaf query.

Applying~\eqref{eq:mat-query-lb} with $g\ge14\varepsilon_\lambda-o(1)$
gives an expected probe count for this component of at least
$\exp(\ell^2/(2\log 2)-O_\lambda(\ell\log\ell))$.
This holds for each component under the same distribution of
forests. Summing the expected probe counts proves the bound on
average and hence for some forest.
\end{proof}

\paragraph{Cost of distinguishing the root bits.}
On a finite set the \emph{Hellinger distance}
$H(P,P')\defeq\|\sqrt P-\sqrt{P'}\|_2$ bounds $\TV(P,P')$
from above~\cite[Lemma~2.3]{tsybakov2009}.
For distributions $P_0,P_1$ on the leaves of a finite tree, let
$a_d(u)$ be the probability of reaching $u$ under $P_d$ and
$P_d^u$ the conditional distribution of its next child, arbitrary
if $a_d(u)=0$. With $w(u)\defeq\sqrt{a_0(u)a_1(u)}$, we have
\begin{equation}\label{eq:hellinger-tree}
 H^2(P_0,P_1)=\sum_{\text{internal }u}w(u)H^2(P_0^u,P_1^u).
\end{equation}
Indeed, half the summand is $w(u)-\sum_{v\text{ child of }u}w(v)$
by expanding the square, and telescoping over internal $u$ gives
$1-\sum_{v\text{ leaf}}w(v)=H^2(P_0,P_1)/2$.

\begin{proof}[Proof of Lemma~\ref{lem:mat-distinguish}]
We turn the leaf queries into noisy queries to $d$ and charge the
cost of each simulation to the next level. We first stop before
query $Q+1$ and return $0$ if it is requested. For the resulting
gap $g_Q$, Markov's inequality gives $|g-g_Q|\le2t/Q$ by summing
the two stopping probabilities. Thus $g^2\le g_Q^2+4t/Q$.

Let $t_j$ be the expected query cost at level $j$ under uniform
$d$, starting with $t_J\le t$. To pass from level $j$ to $j-1$
we use independent simulators, one per gadget. Given level $j-1$,
the gadgets are independent, so this preserves the joint distribution
even for interleaved requests. Each request causes at most one
query to the preceding level, preserving the cap $Q$.

Still conditioning on level $j-1$, fix one gadget, the algorithm's
private randomness, and the other simulators' randomness, including
their query noise. The requests to this gadget now form an adaptive
algorithm to which Lemma~\ref{lem:mat-block} applies. Summing over
gadgets and averaging gives
\[
 t_{j-1}\le\frac{C_0\ell^8}{m_j}t_j,\qquad
 t_0\le t\prod_{j=1}^J\frac{C_0\ell^8}{m_j}.
\]

Only noisy queries to $d$ remain. Fix the private randomness.
At precision $\varsigma$ the two answer distributions have
squared Hellinger distance $2(1-\sqrt{1-\varsigma^2})\le2\varsigma^2$.
By~\eqref{eq:hellinger-tree} and $\sqrt{a_0a_1}\le(a_0+a_1)/2$,
the squared TV distance of the transcripts is at most twice
the expected cost under uniform $d$. This bounds the squared
output gap. Averaging over the private randomness and applying
Jensen's inequality gives $g_Q^2\le2t_0$.

Finally, $\prod_{j=1}^J m_j=M^J2^{J(J-1)/2}$ and
$J=\ell/\log 2-O(\log\ell)$. Therefore
\[
 \log\prod_{j=1}^J\frac{m_j}{C_0\ell^8}
 =\frac{J(J-1)}2\log 2+J\log\frac{M}{C_0\ell^8}
 =\frac{\ell^2}{2\log 2}-O(\ell\log\ell).
\]
Now $g^2\le2t_0+4t/Q$ gives~\eqref{eq:mat-query-lb}, since
$Q\ge\exp(\ell^2)$ and $1/(2\log2)<1$.
\end{proof}

\paragraph{Small graphs and known graphs.}
For the $O(\Delta)$-vertex bound after Theorem~\ref{thm:mat-local},
we join $v_0$ to a leaf
by the queried edge and to $v_1,\ldots,v_B$. We join each $v_i$,
$i\in[B]$, to all $2B-1$ vertices of a common set $W$, and a new
vertex $v'_0$ to leaves $z_1,\ldots,z_B$. This graph $G$ is
bipartite with maximum degree at most $\Delta$.

Every matching in $G-v_0-v_i$ leaves at least $B$ vertices of
$W$ unmatched. Taking expectations and using~\eqref{eq:mat-vac} bounds
the unmatched probability of $v_i$ in $G-v_0$ by $1/(1+\lambda B)$.
Hence the queried edge has probability at least
$\lambda/(1+\lambda+\lambda B/(1+\lambda B))\ge\lambda/(2+\lambda)$.

Let $s_0\defeq\lceil(3+\lambda)/\lambda\rceil$. For each of
$\lfloor B/s_0\rfloor$ disjoint $s_0$-subsets of $[B]$, we modify
$G$ by replacing $v_0v_i,v'_0z_i$ by $v_0z_i,v'_0v_i$ for every $i$
in the subset. We give each pair $v_i,z_i$ consecutive labels, and
likewise $v_0,v'_0$, preserving all degrees and sorted list positions.
The $s_0$ new leaf neighbors reduce the edge probability to at most
$\lambda/(1+\lambda+\lambda s_0)\le\lambda/(2(2+\lambda))$.
The sets of changed entries are disjoint. By Lemma~\ref{lem:probe},
each contributes at least $\lambda/(2(2+\lambda))-2\varepsilon_\lambda>0$
to the expected probes on $G$, giving $\Omega_\lambda(\Delta)$.

For a known graph with $O(\Delta)$ vertices, we use a star with
$\Delta$ edges. We pin all but the queried edge to $0$. Its
inclusion probability is $\lambda/(1+\lambda)$. Changing any one pin
to $1$ forces the answer to $0$. Thus Lemma~\ref{lem:probe} with
$r=1$ gives at least $(\Delta-1)(\lambda/(1+\lambda)-2\varepsilon_\lambda)$
expected pin probes.

\phantomsection\label{sec:ai}
\section*{AI Methodology}
During the preparation of this manuscript, the authors used ChatGPT and Codex (including GPT-5.6 Sol, GPT-6 Astra, GPT-6.1 Sol, GPT-6.2 Astra/Sol, and GPT-6.3 Astra), Gemini 4 Neon, and Claude Code Opus 5.5 for substantive mathematical research and manuscript preparation.

AI tools were used extensively to propose and develop algorithms and proof arguments, explore sharper bounds, and identify gaps in candidate proofs. They materially contributed to the mathematical development of the main results and also assisted with literature comparisons, proof simplification, and manuscript drafting and revision.

Through sustained interaction with the AI assistants, the authors interpreted intermediate findings, developed conceptual insights, and progressively formulated and refined the research questions. The project began in May 2026 with lower-bound investigations for hard-core below tree uniqueness. In July 2026, ChatGPT proposed truncating the tree recursion into certified intervals with a recursive residual coin; the authors examined contraction under arbitrary pinnings, pursued Ising extensions, and asked whether coupling independence implies exact local sampling without access to witness couplings. This yielded initial coupling-independence and two-spin samplers in early August, polynomial-degree notes in mid-September, and standalone hard-core and two-spin manuscripts in October. On December 1, 2026, the authors consolidated the general coupling-independence, $\Delta$-independent hard-core and Ising, and obstruction results, adding the matching bounds and uniqueness-threshold lower bounds by December 15.

The authors assessed alternative approaches and reviewed and revised the arguments incorporated into the manuscript. They take full responsibility for the correctness, originality, and integrity of the work, including its proofs and references.

\newcommand{\etalchar}[1]{$^{#1}$}

\appendix
\section{Influence Bounds and Stability under Edge Removal}\label{app:ci-influence}

This appendix provides the deferred proofs of the three influence
and stability lemmas from Section~\ref{sec:general-ci}: the weighted
influence bound (Lemma~\ref{lem:weighted}), the stability of coupling
independence and marginal bounds under weak-edge removal
(Lemma~\ref{lem:pred-edit}), and the control of relative changes of
conditional means (Lemma~\ref{lem:pred-tilt}).

\subsection{Weighted Influence}

We prove Lemma~\ref{lem:weighted} by revealing spins on a random
threshold set determined by $Q$ and comparing the remaining
conditional distributions via~\eqref{eq:reweight}.

\begin{proof}[Proof of Lemma~\ref{lem:weighted}]
By continuity we may assume $z>0$, and let $h_i\defeq((Qz^r)_i)^{1/r}$.
Since $Q_{ii}\ge1/2$ and $PQ=2Q-I$,
\[
 z_i\le\sqrt2 h_i,\qquad \sum_k t_{ik}h_k^r\le4Kh_i^r .
\]
It suffices to bound the sum in the lemma with weights $h$.
Let $M$ be the maximum of this sum divided by $h_v$, over all
pinnings, free vertices, and spin pairs. At a maximizer we take a CI
coupling $(X,Y)$ with disagreement set $D$, so $\E[|D|]\le C$.

\emph{A random set of pins.}
We draw $U$ uniformly on $(0,1)$, independently of the coupling,
and reveal the spins in $L\defeq\{i:Uh_i\le h_v\}$ on both sides.
This includes $v$. Each disagreement contributes at most $h_v$
in expectation inside $L$, since $h_i\Pr[i\in L]\le h_v$.

Given the two restrictions, we compare the distributions on $V\setminus L$
obtained by conditioning on each restriction separately.
Their density ratio is proportional to
\[
 \prod_{i\in D\cap L}\ \prod_{k\in N(i)\setminus L}
 \frac{A_{ik}(Y_i,x_k)}{A_{ik}(X_i,x_k)} .
\]
The logarithm of each factor has range at most $t_{ik}$.
By~\eqref{eq:reweight}, the second distribution is a mixture of the first
with additional pins, each factor pinning $k$ with probability
at most $t_{ik}$. Adding one pin at $k$ changes the marginals by
at most $Mh_k$ in weighted TV, by averaging over its previous spin.
Averaging each conditional distribution recovers its original marginals.
Splitting the weighted TV sum into $j\in L$ and $j\notin L$, the triangle
inequality and convexity of TV give
\[
 Mh_v\le Ch_v+M\,\E\left[\sum_{i\in D\cap L}\sum_{k\notin L}t_{ik}h_k\right] .
\]

An edge contributes only when $h_k>h_i$. In that case
\[
 h_k\Pr[i\in L,\,k\notin L]
 \le h_v(h_k/h_i-1)\le \frac{h_v}{r}(h_k/h_i)^r .
\]
The last step uses Bernoulli's inequality. Summing first over $k$
and then over $i\in D$ gives $M\le C+4KCM/r\le C+M/8$.
Since $z_i\le\sqrt2 h_i$, this proves the lemma.
\end{proof}

\subsection{Removing Interactions}

We prove Lemma~\ref{lem:pred-edit} by expressing $\pi_j$ as a mixture
of pinnings of $\mu$ through~\eqref{eq:reweight} and coupling the edge
selections.

\begin{proof}[Proof of Lemma~\ref{lem:pred-edit}]
Given all neighbors of $i$, removing the interactions
changes its log weights by a function of range at most
$\sum_{e\in E_j:\,i\in e}2t_e\le2t_*$. Each conditional probability
is therefore at least $b\mathrm e^{-2t_*}\ge b/2$. Averaging gives
the same bound under every pinning.
The strengths still satisfy Definition~\ref{def:interaction-bounds}
since we only set some $J_e$ to zero.

For a fixed pinning and distinct spins at a free vertex $i$, let $(X,Y)$
couple the two conditional distributions of $\pi_j$ with minimum
expected number $C'$ of disagreements. By~\eqref{eq:reweight} with
factors $\mathrm e^{-J_e}$ on $E_j$, each side is a mixture of
distributions of $\mu$ with the selected endpoint spins pinned.

We couple the two selections by sharing an independent uniform
draw for each edge. Only edges incident to a disagreement can
create different pins. Given $X,Y$, each such edge is selected
on at least one side with probability equal to the larger of
the two selection probabilities, at most $2t_e$. Each edge
affects at most two pins. Counting the pin at $i$ as well, the
expected number of vertices pinned differently or on only one
side is at most
\[
 1+\E\left[\sum_{u:X_u\ne Y_u}\ \sum_{e\in E_j:\,u\in e}4t_e\right]
 \le1+4t_*C'.
\]

Given the pair of resulting pinnings, we draw a new coupling
of $\mu$ under these pinnings. We change one differing vertex
at a time. Each switch costs
at most $C$ expected disagreements by~\eqref{eq:ci}, as does adding
or removing a pin by averaging over its free spin. We join successive
couplings by sampling each configuration conditionally on its
predecessor. The triangle inequality bounds
the endpoint cost by $C$ times the number of differing pins.

Averaging over the paired pinnings recovers the required marginals
of $\pi_j$ by~\eqref{eq:reweight}. Minimality of the original
coupling gives $C'\le C(1+4t_*C')\le C+C'/8$, so $C'\le2C$.
\end{proof}

\subsection{Relative Changes of Conditional Means}

We prove Lemma~\ref{lem:pred-tilt} by freeing vertices in a uniformly
random order and combining Lemma~\ref{lem:weighted} with Gr\"onwall's
inequality.

\begin{proof}[Proof of Lemma~\ref{lem:pred-tilt}]
We first fix $f$ and let $U$ be the set of vertices free under $\sigma$.
For each free $i$, the ratios $\nu_i(c)/\mu_i^\sigma(c)$
are proportional to $\E_{\mu^{\sigma,i=c}}[f]$ and average to one
under $\mu_i^\sigma$. Each ratio is therefore at least
$1-\mathcal L_i(f)$, which gives the TV bound.

To prove the second bound we free vertices in a uniformly random order.
For $S\subseteq U$ let $F_i(S)$ be $\mathcal L_i(f)$ with the
maximum restricted to pinnings whose free set lies in $S\cup\{i\}$.
As before $F_i=0$ for pinned $i$. Then $F_i$ is nondecreasing,
$F_i(\varnothing)=\omega_i f$, and $F_i(U)=\mathcal L_i(f)$.
Membership of $i$ in $S$ has no effect on $F_i(S)$.

\emph{Freeing one vertex.}
If $F_i(S)>0$, we fix a maximizing choice $\tau,c,c'$,
with $c$ giving the larger conditional mean. For $k\in S$ let
$p,p'$ be the marginals at $k$ under $\mu^{\tau,i=c}$ and
$\mu^{\tau,i=c'}$ and let $\delta_k\defeq\TV(p,p')$.
When $k\ne i$ is free under $\tau$, write
$w_a\defeq\E_{\mu^{\tau,i=c,k=a}}[f]$ and define $w'_a$ using $c'$.
Let $A\defeq F_i(S\setminus\{k\})$. Pinning $k$ to $a$ gives
$w'_a\ge(1-A)w_a$, while pinning $i$ to $c$ gives $\omega(w)\le F_k(S)$.
Since $F_i(S)=1-(p'\cdot w')/(p\cdot w)$, we obtain
\begin{equation}\label{eq:add-one}
 F_i(S)-A
 \le (1-A)\frac{(p-p')\cdot w}{p\cdot w}
 \le \frac{\delta_k(\max w-\min w)}{b\max w}
 \le \frac{\delta_k}{b}F_k(S).
\end{equation}

Here $(p-p')\cdot w\le\delta_k(\max w-\min w)$ by TV
and $p\cdot w\ge b\max w>0$ by marginal boundedness. If $k=i$
or $\tau$ pins $k$, the same maximizer is available after deleting
$k$ from $S$, so the left side vanishes. It also vanishes when
$F_i(S)=0$.

\emph{Averaging over the order.}
We use the sets $U_t$ from~\eqref{eq:random-order} on $U$,
independently of $f$. Let $G_i(t)\defeq\E[F_i(U_t)^r]$ and
$G(t)\defeq\max_iG_i(t)$, averaging over both $f$ and $U_t$.
As vertices enter $U_t$, increments in $F_i^r$ telescope.
Applying~\eqref{eq:random-order} to those increments gives,
for $S=U_t$ inside the integral,
\[
 G_i(p)-G_i(0)=\int_0^p\E\left[\sum_{k\in S}
 \bigl(F_i(S)^r-F_i(S\setminus\{k\})^r\bigr)\right]\frac{\mathrm dt}{t}.
\]

For fixed $S,f$ with $F_i(S)>0$, we use the same maximizing
$\tau,c,c'$ for every $k$ in~\eqref{eq:add-one}. Each difference
of powers is at most $rF_i(S)^{r-1}$ times the difference of
the bases. By Lemma~\ref{lem:weighted} with
$z_k=\one_{\{k\in S\}}F_k(S)$, the expectation is at most
\[
 \frac{4Cr}b
 \E\left[F_i(S)^{r-1}\left(\sum_{k\in S}Q_{ik}F_k(S)^r\right)^{1/r}\right]
 \le\frac{4Cr}b\,t^{1/r}G(t).
\]
Here we used H\"older's inequality, $\sum_kQ_{ik}=1$, and
$\E[\one_{\{k\in S\}}F_k(S)^r]=tG_k(t)$, since $F_k$ ignores
membership of $k$.

Integrating for each $i$ and then maximizing gives
\[
 G(p)\le G(0)+\frac{4Cr}b\int_0^p t^{1/r-1}G(t)\,\mathrm dt .
\]
By Gr\"onwall's inequality and $\int_0^1t^{1/r-1}\,\mathrm dt=r$,
we have $G(1)^{1/r}\le\mathrm e^{4Cr/b}G(0)^{1/r}$.
\end{proof}
\section{Exact Sampling with Bounded Oracle Queries}\label{sec:finiteblind}

When we evaluate the update in Section~\ref{subsec:ci-update},
a pin or field query can require spins from the preceding round.
Here we bound the expected number of these queries independently
of $\Delta$.

Let $\mu$ be a $q$-spin system satisfying Definition~\ref{def:ci}
with bounds $C\ge1$ and rational $0<b\le1/q$. We use the
normalized fields $h$ and interactions $J$ of
Section~\ref{subsec:ci-update}. The strengths $t_{ij}$ in
Definition~\ref{def:interaction-bounds} are rational with $O(1+L)$
bits and row sums at most an integer $K\ge\max(1,\|h\|_\infty)$.
We count queries for pins, field bits, and edge bits as in
Section~\ref{subsec:ci-update}. Access to $G$ and the strengths
counts as work outside these oracles. For a threshold $\theta_*>0$
we call edges with $t_{ij}>\theta_*$ \emph{strong} and the others
\emph{weak}. Constants may depend on $q,C,b,K$, and the degree
bound $d$ on the strong edges.

\begin{theorem}[Exact sampling with bounded oracle queries]\label{thm:twoband}
For every integer $d\ge0$ there is a threshold $\theta_*>0$
(depending only on $q,C,b,K,d$) such that if the strong edges have
maximum degree at most $d$, then for every vertex $v$ and pinning $\tau$
we can sample $\mu_v^\tau$ exactly using $O(1)$ expected oracle
queries and $\operatorname{poly}(2+\Delta,1+L)$ expected work
outside the oracles.
\end{theorem}

We first approximate the marginal at each vertex. Write $m,\hat m$
for the vectors of exact and approximate spin probabilities.
On a ball of strong edges we subtract the linear response $\Gamma$
to the weak boundary fields and obtain
\[
 (I-\Gamma)(m-\hat m)=\E[g]-\hat m .
\]
Our estimator for $g$ has small sensitivity to the spins it reads,
but a row of $\Gamma$ can have absolute sum greater than one.
We construct an approximate left inverse of $I-\Gamma$ to make
the remaining coefficients small enough for recursion.

We use $Q$ from~\eqref{eq:walk-Q} with $r\defeq\lceil64KC\rceil$.
At a pinned vertex, our samplers always return its prescribed spin.

\paragraph{Exponential rejection.}
We use the following routine in Sections~\ref{subsec:tb-center}
and~\ref{subsec:tb-estimator}. For bits $x_j$ and nonnegative weights
$\lambda_j$ with $\sum_j\lambda_j\le M'$ for an integer $M'>0$, let
$\mathcal E\defeq\sum_j\lambda_j(2\E[x_j]-1)$. We draw
$Z\sim\mathrm{Pois}(2M')$ as in Section~\ref{sec:counts}.
For each of the $Z$ trials we independently choose type $j$ with
probability $\lambda_j/M'$ for each $j$, drawing an independent bit of
that type or a fair bit if no type is chosen. We accept if all bits
are one. The acceptance probability is
$\E[((1+\mathcal E/M')/2)^Z]=\mathrm e^{\mathcal E-M'}$.
Each type $j$ is drawn $2\lambda_j$ times in expectation.

\subsection{Approximating a Marginal with Bounded Oracle Queries}\label{subsec:tb-center}

We first construct the approximate sampler that defines $\hat m$ in
Section~\ref{subsec:tb-estimator}, achieving a deterministic constant
query bound without yet separating strong and weak edges.

\begin{lemma}[Approximate sampler]\label{lem:tb-center}
Given $\xi>0$, a vertex $v$, and a pinning $\tau$, we can sample
from $\mu_v^\tau$ within TV error $\xi$ using at most $O_\xi(1)$ oracle
queries and $\operatorname{poly}_\xi(2+\Delta,1+L)$ expected work
outside the oracles.
\end{lemma}
\begin{proof}
We start with few free vertices and increase their allowed density
to one. Let $U$ include each vertex independently with probability
$u$. For every $\delta>0$ we construct a sampler with
\[
 \max_i\E_U[e(i,U)]\le\delta,\qquad
 e(i,U)\defeq
 \max_{\tau:\,V\setminus U\subseteq\operatorname{dom}(\tau)}
 \TV\bigl(\text{output distribution at }(i,\tau),\mu_i^\tau\bigr).
\]
At fixed $u,\delta$ we require a deterministic $O_{u,\delta}(1)$ query
bound and $\operatorname{poly}_{u,\delta}(2+\Delta,1+L)$ expected work
outside the oracles, uniformly over all pinnings. The sampler depends
on $u,\delta$ (not on $U$) and learns pins only through queries; at a
pinned vertex it returns the pin.

\emph{Sparse free vertices.}
Write $D\defeq 2^{12K}\ge\mathrm e^{8K}$ and suppose $8KDu\le1$.
Before limiting the work, we sample exactly. At a free $v$ we
propose a uniform $c\in[q]$ and use exponential rejection with
$M'=4K$. The field bit at $(v,c)$ has weight $2K$ and the edge
bit at $(v,i,c,X_i)$ has weight $2t_{vi}$ for each neighbor $i$.
Within each proposal we pin $v=q$. When a trial selects neighbor $i$ we check its pin. If free, we sample $X_i$ recursively
and add it to the pinning for this proposal.

Each recursive call has fewer free vertices. By induction and the
chain rule we may draw $X\sim\mu^{\tau,v=q}$ independently of $c$
and the trials at the start of each proposal and reveal it as
needed. When only $v$ is free this requires no recursive calls.
Given $c,X_{-v}$, the acceptance probability is
\[
 \mathrm e^{-4K}\exp\Bigl(h_v(c)+\sum_i J_{vi}(c,X_i)\Bigr)
 =\mathrm e^{-4K}\frac{\mu^\tau(X_v=c\mid X_{-v})}
                             {\mu^\tau(X_v=q\mid X_{-v})}.
\]
The ratio averages to $\mu_v^\tau(c)/\mu_v^\tau(q)$ under
$\mu^{\tau,v=q}$. Thus the first accepted proposal samples $\mu_v^\tau$.

Let $T_v(U)$ be the maximum expected query count when $v$ is
free and all other free vertices belong to $U$. We count even
queries answered from stored pins. The first proposal with zero
Poisson count always succeeds, so at most $D$ proposals are
needed in expectation. Each uses at most $8K$ field and edge
bits and $4K$ pin checks in expectation, with $4t_{vi}$ expected
trials selecting $i$. For each fixed pinning, the expected query
count is finite by induction on the number of free vertices, so
$T_v(U)<\infty$; since proposals are independent, Wald's identity gives
\[
 T_v(U)\le 1+12KD+4D\sum_{i\in U}t_{vi}T_i(U).
\]
The definition of $T_i(U)$ forces $i$ free regardless of its
membership in $U$. Thus $\E[\one_{\{i\in U\}}T_i(U)]=u\E[T_i(U)]$, and
$T\defeq\max_v\E[T_v(U)]$ satisfies
$T\le1+12KD+4KDuT$, giving $T\le2(1+12KD)$.

We stop the entire call and return $q$ if it would exceed
$\lceil2(1+12KD)/\delta\rceil$ queries. By Markov's inequality
the truncation probability, maximized over allowed pins and then
averaged over $U$, is at most $\delta$. Moreover, each proposal
accepts with probability at least $\mathrm e^{-8K}$ and each
recursive call is preceded by a pin query, so truncation also
bounds the number of recursive calls by $O_\delta(1)$ and keeps
the expected work outside the oracles $\operatorname{poly}_\delta(2+\Delta,1+L)$.

\emph{Allowing more free vertices.}
Let $\beta\defeq2^{\lceil32Cr/b\rceil}$ and $p\defeq1/(2\beta^r)$.
Assume we have the sampler at density $u(1-p)$ for every accuracy.
We start all free spins at $q$. In round $a$ we keep the spins on a new
set $F_a$ containing each vertex independently with probability $p$,
and resample the rest from $\mu^\tau$ given those spins. By
Lemma~\ref{lem:ci-contract}, an integer number $s\ge1$ of exact rounds
gives TV error at most $\delta/2$ at any vertex once
$\beta\,2^{-s/r}\le\delta/2$.

We compute the requested spin in round $s$ by evaluating earlier
rounds on demand. Each new request in round $a\ge1$ uses the
sampler at density $u(1-p)$ with accuracy $\eta_a$. Its pins are
$\tau$, the answers already stored for this round, and the
preceding spins on $F_a$. We obtain a preceding spin only when
a pin check needs it. We store memberships and spins on first use.

We choose the accuracies backwards. Only $L_s=\{v\}$ is needed
in the last round, so let $M_s\defeq1$. For $a<s$, we fix the kept sets
$F_{a+1},\dots,F_s$ and all internal random bits of rounds
$a+1,\dots,s$, and branch over all possible answers to oracle queries
in those rounds (both external oracle bits and the pin status, including
the spin returned by round $a$ at any free vertex of $F_{a+1}$). Each
query has at most $q+1$ possible outcomes, and the deterministic query
bounds for later rounds give a tree of bounded depth. Thus the set $L_a$
of vertices that could be requested in round $a$ has a deterministic
size bound $M_a$ independent of these random choices. We use
$\eta_a\defeq\delta/(2sM_a)$. The tree is only for the analysis.

Fix $U$ and any allowed pinning $\tau$, and compare runs with exact
rounds through $a$ and through $a-1$, respectively. Let $e^{(a)}$
denote the error function of the density-$u(1-p)$ sampler at accuracy
$\eta_a$. We condition on the common configuration at round $a-1$, the
sets $F_a,\dots,F_s$, and all internal random bits of rounds
$a+1,\dots,s$, and we couple the external oracle bits in rounds
$a+1,\dots,s$ identically between the two runs. At each new request
in round $a$, the exact conditional distribution includes the earlier
answers in this round as pins. Until a first disagreement we can couple
the answers at $i$ with error at most $e^{(a)}(i,U\setminus F_a)$.
Because these errors already maximize over pinnings and $L_a$ depends
only on $F_{a+1},\dots,F_s$ and the internal random bits of rounds
$a+1,\dots,s$, averaging over the conditioned variables bounds the TV
change of round $a$ uniformly over all allowed $\tau$ by
$\E_{F_a,L_a}[\sum_{i\in L_a}e^{(a)}(i,U\setminus F_a)]$.

Summing over rounds, adding the $\delta/2$ error of the exact updates,
maximizing over $\tau$, and then averaging over $U$ (using that $L_a$ is
independent of $U,F_a$ and $U\setminus F_a$ has density $u(1-p)$)
gives
\[
 \E_U[e(v,U)]
 \le \frac{\delta}{2}+\sum_{a=1}^s\E\left[\sum_{i\in L_a}e^{(a)}(i,U\setminus F_a)\right]
 \le \frac{\delta}{2}+\sum_{a=1}^s M_a\eta_a=\delta .
\]

At each density we compose a bounded number of samplers with
bounded query counts, preserving both the query bound and
polynomial expected work. Finitely many multiplications by $1-p$
reach the sparse case. Taking $u=1$ and $\delta=\xi$ proves the lemma.
\end{proof}

\subsection{A Local Estimator with Small \texorpdfstring{$\ell_1$}{l1}-Sensitivity}\label{subsec:tb-estimator}

Using the approximate marginal vector $\hat m$ from
Lemma~\ref{lem:tb-center}, we now construct the linear response $\Gamma$
and an unbiased local estimator $\widehat g_k$ for~\eqref{eq:tb-id} with
arbitrarily small sensitivity to the spins it reads.

Fix a pinning $\tau$ and let $X\sim\mu^\tau$. For
$y=(i,c)\in V\times[q-1]$ let $Y_y\defeq\one_{\{X_i=c\}}$ and
write $m\defeq\E[Y]$, $\Sigma\defeq\operatorname{Cov}(Y)$.
For a large integer $N$ we take $\theta_*=N^{-4}$ and let
$\hat m_y$ be the probability of spin $c$ at $i$ in
Lemma~\ref{lem:tb-center} with accuracy $N^{-4}$. At a pinned
vertex $Y_y=m_y=\hat m_y$.

Let $W_{(i,c),(j,c')}\defeq J_{ij}(c,c')$ on weak edges, including those
at pinned vertices, and zero elsewhere. In the maximum absolute row
sum norm, $\|W\|\le qK$ and $\|\Sigma\|\le2C$. Indeed, a free row of
$\Sigma$ is $m_y(\E[Y\mid X_i=c]-m)^\top$. Coupling to the mixture
over spins at $i$ costs at most $C$ expected disagreements, each
changing at most two indicators.

\paragraph{The weak boundary fields.}
For a coordinate $k$ at $v$, let $\Lambda_k,S_k$ be the open ball and
sphere of integer radius $R\ge1$ around $v$ in strong-edge distance, including
pins. Together they have size at most $(d+1)^R$. Write
$\mathcal Y_k\defeq\Lambda_k\times[q-1]$ and omit the subscript $k$ when it is fixed.
Let $W_{\mathrm{out}}$ be $W$ with columns in $\mathcal Y$ zeroed.
On rows in $\mathcal Y$ define
\[
 4K(p(X)-1/2)=W_{\mathrm{out}}Y,\qquad
 4K(p^*-1/2)=W_{\mathrm{out}}\hat m .
\]
For a $p_y(X)$-coin at $y=(i,c)$, we choose at most one weak neighbor
$j\notin\Lambda$, with probability $t_{ij}/K$ for each $j$.
We return the edge bit at $(i,j,c,X_j)$ or a fair bit if none is chosen.
Since $J_{ij}(c,q)=0$, substituting an independent approximate sample at
$(j,\tau)$ gives a $p_y^*$-coin.

For an assignment $H\in[q]^S$ extending $\tau$ on $S$ and
$p\in[0,1]^{\mathcal Y}$, we keep the pins, fields, and interactions
inside $\Lambda$, use $H$ across strong boundary edges, and add fields
$4K(p_y-1/2)$ at $y\in\mathcal Y$. Write $F(H,p)$ for the resulting
mean of $Y_k$ and $U_k(H,p)$ for its covariance row on $\mathcal Y$,
extended by zeros to $V\times[q-1]$ (identifying $\mathbb R^{\mathcal Y}$
with vectors supported on $\mathcal Y$). Differentiating normalized
weights gives $\nabla_p F=4K U_k(H,p)$. Likewise each partial derivative
of an event probability is $4K$ times a covariance of two indicators,
hence at most $4K$ in absolute value. Since the ball has bounded size
for fixed $R$, the covariance row is $O_R(1)$-Lipschitz in $p$.

At $H\defeq X_S$ and $p=p(X)$, these fields account for all weak
boundary edges, giving exactly the distribution conditional on
$X_{\Lambda^c}$. Let $H_{\mathrm{ref}}$ extend the pins on $S$ by $q$
and let
\[
 U_k\defeq U_k(H_{\mathrm{ref}},p^*),\qquad
 \Gamma_k\defeq U_kW_{\mathrm{out}}.
\]
We collect these rows in $U,\Gamma$. Since
$4K U_k(p(X)-p^*)=\Gamma_k(Y-\hat m)$, we have
\begin{equation}\label{eq:tb-id}
 g_k(X)\defeq F(H,p(X))-4K U_k(p(X)-p^*),\qquad
 m=\E[g]+\Gamma(m-\hat m).
\end{equation}

\paragraph{Sampling on the ball.}
To implement~\eqref{eq:tb-id}, we first sample from the ball
distribution at any $(H,p)$ given access to $p$-coins.
We propose a uniform $\sigma\in[q]^\Lambda$ respecting the pins
and use exponential rejection with $M_\Lambda\defeq6K|\Lambda|$, giving
weight $2K$ to each field bit at $(i,\sigma_i)$ and each
$p_{(i,\sigma_i)}$-coin with $\sigma_i\ne q$, and $2t_{ij}$ to
each internal or strong boundary edge bit at the prescribed spins.
The weights sum to at most $M_\Lambda$. Since the exponent is
the log weight of $\sigma$ up to a constant, the first accepted
proposal has the required distribution.

For one sample the total number of trials through the first
zero Poisson count bounds all bit requests, since a zero count
guarantees acceptance. This bound has an exponential moment.
Indeed, for $Z\sim\mathrm{Pois}(2M_\Lambda)$ and small $c>0$,
$\E[\mathrm e^{cZ}\one_{\{Z>0\}}]<1$, so summing over the index of
the first zero count yields a convergent geometric series.

\paragraph{Estimating $g_k(X)$.}
We integrate the derivative of $F$ along
$p_s\defeq p^*+s(p(X)-p^*)$ to express the remainder as
\[
 g_k(X)=F(H,p^*)+\ell(X)(p(X)-p^*),\qquad
 \ell(X)\defeq4K\int_0^1\bigl(U_k(H,p_s)-U_k\bigr)\,\mathrm ds .
\]
We estimate the product from right to left. While estimating
$p(X)-p^*$, the coefficient $\ell(X)$ is small on average.
When estimating $\ell(X)$, we can use the small value of the
first estimate. For $N\ge(d+1)^R$ we proceed as follows, storing
each spin of $X$ on first use.
\begin{enumerate}
\item We read $H=X_S$ in uniform random order. We then draw
$y$ uniformly from $\mathcal Y$.
\item We average $N$ independent differences of a $p_y(X)$-bit
and a $p_y^*$-bit to obtain $D_N$. We choose each weak neighbor
only when generating its bit.
\item We estimate $\ell_y(X)$ by
$\widehat\ell_y\defeq4K(\widehat U_{ky}(H,p_s)-\widehat U_{ky})$
for a uniform $s\in[0,1]$. For each covariance we draw two
independent indicator vectors $Y',Y''$ under the indicated
distribution on the ball and use $Y'_k(Y'_y-Y''_y)$.
\end{enumerate}
With an independent indicator $I_k$ at $(H,p^*)$, we return
\[
 \widehat g_k\defeq I_k+|\mathcal Y|\,D_N\widehat\ell_y.
\]
Given $X,y$, the two factors are independent with means
$p_y(X)-p_y^*$ and $\ell_y(X)$. Averaging over $y$ gives
$\E[\widehat g_k\mid X]=g_k(X)$ and
$|\widehat g_k|\le B_R\defeq1+8K(q-1)(d+1)^R$.

Both samples for the first covariance must use the same $s$.
Each $p_s$-bit chooses its source $p(X)$ with probability $s$
and $p^*$ otherwise. We integrate out $s$ as we go across both
samples sequentially: after $a$ choices of $p(X)$ and $a'$ choices
of $p^*$, the conditional density of $s$ is proportional to
$s^a(1-s)^{a'}$, so the next choice uses $p(X)$ with probability
$(a+1)/(a+a'+2)$.

Only reads of new free spins of $X$ require sampling. There are
at most $|S|+N\le2N$ in the first two steps. In the last step
only the two samples at $(H,p_s)$ can cause further reads. Let
$D$ be the sum of their independent Poisson bounds above. Thus
the number of reads is at most $2N+D$ and has bounded second moment
for fixed $R,N$.
Apart from sampling spins of $X$, the estimator uses $O_{R,N}(1)$
expected oracle queries and
$\operatorname{poly}_{R,N}(2+\Delta,1+L)$ expected work.

\paragraph{Sensitivity to the spins read.}
To apply Theorem~\ref{thm:exactification} below, we measure how much
the conditional expectation of an estimator can move when a newly
read free spin changes.
Just before reading a new free spin at $i$, let $h$ record the
execution so far, including $i=i(h)$ and all spins already read.
Let $\tau_h$ extend $\tau$ by these spins. Reaching $h$ depends
on $X$ only through them, so $X$ given $h$ has distribution
$\mu^{\tau_h}$. For a bounded estimator $\Phi$ write
$\Phi_h(c)\defeq\E[\Phi\mid h,X_i=c]$.

\begin{definition}[$\ell_1$-sensitivity]\label{def:tb-sens}
The \emph{$\ell_1$-sensitivity} of $\Phi$ is
\[
 \mathcal S(\Phi)\defeq
 \E\left[\sum_h\sum_{c\in[q-1]}|\Phi_h(c)-\Phi_h(q)|\right],
\]
where the sum runs over the new free spins read in the execution.
\end{definition}

\begin{lemma}[Local approximation and low sensitivity]\label{lem:tb-experiment}
For every $\zeta>0$, uniformly over centers and pinnings,
\[
 \|U\|\le2C+1,\qquad \|\E[U_k(H,p(X))]-U_k\|_1\le\zeta,\qquad
 \mathcal S(\widehat g_k)\le\zeta
\]
for sufficiently large $R$ and then sufficiently large $N$.
\end{lemma}

\begin{proof}
\emph{Influence of the sphere.}
For an integer $u\ge0$, if $S'\subseteq\Lambda\cup S$ is at strong-edge distance greater
than $u$ from $i$, then $Q(i,S')\le 2^{-(u+1)}+O_{R,u}(N^{-4})$.
Indeed, the walk length in~\eqref{eq:walk-Q} exceeds $u$ with
probability $2^{-(u+1)}$, and a walk of length at most $u$ ending in
$S'$ must take a last weak edge into the strong-edge $u$-neighborhood
of $S'$. This neighborhood has $O_{R,u}(1)$ vertices, each reached by
a weak edge in any step with probability at most $N^{-4}/(2K)$.

By Lemma~\ref{lem:reveal}, fixing $H$ changes the marginal at
$i\notin S$ by $O(Q(i,S)^{1/r})$ in TV, even under additional
consistent pins.

\emph{Covariance rows.}
We compare each exterior configuration with the one obtained by
resetting the sphere to $H_{\mathrm{ref}}$. For a row
$w$ of $W_{\mathrm{out}}$, $\|w\|_1\le qK$ and $\|w\|_\infty\le N^{-4}$, so
\[
 \operatorname{Var}(wY)\le\|w\|_1\|\Sigma\|\|w\|_\infty
 \le2CqKN^{-4},\qquad |w(m-\hat m)|\le qKN^{-4}.
\]
Summing over the $O_R(1)$ rows gives
$\E[\|p(X)-p^*\|_\infty^2]=O_R(N^{-4})$. Given a configuration $x$
extending $\tau$, write $x'$ for the reset configuration. Changing
$O_R(1)$ spins gives $\|p(x')-p(x)\|_\infty=O_R(N^{-4})$.

The two true covariance rows $U_k(x_S,p(x))$ and
$U_k(H_{\mathrm{ref}},p(x'))$ have $\ell_1$-norm at most $2C$ by CI
under their respective exterior pinnings. For any $\eta>0$
their distance in $\ell_1$ is at most $\eta$ for large $R$
and then large $N$. Indeed, take $u<R$. On the
vertices $S'\subseteq\Lambda$ farther than $u$ from $v$ in
strong-edge distance, the absolute row sum is at most
$8C Q(v,S')^{1/r}$ by Lemma~\ref{lem:weighted}, averaging over
the spin at $v$. At the remaining $O((d+1)^u)$ vertices, the
single and joint probabilities in each covariance vary with $H$
by $O((2^{-(R-u)}+O_R(N^{-4}))^{1/r})$ by the sphere bound,
conditioning first on $X_v$ for the joint probabilities. We choose
$u,R,N$ sufficiently large in this order.

Thus by Lipschitz continuity, uniformly for $0\le s\le1$,
\[
 \|U_k(H,p_s)-U_k\|_1
 \le \eta+O_R(\|p(X)-p^*\|_\infty+N^{-4}).
\]
Taking expectations gives the first two bounds of the lemma
by the triangle inequality at $s=1$ and the second moment
estimate, for small enough $\eta$ and large $N$.

\emph{Reading the sphere.}
During the sphere reveal, the only spins read belong to
$X_{\Lambda^c}$. Given these spins, $\widehat g_k$ and
$Y_k-\Gamma_k(Y-\hat m)$ have the same conditional mean
by~\eqref{eq:tb-id} and $F(H,p(X))=\E[Y_k\mid X_{\Lambda^c}]$.
For the first term each difference
between two answers is bounded by the disagreement probability
$D(\mathcal K_j)$. Summing over $c\in[q-1]$ and the free vertices
of $S$, and applying Lemma~\ref{lem:reveal} conditionally on $X_S$,
gives $O(Q(v,S)^{1/r})$.
The second contributes $O_R(N^{-4})$ by coupling independence
since $\|\Gamma_k\|_\infty\le(2C+1)N^{-4}$.

\emph{Averaging the bits.}
At a new spin read in the second step, let $h$ include the current
neighbor choice and write $y$ for the sampled coordinate.
The covariance samples have yet to be drawn, so
\[
 \E[\widehat g_k\mid h,X]=F(H,p^*)+|\mathcal Y|\,\ell_y(X)\E[D_N\mid h,X].
\]
We couple the distribution of $X$ given $h$ to that given $h$
and $X_i=c$. Averaging over the original spin gives at most
$C$ expected disagreements. The sphere is fixed. Each disagreement
changes each coordinate of $p(X)$ by $O(N^{-4})$, hence $\ell_y(X)$ by
$O_R(N^{-4})$, and changes the mean of each future bit by
$O(N^{-4})$. Only the current bit can change its mean by one,
and it has weight $1/N$.

Conditioning on any value of $X_i$ therefore changes the mean
given $h$ by at most $|\mathcal Y|\E[|\ell_y(X)|\mid h]/N+O_R(N^{-4})$.
We compare the means for $X_i=c$ and $X_i=q$ through this common
mean. At each bit pair the indicator of a new read is at most
one, so we can average over all prefixes. Summing over the $N$
pairs and averaging over $y$, uniform given $X$, gives
\[
 O(\E[\|\ell(X)\|_1])+O_R(N^{-3})
 \le O(\eta)+O_R(N^{-2}),
\]
by integrating the covariance bound over $s$ and using the
second moment estimate.

\emph{Covariance samples.}
At each subsequent read $D_N$ is fixed. The independent indicator
$I_k$ has the same mean for both answers, so the difference of
conditional means is $O_R(|D_N|)$. The number of reads is bounded
by $D$, independent of $D_N$. Since the conditional variance of
$D_N$ given $X,y$ is at most $1/N$ and
$\E[(p_y(X)-p_y^*)^2]=O_R(N^{-4})$, we have
$\E[|D_N|]=O_R(N^{-1/2})$, so these reads together contribute
$O_R(N^{-1/2})$. As
$Q(v,S)\le2^{-R}+O_R(N^{-4})$, choosing $\eta$ small, then $R$
large, and finally $N$ large proves the lemma.
\end{proof}

\subsection{An Approximate Left Inverse with Estimable Entries}\label{subsec:tb-inverse}

Writing $A\defeq I-\Gamma$ and $H_*\defeq2(1+2CqK)$, we now construct
an approximate left inverse of $A$ to convert~\eqref{eq:tb-id} into a
low-sensitivity recursion. We first use the covariance matrix to bound
$\|A^{-1}\|$ under every pinning, then estimate an inverse by adding
pins until little weak interaction remains between free vertices and
removing them in reverse order.

Write $e_j$ for the unit row at $j$. A \emph{row estimate} of a row
vector $a$ consists of a random endpoint $\mathcal J$ and an integer
$B$ such that $\E[B e_{\mathcal J}]=a$. To retain cancellations
between terms ending at the same coordinate we will also draw
independent copies of $B$ conditional on $\mathcal J$.

\begin{lemma}[Estimable approximate left inverse]\label{lem:tb-precond}
For sufficiently small $\zeta>0$, sufficiently large $R$ as in
Lemma~\ref{lem:tb-experiment}, and sufficiently large $N$ given $R$
(all independent of the pinning), for every pinning there is a matrix
$\Pi$ such that
\begin{equation}\label{eq:tb-left}
 \|I-\Pi A\|\le 1/(4q^2),\qquad \|\Pi\|\le H_*.
\end{equation}
Both $\Pi$ and $I-\Pi A$ have row estimates with $|B|$ bounded by a
known integer of size $O_R(1)$.
Drawing the endpoint and one coefficient conditional on it takes
$O_{R,N}(1)$ expected oracle queries and
$\operatorname{poly}_{R,N}(2+\Delta,1+L)$ expected work outside the
oracles, averaged over the endpoint.
\end{lemma}

\begin{proof}
\emph{An inverse under each pinning.}
During the evaluation of $\widehat g_k$ the conditional mean
of $Y$ changes only when we read a new free spin. At prefix $h$
let $\Delta_h$ denote this increment. Given $h$, its mean is
zero and $\|\Delta_h\|_1\le2C$, since pinning the observed spin
costs at most $C$ expected disagreements and each changes at most
two indicators.

The increments telescope from $m$ to the conditional mean of
$Y$ given the execution. The expected number of reads is finite
and $\widehat g_k$ is bounded. Since $\E[\widehat g_k\mid X]=g_k(X)$,
\[
 \operatorname{Cov}(g_k,Y)=\E\!\left[\sum_h\widehat g_k\Delta_h\right]
 =\E\!\left[\sum_h
 \bigl((\widehat g_k)_h(X_{i(h)})-(\widehat g_k)_h(q)\bigr)\Delta_h\right].
\]
Indeed, $\Delta_h$ is determined by $h$ and $X_{i(h)}$, and we can
subtract the second conditional mean because $\E[\Delta_h\mid h]=0$.
Thus $\|\operatorname{Cov}(g_k,Y)\|_1\le2C\mathcal S(\widehat g_k)
\le2C\zeta$ by Lemma~\ref{lem:tb-experiment}.
Conditionally on $X_{\Lambda^c}$ the covariance row of $Y_k$
is $U_k(H,p(X))$. Thus total covariance and~\eqref{eq:tb-id} give
\[
 (A\Sigma-U)_k=\operatorname{Cov}(g_k,Y)+\E[U_k(H,p(X))]-U_k .
\]
Each row of $UW-\Gamma$ uses only weak edges inside the ball, so
$\|UW-\Gamma\|=O_R(N^{-4})$. Hence
\[
 \|A(I+\Sigma W)-I\|
 =\|(A\Sigma-U)W+UW-\Gamma\|\le(2C+1)qK\zeta+O_R(N^{-4}).
\]

For small enough $\zeta$ and then large enough $N$ given $R$, this is
at most $1/4$. Thus $A(I+\Sigma W)$ has inverse of norm at most
$4/3$ by the geometric series. Since $\|I+\Sigma W\|\le H_*/2$,
the following bounds hold under every pinning:
\[
 \|A^{-1}\|\le2H_*/3,\qquad
 \|A\|\le1+(2C+1)qK\le H_* .
\]

\emph{Adding random pins.}
For $F\subseteq V$, we pin each free vertex of $F$ to $q$, retaining
all previous pins. Write $A^F\defeq I-\Gamma^F$ for the resulting
matrix, recomputing $\hat m$ with these pins. We start at
$F=\varnothing$. Let $w_i(T)$ denote the sum of strengths
of weak edges from $i$ into a set $T\subseteq V$. Fix a small rational
$\alpha>0$. In one round we enlarge $F$ to $F'$ as follows.
\begin{enumerate}
\item Include each vertex outside $F$ independently with
probability $\alpha$ in a set $D$.
\item Add $D$ and also each $i\notin F$ with $w_i(V\setminus F)\ge \alpha$
and $w_i(D)<\alpha^2/2$ to obtain $F'$.
\end{enumerate}
While $w_i(V\setminus F)\ge\alpha$, each vertex $i$ left outside
$F'$ loses at least $\alpha^2/2$ of this sum. After
$\lceil2K/\alpha^2\rceil$ rounds every remaining vertex has sum
at most $\alpha$. Given $F$, each $i\notin F$ enters $F'$ with
probability at most $2\alpha$. Indeed,
if its sum is at least $\alpha$, then $w_i(D)$ has mean at least $\alpha^2$
and variance at most $\alpha KN^{-4}$. By Chebyshev's inequality
the second step adds $i$ with probability at most $4KN^{-4}/\alpha^3\le \alpha$
for large $N$.

\emph{Change in one round.}
Let $\delta\defeq 1/(4q^2H_*^2)$. We claim that for $\alpha$ small enough
given $R$ and then $N$ large enough,
\[
 \max_k\E[\|(A^{F'}-A^F)_k\|_1\mid F]\le\delta/H_* .
\]
Indeed, for $T\defeq F'\setminus F$ we have $\E[Q(i,T)\mid F]\le2\alpha$.
By Lemma~\ref{lem:reveal} and Jensen's inequality each exact mean
changes by $O(\alpha^{1/r})$ in expected absolute value, counting a
change of at most one if $i\in T$. Each approximate mean has an
additional error at most $N^{-4}$ at either end. Since
$\|W_{\mathrm{out}}\|\le qK$, the same estimates up to constants
hold for each entry of $p^*$. The chance of adding a pin in the
ball or on the sphere is $O_R(\alpha)$. Otherwise only $p^*$ can affect
$U_k$. Its Lipschitz bound and $\|A^F\|,\|A^{F'}\|\le H_*$
give $O_R(\alpha^{1/r}+N^{-4})$ for the displayed maximum.

\emph{Removing the pins.}
Working backwards, we construct a matrix $\Pi^F$ at each round,
suppressing the round index. We maintain $\|I-A^F\Pi^F\|\le\delta$,
so $\|\Pi^F\|\le(1+\delta)2H_*/3\le H_*$.
At the last round we take $\Pi^F\defeq I+\Gamma^F$. The error is
$(\Gamma^F)^2$. Only free vertices contribute as intermediate
indices, since pinned rows of $\Gamma^F$ vanish. The rows
of $U$ under these pins also vanish in pinned columns, so in the first factor
we use only weak edges between free vertices. Thus
$\|(\Gamma^F)^2\|\le(2C+1)^2q^2\alpha K\le\delta$.

For one step back we take $\bar\Pi\defeq\E[\Pi^{F'}\mid F]$. By the bound
on each expected row change and $\|\Pi^{F'}\|\le H_*$,
\[
 \|I-A^F \bar\Pi\|
 \le\delta+H_*\max_k\E[\|(A^{F'}-A^F)_k\|_1\mid F]\le2\delta .
\]
Setting $\Pi^F\defeq 2\bar\Pi-\bar\Pi A^F\bar\Pi$ squares the error matrix, giving norm
at most $4\delta^2\le\delta$. Finally, $\Pi\defeq\Pi^\varnothing$ satisfies
$\|I-\Pi A\|\le\|A^{-1}\|\|I-A\Pi\|\|A\|\le1/(4q^2)$.

\emph{Row estimates.}
To estimate this finite expression we sample one path of
indices through its products.
For row $k$ of $\Gamma^F$ we choose $y=(i,c)$ uniformly in $\mathcal Y_k$ and
select a weak neighbor $j$ as for a $p_y(X)$-coin. If none is
selected we return $(k,0)$; otherwise we choose $c'$ uniformly in $[q-1]$.
For the edge bit $x$ at $(i,j,c,c')$ we return
\[
 \bigl((j,c'),\,2K(q-1)|\mathcal Y_k|\,\widehat U_{ky}^F(2x-1)\bigr),
\]
where $\widehat U_{ky}^F$ estimates $U_{ky}$ under the pinning extended by $F$.
We set the coefficient to zero if the center is pinned. The
expectation gives $\Gamma^F_k$ since $j$ is selected with probability
$t_{ij}/K$ and $\E[2x-1]=J_{ij}(c,c')/(2t_{ij})$.

For $I$ we use the starting index and coefficient one. For a sum or
difference we choose a term uniformly and multiply its signed
coefficient by the number of terms. For products we start a new
independent estimate at the first endpoint and multiply the
coefficients. Each occurrence of $\E[\Pi^{F'}\mid F]$ uses an
independent round given $F$, retaining its pins throughout that
factor. We store each selection bit on first use. Membership
in $F'$ needs only the earlier memberships and selection bits
at a vertex and its neighbors and the strengths of incident edges.
This takes $(1+\Delta)^{O_R(1)}$ graph operations and
$\operatorname{poly}_R(2+\Delta,1+L)$ arithmetic work, with no oracle
queries.

Given the first endpoint the next factor estimates
the corresponding row. Averaging over that endpoint gives the
product. The path uses only the graph, strengths, and random
choices, even if a pin makes a coefficient zero.

\emph{Cost.}
There are $O_R(1)$ rounds, and each backward Newton step at most
doubles the number of factors plus one, so $\Pi$ and $I-\Pi A$ use
at most $2^{O_R(1)}=O_R(1)$ factors, each moving at most $R$ edges.
Thus $|B|$ is bounded by a known integer of size $O_R(1)$.
To draw $B$ conditional on the sampled endpoint $j$, we generate
independent paths until one ends at $j$. Generating each candidate path
uses only the graph, rational strengths, and random choices, with no
oracle queries, and takes $\operatorname{poly}_R(2+\Delta,1+L)$ work.
If the endpoint has probability $p_j>0$, we generate $1/p_j$ paths in
expectation; averaging over $j$ gives the number of possible endpoints,
at most $q(1+\Delta)^{O_R(1)}$. Only the accepted path needs oracle
queries for its pin checks, edge bits, and covariance estimates, which
take $O_{R,N}(1)$ expected oracle queries and
$\operatorname{poly}_{R,N}(2+\Delta,1+L)$ expected work outside the
oracles.
\end{proof}

\subsection{Applying Residual Correction}\label{subsec:tb-exact}

The estimates in Sections~\ref{subsec:tb-estimator}
and~\ref{subsec:tb-inverse} can be negative.
We first explain how to use them in the reduction of
Section~\ref{subsec:reductions}. The key observation is that mixing
the output with a uniform spin need not change the residual distribution.

\paragraph{Mixing with a uniform spin.}
Let $\pi$ be uniform on $[q]$ and fix a rational $0<\delta\le1$.
In Theorem~\ref{thm:exactification}, we allow \textsc{Reduce} to return
a sample from $\widetilde\mu\defeq(1-\delta)\pi+\delta\mu_v^\tau$
when its queries are answered from the original conditional distributions;
we require sensitivity at most $\delta/(2q)$ and take
$\varepsilon\defeq\delta b/(64q^2M^2)$. The same conclusion holds with
an additional polynomial dependence on $1/\delta$ and
$\operatorname{len}(\delta)$.

Indeed, we keep the original \textsc{Base} in \textsc{Draw} and
in every query of \textsc{Propose}, and only in the rejection test of
\textsc{Correct} do we replace $f$ by
$\tilde f\defeq(1-\delta)\pi+\delta f$.
This corresponds to returning a uniform spin with probability
$1-\delta$ and running \textsc{Base} otherwise. Since
\[
 \widetilde\mu=\tilde f+\delta\gamma\rho,
\]
the required residual distribution is still $\rho$.
We use $\lceil(8q^2M/\delta)^2\rceil$ trials per row in
Algorithm~\ref{alg:ci-step}. The same column coupling gives output
distribution $\widetilde\mu$ and bounds the number $X$ of residual queries by
\[
 \frac{\E[X]}{\gamma}\le
 \frac{\delta}{2q}+\frac{\delta}{8q}+\frac{\gamma M^2}{b}
 \le\frac{3\delta}{4q}.
\]
Since $\gamma=8q\varepsilon$, we have
$\E[X]\le\frac{3}{4q}\delta\gamma\le(1-\delta\varepsilon)\delta\gamma$
and
$d(c)-\tilde f(c)\ge7\delta\varepsilon-\E[X]\ge7\delta\varepsilon-6\delta\varepsilon=\delta\varepsilon$.
Hence Theorem~\ref{thm:correction} gives \textsc{Correct} with mass
$\delta\gamma$ and $\kappa\defeq\delta\varepsilon$. With the original
\textsc{Base}, \textsc{Draw} therefore samples $\mu_v^\tau$.

We now combine Lemmas~\ref{lem:tb-center}, \ref{lem:tb-experiment},
and~\ref{lem:tb-precond} with this mixed-output version of
Theorem~\ref{thm:exactification}.

\begin{proof}[Proof of Theorem~\ref{thm:twoband}]
We choose $\zeta\le1/(4q^2H_*)$ small enough for
Lemma~\ref{lem:tb-precond}, then fix $R,N$ as there and
write $E\defeq I-\Pi A$.

\emph{The reduction.}
By~\eqref{eq:tb-id},
\[
 m-\hat m=E(m-\hat m)+\Pi(\E[g]-\hat m).
\]
We choose $c$ uniformly in $[q-1]$, let $i\defeq(v,c)$, and choose
$P=E$ or $P=\Pi$ with equal probability. We draw only the endpoint
$k$ of a row estimate $(k,B)$ for $P_i$, and at $k$ we obtain a
scalar $Z$ as follows:
\begin{itemize}
\item For $E$, we take the indicator $Y_k$, using one exact spin query
unless the spin is pinned.
\item For $\Pi$, we take $\widehat g_k$ from Section~\ref{subsec:tb-estimator},
using an exact spin query for each new free spin of $X$ and conditioning
on all earlier answers in this sample.
\end{itemize}
We return to the original pinning $\tau$, and only now draw $B$
conditional on $k$, independently of the spin queries. Under $\tau$
we use Lemma~\ref{lem:tb-center} twice at accuracy $N^{-4}$ to draw
independently a unit vector $\widehat Y_v$ for the sampled spin at
$v$ and a spin indicator $\widehat Y_k$ at $k$, and we return a spin
according to
\[
 (1-\delta)\pi+\delta\bigl[\widehat Y_v+
       2(q-1)B(Z-\widehat Y_k)(e_c-e_q)\bigr].
\]
The entries sum to one. As $B,Z$ have known constant bounds, a fixed
rational $\delta>0$ makes every entry nonnegative. Taking expectations
gives $\widetilde\mu$ by the displayed identity for $m-\hat m$.

\emph{Sensitivity.}
Given $P,i,k$, only the probabilities of $c$ and $q$ vary with a
query answer. Since $B$ is drawn afterwards, the sensitivity of this
query is $2\delta(q-1)|\E[B\mid P,i,k]|$ times the range of the
conditional means of $Z$ over the answers. The sum of these ranges
in expectation is at most one for $Y_k$ and at most
$\mathcal S(\widehat g_k)\le\zeta$ for $\widehat g_k$ (by the triangle
inequality through $q$, since distinct maximizer and minimizer in
$[q-1]$ contribute separate terms).
Since $\Pr[k\mid P,i]\E[B\mid P,i,k]=P_{ik}$, averaging yields
\[
 I_v^\tau\le\delta(q-1)(\|E\|+\|\Pi\|\zeta)\le\delta/(2q).
\]

\emph{Cost and completion.}
The query count has bounded second moment by
Section~\ref{subsec:tb-estimator}. We fix $M$ accordingly and use
Lemma~\ref{lem:tb-center} at accuracy $\varepsilon$ for
\textsc{Approximate}.
All parameters are constants. Both procedures use $O(1)$ expected
pin, field, and edge queries and $\operatorname{poly}(2+\Delta,1+L)$
expected work outside the oracles. The correction argument applies
to each cost separately. When restoring a trial, we undo only its
local changes, retaining the spins and edge selections already
stored by \textsc{EvalSpin} in Section~\ref{subsec:ci-update}.
\end{proof}
\section{Constructing the Walk for Matchings}\label{app:mat-predict}

In this appendix, we prove Lemma~\ref{lem:mat-predict} by
constructing a walk on the path tree starting at low activity and
appending one bit at each refinement. Section~\ref{subsec:mat-schedule}
presents the multiscale schedule \textsc{BuildWalk} and bounds its
total work; Section~\ref{subsec:mat-start} constructs one refinement
and telescopes its expected calls via the ratio of the two new node
values; and Section~\ref{subsec:mat-type} implements a refined step
using Bernoulli factories and bounds the non-oracle work.

\subsection{The Multiscale Algorithm}\label{subsec:mat-schedule}

Write $\mathcal L(s)$ for a walk from $s$ to a leaf using
\textsc{WalkStep} of Definition~\ref{def:mat-level}. It returns the
first child $i$ and the last bit $H$ of the leaf's string, complemented
if the walk has odd length. At a leaf we return $(s,t_s)$.
Given $H$, we flip a $\rho^H$-coin or a $\rho^{1-H}$-coin to obtain
respectively the biases
\[
 F_s\defeq\E[\rho^H],\qquad G_s\defeq\E[\rho^{1-H}].
\]
Both biases are at least $\rho$ and $F_s+G_s=1+\rho$.
Since the first step reverses parity,
at internal nodes we have
\begin{equation}\label{eq:mat-interface}
 F_s=\E_{i\sim Q_s}[G_i],\qquad G_s=\E_{i\sim Q_s}[F_i].
\end{equation}

\paragraph{Initialization.}
At activity $u_{\mathrm{init}}>0$ with $u_{\mathrm{init}}\Delta\le1$,
$\textsc{Initialize}(u_{\mathrm{init}})$ uses $\rho=1/2$ and assigns
the single bit $0$ and $V_s=1$ to each internal node. If there are
$k$ nonleaf children, \textsc{WalkStep} chooses each with probability
$u_{\mathrm{init}}/2$ and the added leaf with bit $0$ or $1$ with
probabilities $ku_{\mathrm{init}}/2$ and $1-ku_{\mathrm{init}}$,
respectively. The two leaf values are $1/u_{\mathrm{init}}$ and
$2/u_{\mathrm{init}}$, so the sum in~\eqref{eq:mat-normalization} is
$u_{\mathrm{init}}/2$ for every child. The chance of continuing is at
most $1/2$ per step, giving at most two expected steps.

\paragraph{Refinement.}
Given a walk $\mathcal L$ at activity $u_o$ with rational parameter $\rho_o$
and $g\in\{1,4\}$, $\textsc{Refine}(\mathcal L,g)$ appends a zero to
the root string and sets
\[
 u\defeq g u_o,\qquad
 \rho\defeq
 \begin{cases}
  \rho_o/(1+4\rho_o) & \text{if }g=4,\\
  2\rho_o/(1+\rho_o^2) & \text{if }g=1.
 \end{cases}
\]
Let $T\defeq1+\sqrt{u\Delta}$. Throughout, $\mathcal P$ denotes a
polynomial in $1/\rho_o$ and $1/(1-\rho_o)$ with universal degree
and coefficients that may vary by occurrence.
We count a call to the preceding walk even if we stop after one step.

\begin{lemma}[One refinement]\label{lem:mat-refine}
$\textsc{Refine}(\mathcal L,g)$ produces a walk satisfying
\eqref{eq:mat-normalization} at activity $u$ with parameter $\rho$.
A walk to a leaf from any node uses at most
$\mathcal P T\log(2T)$ expected calls to the preceding walk.
\end{lemma}

Algorithm~\ref{alg:mat-schedule} iterates initialization and
refinement to build the walk of Lemma~\ref{lem:mat-predict}.

\begin{algorithm}[htbp]
\caption{$\textsc{BuildWalk}(\lambda,\Delta)$}\label{alg:mat-schedule}
\KwIn{Rational activity $\lambda>0$ and degree bound $\Delta\ge1$.}
\KwOut{The walk and parameter $\rho$ of Lemma~\ref{lem:mat-predict}.}
$J\gets\min\{j\ge0:4^j\ge\lambda\Delta\}$\;
$(\mathcal L,\rho)\gets\textsc{Initialize}(\lambda/4^J)$\;
\lFor{$j\gets1$ \KwTo $J$}{$(\mathcal L,\rho)\gets\textsc{Refine}(\mathcal L,4)$}
\While{$1/\rho-1>1/(2(1+\lambda\Delta))$}{
 $(\mathcal L,\rho)\gets\textsc{Refine}(\mathcal L,1)$\;
}
\Return $(\mathcal L,\rho)$\;
\end{algorithm}

\paragraph{Number of refinements.}
Each quadrupling adds $4$ to $1/\rho$, so we reach $\lambda$
with $1/\rho=2+4J$. At fixed activity each refinement squares
$(1-\rho)/(1+\rho)$. After $d$ such refinements,
\[
 \frac{1-\rho}{1+\rho}
 =\left(1-\frac{2}{3+4J}\right)^{2^d}
 \le \exp\left(-\frac{2^{d+1}}{3+4J}\right).
\]
The loop stops when this ratio is at most $1/(5+4\lambda\Delta)$.
Since $\lambda\Delta\le4^J$, this takes $O(\log(2+J))$ steps.

\paragraph{Work.}
Let $\mathsf A_j$ be the bound in Lemma~\ref{lem:mat-refine}
at stage $j$. Section~\ref{subsec:mat-type} bounds the construction
work of \textsc{BuildWalk} and the expected work of a walk at any
stage outside calls to the preceding walk by
$\mathsf B=\operatorname{poly}_\lambda(2+\Delta)$, including the
initial walk. Since stopping a stage-$(j-1)$ walk after one step
uses at most as much work as a full walk, a work bound $W$ at
stage $j-1$ gives $\mathsf B+\mathsf A_jW$ at stage $j$ by Wald's
identity. Thus $\mathsf B\prod_j(1+\mathsf A_j)$ bounds the final
walk and in particular its first step.

Throughout, $1/\rho\le2+4J$. At quadrupling $j$, $\rho_o\le1/2$
and $T=1+2^j\sqrt{\lambda\Delta/4^J}\le1+2^j$.
Lemma~\ref{lem:mat-refine} therefore gives
$\log(1+\mathsf A_j)\le j\log2+O(\log(2+J))$.
Before each later refinement $1-\rho_o>1/(3+2\lambda\Delta)$
and $T\le1+2^J$, giving $\log(1+\mathsf A_j)=O(1+J)$.
Since $J=\frac{\log\Delta}{2\log2}+O_\lambda(1)$, the logarithm
of the expected work is at most
\[
 \tfrac12 J(J+1)\log 2+O_\lambda((1+J)\log(2+J))
 =\frac{(\log\Delta)^2}{8\log 2}
  +O_\lambda\bigl(\log(2+\Delta)\log\log(3+\Delta)\bigr).
\]

\subsection{One Refinement along a Single Walk}\label{subsec:mat-start}

We now construct the refined transition probabilities of
$\textsc{Refine}(\mathcal L,g)$ and prove Lemma~\ref{lem:mat-refine}
assuming the single-step call bound of Lemma~\ref{lem:mat-step-cost}.
We index a refined node by $(s,b)$, where $s$ includes the old
string and $b$ is the appended bit. We write $Q_{o,s},V_{o,s},F_s,G_s$
for the preceding walk and $V_s(b)$ for the new value. From $(s,1)$
we always append $0$ at the child. From $(s,0)$ we mix the two
possibilities to satisfy~\eqref{eq:mat-normalization}.

\paragraph{The factor four.}
The mixture for bit $0$ will require $\rho g a^2 K<1$ with
$a>1$ and $K\defeq(1+\rho_o)^2/(4\rho_o)$. This explains the
factor four. A larger fixed $g$ would force $1/\rho$ to grow
geometrically since $1/\rho>g/(4\rho_o)$. Our choices give
\[
 1-\rho g K=
 \begin{cases}
  \rho_o(2-\rho_o)/(1+4\rho_o)&\text{if }g=4,\\
  (1-\rho_o)^2/(2(1+\rho_o^2))&\text{if }g=1.
 \end{cases}
\]
We take $a\defeq1+(1-\rho g K)/4$. Then $1<a\le5/4$,
$1/(a-1)\le\mathcal P$, and $\rho g a^2K\le1-2(a-1)$, since
$(1-4t)(1+t)^2=1-2t-7t^2-4t^3\le1-2t$ for $t\defeq a-1>0$.

\paragraph{Choosing the new bit.}
Set $h\defeq\rho g a^2/\rho_o$. We define the two new values by
\[
 V_s(0)\defeq aV_{o,s}x_s,\qquad V_s(1)\defeq\frac{aV_{o,s}}{h d_s},
 \qquad
 (x_s,d_s)\defeq
 \begin{cases}
 (F_s,\E_{i\sim Q_{o,s}}[x_i])&\text{at internal nodes},\\
 (F_s/(ag),G_s/a)&\text{at leaves}.
 \end{cases}
\]
At a leaf $V_{o,s}F_s=1/u_o$ and $F_sG_s=\rho_o$, giving the
required values $1/u,1/(u\rho)$.

For a parent bit $b$ and child bit $b'$, we multiply $Q_{o,s}(i)$
by the corresponding entry below:
\[
\begin{array}{c|cc}
 & b'=0 & b'=1\\ \hline
 b=0 & h x_s x_i & x_s/d_i\\
 b=1 & x_i/d_s & \text{unused}
\end{array}
\]
Each column separately preserves~\eqref{eq:mat-normalization}:
dividing the entry by $V_i(b')$ gives
$g\rho V_s(b)/(\rho_o V_{o,s}V_{o,i})$. Hence any convex
combination of the two columns preserves~\eqref{eq:mat-normalization},
and it remains to make the total probability one.

\emph{Parent bit $1$.}
The weights already sum to one. We denote this distribution by $P_s$,
so $d_sP_s(i)=Q_{o,s}(i)x_i$.
A trial draws $(i,H)\gets\mathcal L(s)$ and tests a
$\rho_o^{1-H}$-coin. On heads it accepts $i$ unless $i$ is a leaf,
in which case it also requires an independent $1/(ag)$-coin to
come up heads. Given $i$, the first test succeeds with probability
$F_i$ by~\eqref{eq:mat-interface}, so the trial succeeds with
probability $d_s$. To also supply a $d_s$-coin at a leaf $s$, we
use the same first test followed by a $1/a$-coin. In either case,
since $G_s\ge\rho_o$ and $ag\le5<6$, we have
$\rho_o/6\le G_s/(ag)\le d_s\le G_s$.

\emph{Parent bit $0$.}
The two columns have masses $1-\beta_s$ and $1+\alpha_s$, where
\[
 \beta_s\defeq1-hF_sd_s\ge1-\rho g a^2 K\ge2(a-1),\qquad
 \alpha_s\defeq F_s\E_{Q_{o,s}}[1/d_i]-1 .
\]
Indeed, $F_sd_s\le F_sG_s\le(1+\rho_o)^2/4$.
Since $\E_{Q_{o,s}}[G_i]=F_s$, expanding the square gives
\begin{equation}\label{eq:mat-square}
 F_s\alpha_s=A+\E\left[\frac{(d_i-F_s)^2}{d_i}\right]\ge0,
 \qquad A\defeq\E[G_i-d_i].
\end{equation}
Thus we mix the two columns in the ratio $\alpha_s:\beta_s$.
To analyze the cost, write $r_s\defeq\rho V_s(1)/V_s(0)=\rho/(h x_s d_s)$,
which equals one at a leaf. At an internal node,
\begin{equation}\label{eq:mat-shift}
 r_s=\frac{\rho}{hF_sd_s},\qquad
 P_s(i)r_i=\frac{r_s F_s}{d_i}Q_{o,s}(i).
\end{equation}
In particular $\E_{P_s}[r_i]=r_s(1+\alpha_s)$, and the mixture is
\begin{equation}\label{eq:mat-theta}
 \bigl(Q_{(s,0)}(i,0),Q_{(s,0)}(i,1)\bigr)
 =\frac{P_s(i)}{r_s(\alpha_s+\beta_s)}(\rho\alpha_s,r_i\beta_s).
\end{equation}

\begin{lemma}[One walk step]\label{lem:mat-step-cost}
At every internal node $s$, we can implement the step $Q_{(s,b)}$
for either bit $b\in\{0,1\}$ with at most $\mathcal P T\log(2T)\alpha_s$
expected calls to the preceding walk.
\end{lemma}

\begin{proof}[Proof of Lemma~\ref{lem:mat-refine}]
The construction above satisfies~\eqref{eq:mat-normalization} at
$(u,\rho)$, and Lemma~\ref{lem:mat-step-cost} implements $Q_{(s,b)}$;
to bound the expected calls, we charge each step to the increase in $r_s$.
At bit $1$ the expected increase is $r_s\alpha_s$. At bit $0$,
summing over the child's bit in~\eqref{eq:mat-theta} and using
$\rho=r_s(1-\beta_s)$ and $\E_{P_s}[r_i]=r_s(1+\alpha_s)$ gives
\[
 \E_{Q_{(s,0)}}[r_i]=\E_{P_s}[r_i]+
 \frac{\beta_s\operatorname{Var}_{P_s}(r_i)}{r_s(\alpha_s+\beta_s)}
 \ge r_s(1+\alpha_s).
\]
Since $r_s\ge\rho$ (as $hF_sd_s=1-\beta_s<1$ at internal nodes and
$r_s=1$ at leaves) and the terminal ratio is $1$, summing along
the walk to a leaf at time $\tau$ gives
\[
 \rho\,\E_Q\Bigl[\sum_{t<\tau}\alpha_{S_t}\Bigr]
 \le\E_Q[r_{S_\tau}-r_{S_0}]\le1 .
\]
Here $S_t$ denotes the node without the appended bit.
Lemma~\ref{lem:mat-step-cost} now gives the bound since
$1/\rho\le1/\rho_o+4$.
\end{proof}

\subsection{Implementing a Walk Step}\label{subsec:mat-type}

We now implement the refined walk step of Section~\ref{subsec:mat-start}
in Algorithm~\ref{alg:mat-refine}, prove Lemma~\ref{lem:mat-step-cost},
and bound the non-oracle work to complete Lemma~\ref{lem:mat-predict}.
At $(s,1)$ we repeat the trial for $P_s$ until success, denoting
rejection by $\bot$; recall from Section~\ref{subsec:mat-start} that
one such trial at any node $j$ implements a $d_j$-coin. At $(s,0)$ we
first propose $j$ from $Q_{o,s}$. The factor $1/d_j$ occurs both in
the weight of $(j,1)$ in~\eqref{eq:mat-shift} and in the square
in~\eqref{eq:mat-square}, so we can use a common test for the two
outcomes.

To flip an $A$-coin we draw $i\sim Q_{o,s}$ and run an independent
trial at $i$ (treating the second coin test as passing automatically
when an internal $i$ proposes a nonleaf child), returning $1$ if the
first test succeeds and the second fails. Conditional on $i$, this
occurs with probability $G_i-d_i$, giving bias $A=\E_{i\sim Q_{o,s}}[G_i-d_i]>0$
(positive at the added leaf since $a>1$).

Algorithm~\ref{alg:mat-refine} implements $\textsc{WalkStep}^{\mathcal L}(s,b)$
using the stage parameters $\rho,a$ of Sections~\ref{subsec:mat-schedule}--\ref{subsec:mat-start};
each factor in a product uses independent draws, and when we need
only the first child of a walk we stop after one step.

\begin{algorithm}[htbp]
\caption{$\textsc{WalkStep}^{\mathcal L}(s,b)$ for the refined walk}\label{alg:mat-refine}
\KwIn{An internal node $(s,b)$ and multiplier $g$.}
\KwOracle{Preceding walk $\mathcal L$ with parameter $\rho_o$.}
\KwOut{A child and its new bit, distributed according to $Q_{(s,b)}$.}
\If{$b=1$}{
 \Repeat{$i\ne\bot$}{$i\gets$ one trial for $P_s$\;}
 \Return $(i,0)$\;
}
\While{true}{
 $j\gets\mathcal L.\textsc{WalkStep}(s)$\;
 \If{$\textsc{Flip}(\rho_o/(8d_j))=1$}{
  \uIf{$\textsc{Flip}(1/2)=0$}{
   \If{$\textsc{Flip}\bigl(\rho g a^2(d_j A+(d_j-F_s)^2)/2\bigr)=1$}{
    $i\gets$ one trial for $P_s$\;
    \lIf{$i\ne\bot$}{\Return $(i,0)$}
   }
  }
  \lElseIf{$\textsc{Flip}(\rho_o F_s\beta_s/2)=1$}{\Return $(j,1)$}
 }
}
\end{algorithm}

For the first division in Algorithm~\ref{alg:mat-refine}, we use
$\kappa=1/4$ in Lemma~\ref{lem:division}, since
$d_j\ge\rho_o/6$ and $\rho_o/(8d_j)\le3/4$. For the $\beta_s$-coin
in the final test, we use $\beta_s=1-hF_sd_s=1-\rho g a^2 d_s F_s/\rho_o$:
we divide the product of $\rho g a^2$-, $d_s$-, and $F_s$-coins by
$\rho_o$ and complement the result. Here $\rho g a^2<1$ since
$\rho g a^2 K<1$ and $K=(1+\rho_o)^2/(4\rho_o)>1$, and the relative
gap is $\beta_s\ge2(a-1)$, so we take $\kappa=2(a-1)$.

\paragraph{Sampling a squared difference.}
For a sign of mean $\xi$, a coin of bias $\xi^2$ would have to
return $0$ almost surely at $\xi=0$, where every finite sign
sequence has positive probability~\cite{ko}. The positive term
$d_jA$ lets us stop two walks in parallel.

For fixed $j$, let $x\defeq d_jA$ and $\xi\defeq d_j-F_s$.
Each $x$-coin uses independent $d_j$- and $A$-coins.
For a sign of mean $\xi$, we choose uniformly between $2X-1$
for a $d_j$-coin $X$ and $1-2Y$ for an $F_s$-coin $Y$.
With these inputs, Lemma~\ref{lem:mat-square-exp} supplies
the remaining factor in the acceptance test for bit $0$.

\begin{lemma}[Bernoulli factory for $(x+\xi^2)/2$]\label{lem:mat-square-exp}
From independent signs of mean $\xi$ and independent $x$-coins
with $0<x\le1$, we can sample a coin of bias $(x+\xi^2)/2$ using
$O(\log(2/x)+\xi^2/x)$ expected input draws and
$O(x^{-1}\log(2/x))$ expected additional bit operations.
\end{lemma}

\begin{proof}
We first choose uniformly between an $x$-coin and a sure head.
On tails we return $0$. On heads we run two independent random
walks from $0$ in parallel. In each round each active walk stops
with probability $p\defeq x/(1+x)$. Otherwise it takes two
independent steps in $\{\pm1\}$ of mean $\xi$. We return $0$ as
soon as either walk returns to $0$ and $1$ when both have stopped.

For a $p$-coin we compare the $x$-coin to a sure head as in
Section~\ref{sec:counts}, using at most two flips in expectation.

\emph{Output distribution.}
Let $R(p)$ be the probability of stopping before returning
when each round starts with a $p$-coin, $0<p\le1$. Write $z\defeq1-p$.
If we continue past returns until the first head, each visit to
$0$ starts an independent trial. Summing the visit probabilities
over step pairs gives the expected number of visits (including the
initial one):
\[
 \frac1{R(p)}
 =\sum_{n\ge0}\binom{2n}{n}
 \left(\frac{z(1-\xi^2)}4\right)^n
 =\frac1{\sqrt{1-z+z\xi^2}}.
\]
The initial choice gives heads with probability $(1+x)/2$.
By independence, the output bias is
\[
 \frac{1+x}2 R(p)^2
 =\frac{1+x}2\bigl(p+(1-p)\xi^2\bigr)=\frac{x+\xi^2}2.
\]

\emph{Expected work.}
Let $\gamma_n$ be the probability of no return in $2n$ steps
without stopping coins. With stopping probability $1/(n+1)$
we see a head in the first $n+1$ tests with probability at least
$1-\mathrm e^{-1}$. This event and no return in $2n$ steps
together guarantee success. Thus
\[
 (1-\mathrm e^{-1})^2\gamma_n^2\le R(1/(n+1))^2\le1/(n+1)+\xi^2 .
\]
For a walk to start round $n+1$, it must still be active and
the other walk must be active or have stopped before returning.
By independence this has probability at most
\[
 z^n\gamma_n\bigl(z^n\gamma_n+R(p)\bigr)
 \le 2z^n\bigl(\gamma_n^2+R(p)^2\bigr)
 =O\bigl(z^n(1/(n+1)+p+\xi^2)\bigr).
\]
Each round costs a constant expected number of draws. Since
$x/2\le p=x/(1+x)\le\min(x,1/2)$ gives $z=1-p\ge1/2$, summing
gives $O(\log(2/p)+\xi^2/p)$ because
$\sum_{n\ge0}z^n/(n+1)=-\log(p)/z$.
Updating the positions and flipping the $p$-coins cost
$O(\log(n+2))$ expected bit operations per active round; summing
against the survival bound $z^n$ gives $O(p^{-1}\log(2/p))$ by
Jensen's inequality for a geometric variable.
\end{proof}

\begin{proof}[Proof of Lemma~\ref{lem:mat-step-cost}]
\emph{Distribution.}
We verify Algorithm~\ref{alg:mat-refine}. Bit $1$ follows from the trial for $P_s$, which succeeds with
probability $d_s\ge\rho_o/6\ge1/\mathcal P$. At bit $0$ a single
iteration returns $(i,0)$ or $(i,1)$ with respective probabilities
\begin{align*}
 d_sP_s(i)\frac{\rho_o\rho g a^2}{32}
 \E_{j\sim Q_{o,s}}\left[A+\frac{(d_j-F_s)^2}{d_j}\right]
 &=\frac{\rho_o^2}{32r_s}P_s(i)\rho\alpha_s,\\
 Q_{o,s}(i)\frac{\rho_o^2 F_s\beta_s}{32d_i}
 &=\frac{\rho_o^2}{32r_s}P_s(i)r_i\beta_s,
\end{align*}
by~\eqref{eq:mat-shift} and~\eqref{eq:mat-square}.
Comparing with~\eqref{eq:mat-theta} gives the desired distribution
and success probability $\rho_o^2(\alpha_s+\beta_s)/32\ge1/\mathcal P$.

\emph{A lower bound on $A$.}
At any internal $i$ the probability of choosing the added leaf
and passing the first test is $\rho_o V_{o,i}$.
Indeed, summing $Q_{o,i}(j)F_j=Q_{o,i}(j)/(u_o V_{o,j})$
over that leaf's strings gives this value by~\eqref{eq:mat-normalization}.
Since the added leaf is the sole leaf child of $i$, only these
trials can fail the second test. With $c\defeq(a-1)/a$,
\[
 G_i-d_i=
 \begin{cases}
 (1-1/(ag))\rho_o V_{o,i}\ge c\rho_o V_{o,i}&\text{at internal nodes},\\
 cG_i=c u_o\rho_o V_{o,i}\ge c\rho_o&\text{at leaves}.
 \end{cases}
\]
Since $Q_{o,s}$ chooses the added leaf with probability at least
$\rho_o V_{o,s}$, we have $A\ge c\rho_o^2 V_{o,s}$. Applying
Jensen's inequality and~\eqref{eq:mat-normalization} to the added
leaf and the at most $\Delta$ internal children of $s$ gives
\[
 \frac1A\le \E\left[\frac1{G_i-d_i}\right]
 \le\frac{(1+u_o\Delta)V_{o,s}}c
 \le\frac{(1+u_o\Delta)A}{c^2\rho_o^2}.
\]
Hence $1/A\le\sqrt{1+u_o\Delta}/(c\rho_o)\le\mathcal P T$.

\emph{Expected calls.}
Each trial for $P_s$, sign, or $x$-coin uses $O(1)$ calls to
the preceding walk. The divisions take $\mathcal P$ expected
flips. We can charge the cost of Lemma~\ref{lem:mat-square-exp}
even when the earlier tests fail. Thus $j\sim Q_{o,s}$ before
any test, $x=d_j A\ge\rho_o A/6$, and~\eqref{eq:mat-square} gives
\[
 \E\!\left[\frac{\xi^2}{x}\right]
 =\frac1A\E\!\left[\frac{(d_j-F_s)^2}{d_j}\right]
 =\frac{F_s\alpha_s}A-1 .
\]
Since $F_s\alpha_s/A\ge1$ by~\eqref{eq:mat-square} and
$A\le F_s\le1$, either bit costs at most
$\mathcal P\log(2/A)F_s\alpha_s/A\le\mathcal P T\log(2T)\alpha_s$
expected calls per iteration. The success probability is at least
$1/\mathcal P$, so the lemma follows by Wald's identity.
\end{proof}

\paragraph{Graph and arithmetic work.}
Each stage stores its parameters and a pointer to its predecessor.
A walk keeps its first child with its string, the parity of the
number of steps, and the temporary vertex deletions of
Section~\ref{sec:mat}. Each call restores the deletion stack on
return. At stage zero we scan the remaining neighbors at each
step, sample from at most $\Delta+2$ rational weights of
$O_\lambda(1+J)$ bits as in Section~\ref{sec:counts}, and take at
most two expected steps.

After the quadruplings we have $\rho=1/(2+4J)$. At fixed activity
each update at most doubles the bit length of its denominator up to
an additive constant (with smaller numerator). Thus all rational
schedule parameters and the bounds $\kappa$ for division have
$\operatorname{poly}_\lambda(1+J)$ bits after $O(\log(2+J))$ accuracy
rounds. Since $1/\rho_o\le2+4J$ and $1-\rho_o>1/(3+2\lambda\Delta)$,
$\mathcal P,T,1/A,1/\kappa$, and $\mathsf A_j$ are all
$\operatorname{poly}_\lambda(2+\Delta)$, so we can construct the
walk in $\operatorname{poly}_\lambda(2+\Delta)$ work.

Section~\ref{sec:counts} and Lemmas~\ref{lem:division}
and~\ref{lem:mat-square-exp} give $\operatorname{poly}_\lambda(2+\Delta)$
expected work per iteration outside calls to the preceding walk.
Each iteration makes at least one such call, so
Lemma~\ref{lem:mat-refine} also bounds the expected number of
iterations over the walk. Wald's identity now gives the claimed
bound on $\mathsf B$ in Section~\ref{subsec:mat-schedule} and
hence Lemma~\ref{lem:mat-predict}.
\section{An AND--OR Tree Gadget}\label{app:mat-block}

In this appendix, we prove Lemma~\ref{lem:mat-block}. Each leaf bit
is fair in both gadgets; the difficulty is to simulate the
correlations among the bits when the algorithm can choose its next
leaf after each answer. Section~\ref{subsec:mat-win} constructs the
gadgets and establishes the winning-probability bound,
Section~\ref{subsec:mat-sim} gives the online simulator assuming
a transcript Hellinger bound (Lemma~\ref{lem:mat-aff}), and
Section~\ref{subsec:mat-info} proves Lemma~\ref{lem:mat-aff}.
Throughout this appendix $C_0$ denotes an absolute constant that
may change between occurrences.

\subsection{Construction and Winning Probability}\label{subsec:mat-win}

Since $B$ is even, we assign signs $\chi(i)\in\{\pm1\}$ to the child
indices, half positive and half negative. At every nonleaf $v$ of
even depth we choose an independent uniform sign $G_v$. Each leaf
$z$ receives a sum $x_z$ of $m$ increments. For the two moves
$i,j$ after $v$ on its path, the increment is
\[
 \chi(i)G_v \quad\text{in gadget }1,\qquad
 \chi(i)\chi(j)G_v \quad\text{in gadget }0 .
\]
In gadget $1$, MAX (the $1$-player) controls the increment. In
gadget $0$, MIN (the $0$-player) controls it after seeing the first
move. In both cases exactly half the controlling player's moves
give each sign.

Given the signs, we draw independent bits, once for all queries,
with
\[
 \Pr[b_z=1\mid x_z]=\frac{1}{1+\mathrm e^{-\alpha x_z}},
 \qquad \theta\defeq\frac{\sqrt m}{4\ell},\qquad
 \alpha\defeq\frac{4\log B}{\theta}.
\]
Each bit is fair by symmetry.

Fix all the signs and leaf bits. Against any opponent, the uniform
move of the $d$-player makes each increment fair given all earlier
pairs of moves. Thus the sum at the reached leaf has the distribution
of a simple random walk $S_m$. The chance of reaching a leaf with
$(2d-1)x_z\ge\theta$ is
\[
 \Pr[S_m\ge\theta]\ge\tfrac12-(\theta+1)\sqrt{2/m}
 \ge\tfrac12-1/(2\ell).
\]
Indeed, the largest atom after $2k$ steps is
$\binom{2k}k4^{-k}=\prod_{j=1}^k(1-1/(2j))\le1/\sqrt{k+1}$,
and one more step cannot increase it, so every atom of $S_m$ has
mass at most $\sqrt{2/m}$. Since $\Pr[S_m\ge0]\ge1/2$ by symmetry
and fewer than $\theta+1$ integers lie in $[0,\theta)$, the first
inequality follows; the second uses $\theta=\sqrt m/(4\ell)$ and
$m\ge\ell^{10}$.

Now fix just the signs. At each leaf with $(2d-1)x_z\ge\theta$, the
chance of $b_z\ne d$ is at most $\mathrm e^{-\alpha\theta}=B^{-4}$.
For any grandparent of leaves, the probability of at least
$r\defeq\lceil B/(2\ell)\rceil$ such errors among its $B^2$
grandchildren is at most
\[
 \binom{B^2}{r}B^{-4r}\le B^{-2r}\le\mathrm e^{-B}.
\]
Thus every grandparent has fewer than $r$ errors except with
probability $B^{2m}\mathrm e^{-B}\le\mathrm e^{-B/2}$.
Conditional on reaching any grandparent, the $d$-player moves once,
so each of its grandchildren is reached with probability at most
$1/B$, whatever the opponent does. On this event each grandparent has
at most $r-1<B/(2\ell)$ errors, so errors cost less than $1/(2\ell)$
in winning probability, proving $p_{\mathrm{root}}\ge1/2-1/\ell$.

\subsection{Exact Simulation}\label{subsec:mat-sim}

Let $P_d$ be the distribution of the transcript under gadget $d$.
As in Section~\ref{sec:mat-lower}, $T$ is the sum of the squared
query precisions and $H$ denotes Hellinger distance.

\begin{lemma}[Transcript bound]\label{lem:mat-aff}
For every deterministic algorithm making at most $Q$ adaptive
leaf queries,
\[
 H^2(P_0,P_1)\le \frac{C_0\ell^8}{m}
 \bigl(\E_0[T]+\E_1[T]\bigr).
\]
\end{lemma}

We prove this bound in Section~\ref{subsec:mat-info}. We adapt
the simulation of Ben-David and Blais~\cite[full version,
Algorithms~1--2, Lemma~28, and Claim~10]{bb}. They switch to
exact access using the sum of conditional squared Hellinger
distances. We switch using the likelihood ratio of the prefix
so that we can bound the cost separately on each input.

\begin{proof}[Proof of Lemma~\ref{lem:mat-block}]
Section~\ref{subsec:mat-win} establishes the winning-probability
bound; we now construct the simulator and bound its cost.
At each query, let $a_d$ be the likelihood of the previous
answers in gadget $d$ with the supplied queries fixed. We
multiply the conditional answer probabilities in order. If $a_1\notin[a_0/4,4a_0]$, we learn $d$
with one exact query. We then sample the pending and all subsequent
answers conditional on $d$ and the answers already given.

Otherwise we choose an answer $a\in\{0,1\}$ whose two
conditional probabilities $q_0,q_1$, including the query noise,
satisfy $t\defeq q_0+q_1\le1$. With probability $t$, we query $d$
at precision $|q_1-q_0|/t$ and return $a$ if the result is the
index $d'\in\{0,1\}$ maximizing $q_{d'}$ (breaking ties arbitrarily).
In all other cases we return $1-a$. Thus $t=0$ requires no query. On
input $d$ we return $a$ with probability $(t+q_d-q_{1-d})/2=q_d$.
When $t>0$ the expected cost is
\[
 \frac{(q_1-q_0)^2}{t}\le2(\sqrt{q_1}-\sqrt{q_0})^2
 \le2H^2(\operatorname{Ber}(q_0),\operatorname{Ber}(q_1)).
\]
The simulation is therefore exact and needs at most one query
to $d$ per answer.

For the cost analysis we fix the algorithm's private randomness
and stop its transcript just before switching or at termination.
The stopping rule depends only on the prefix, so
Lemma~\ref{lem:mat-aff} applies to the stopped distributions $P_0,P_1$.
At each internal node $a_d\le2\sqrt{a_0a_1}$. Multiplying the
one-answer bound by $a_d$ and summing by~\eqref{eq:hellinger-tree}
bounds the expected cost before switching by $4H^2(P_0,P_1)$.
At a switch, $a_d\le4(\sqrt{a_0}-\sqrt{a_1})^2$, so the exact
query costs at most another $4H^2(P_0,P_1)$ in expectation.

The expected leaf-query costs up to stopping are at most $\E_d[T]$
and differ by at most a factor of four between the two inputs.
Indeed, each query contributes its cost times the probability of its
prefix, where the test still holds. Lemma~\ref{lem:mat-aff} therefore
bounds the expected simulation cost by $(C_0\ell^8/m)\E_d[T]$ on
either input. Averaging over the private randomness proves the lemma.
\end{proof}

\subsection{Coupling the Signs along the Transcript}\label{subsec:mat-info}

We prove Lemma~\ref{lem:mat-aff}; fix a deterministic algorithm
making at most $Q$ adaptive leaf queries. We compare the two
transcript distributions one query at a time. For a prefix $y$ let
$P_d(y)$ be its probability and $L_d(y)$ its probability given the
signs. The answers determine the queries, so $L_d(y)$ factors over
leaves, with all queries to a leaf using the same bit. We consider
prefixes consistent with some assignment.

\paragraph{Changing one leaf bias.}
Given the signs and the prefix, the posterior log odds of a leaf
bit equal $\alpha x_z$ plus the log likelihood ratio of earlier
answers at that leaf. An exact answer fixes the bit instead.
Write $b$ for the posterior probability of a one. For a query
of precision $\varsigma$, the probability $q$ of either answer
is a convex combination of $b$ and $1-b$ with weights
$(1+\varsigma)/2$ and $(1-\varsigma)/2$. For $q>0$,
\begin{equation}\label{eq:mat-logit}
 \left|\frac{\partial\log q}{\partial(\alpha x_z)}\right|
 =\frac{\varsigma b(1-b)}q\le\varsigma ,
\end{equation}
since $q\ge\min(b,1-b)$. After an exact answer the probabilities
are constant, including any zero entry.

\paragraph{Choosing a coupling.}
We use the cost $w\defeq\varsigma^2$ of each query to decide
which increments to match. At each even-depth nonleaf $v$, group
the leaves below it by the sign $\chi(j)$ of the second move
after $v$. Let $n_v$ be the cost spent so far below $v$ and
$\pi_v$ the fraction spent in the positive group, with
$\pi_v=1/2$ if $n_v=0$. Zero-cost queries give independent fair
bits and leave all shares unchanged.

At each prefix we couple the two \emph{prior} sign distributions
independently over $v$. We draw $G_v^{(0)}$ uniformly and set
$G_v^{(1)}=G_v^{(0)}$ with probability $\pi_v$, negating it
otherwise. Equality matches the increments in the positive
group, and negation matches them in the negative group. Even
conditional on all equality choices, each family separately
consists of independent fair signs.

Write $-,+$ for the values just before and just after adding a
positive cost $w$. Both are known before the answer. Let $t$ be
the total cost through this query and $h\defeq1+\log(t/w)$.
At each even-depth nonleaf $v$ along its path, let $s_v$ be the
updated share of the queried group. Then
\begin{equation}\label{eq:mat-var}
 \prod_v s_v\ge w/t,\qquad
 \sum_v(1-s_v)\le h-1,\qquad
 \sum_v n_v^-|\pi_v^+-\pi_v^-|\le wh .
\end{equation}
Indeed, the group contains the whole subtree of the next even-depth
nonleaf, so each numerator is at least the next denominator.
The first denominator is $t$ and the last numerator is at least
$w$. Using $1-s_v\le-\log s_v$ and
$n_v^-|\pi_v^+-\pi_v^-|=w(1-s_v)$ (also on a first visit) gives the
remaining bounds.

An arbitrarily small query can have large $h$. On each transcript
of total cost $T>0$, concavity of $x\mapsto(1+\log x)^2$ for
$x\ge1$ gives
\begin{equation}\label{eq:mat-budget}
 \sum_{w>0}wh^2\le T\sum_{w>0}\frac wT(1+\log(T/w))^2
 \le TK^2,\qquad K\defeq1+\log Q ,
\end{equation}
since there are at most $Q$ queries. Also $\sum_{w>0}wh\le TK$
by Cauchy--Schwarz. Both bounds hold trivially if $T=0$.

\paragraph{Loss in one query.}
Let $A_\pi(y)\defeq\E_\pi[\sqrt{L_0(y)L_1(y)}]$, where the
expectation is under the coupling with shares $\pi$. For the
next answer let $q_d$ denote its conditional distribution given
$y$ and the signs in gadget $d$. Expanding $L_d(ya)=L_d(y)q_d(a)$
gives
\begin{align*}
 A_{\pi^-}(y)-\sum_{a=0}^1 A_{\pi^+}(ya)
 &=
 A_{\pi^-}(y)-A_{\pi^+}(y)
 +\tfrac12\E_{\pi^+}\bigl[\sqrt{L_0(y)L_1(y)}\,H^2(q_0,q_1)\bigr].
\end{align*}
The updated shares at $y$ are the old shares at each child $ya$.
Thus the left sides telescope over the transcript tree, starting
at one. Since $A_\pi(y)\le\sqrt{P_0(y)P_1(y)}$ by Cauchy--Schwarz,
their sum is at least $H^2(P_0,P_1)/2$.

Under the updated coupling let $D$ count choices along the path
that fail to match the increments. These choices are independent
with failure probabilities $1-s_v$. By~\eqref{eq:mat-var},
$\E[D^2]\le(h-1)+(h-1)^2\le h^2$.
The two prior log odds at the queried leaf differ by at most
$2\alpha D$. By~\eqref{eq:mat-logit} the vector of square roots
of answer probabilities has derivative of Euclidean norm at
most $\varsigma/2$. Thus $H^2(q_0,q_1)\le\alpha^2 wD^2$.
Even conditional on all the choices, Cauchy--Schwarz bounds the
mean of $\sqrt{L_0(y)L_1(y)}$ by $\sqrt{P_0(y)P_1(y)}$.
Using $2\sqrt{P_0(y)P_1(y)}\le P_0(y)+P_1(y)$ and summing the
answer terms over prefixes therefore costs at most
$C_0\alpha^2K^2\sum_d\E_d[T]$ by~\eqref{eq:mat-budget}.

\paragraph{Loss from changing the shares.}
For fixed $d,v$ and all signs except $G_v^{(d)}$, let $L_+,L_-$
be the likelihoods of $y$ under the two values of this sign.
Its conditional mean given the other signs and $y$ is
\[
 M_{d,v}(y)=\frac{L_+-L_-}{L_++L_-}.
\]

When only $\pi_v$ changes, conditioning on the other signs shifts the
conditional expectation of $\sqrt{L_0 L_1}$ by
\[
 \frac{\pi_v^+-\pi_v^-}{2}
 (\sqrt{L_{0,+}}-\sqrt{L_{0,-}})
 (\sqrt{L_{1,+}}-\sqrt{L_{1,-}}).
\]
This follows from the averages for equal and opposite signs. Using
$2|ab|\le a^2+b^2$ and
$(\sqrt{L_+}-\sqrt{L_-})^2\le(L_++L_-)M_{d,v}(y)^2$, changing one
share at a time keeps each marginal sign distribution fixed, so
averaging gives
\begin{equation}\label{eq:mat-share-cost}
 |A_{\pi^+}(y)-A_{\pi^-}(y)|
 \le\sum_d P_d(y)\sum_v|\pi_v^+-\pi_v^-|\,
       \E_d[M_{d,v}(y)^2\mid y].
\end{equation}

\paragraph{Information about one sign.}
Fix $d,v$ and condition on the other signs. The posterior mean
$M=M_{d,v}$ is a zero-mean martingale affected only by queries below
$v$. Flipping $G_v$ shifts the leaf log odds by $2\alpha$, so
by~\eqref{eq:mat-logit} an answer shifts $\log(L_+/L_-)$ by at most
$2\alpha\varsigma$, and $M=\tanh(\tfrac12\log(L_+/L_-))$ by at most
$\alpha\sqrt w$.

A large change of share may occur precisely when $|M|$ is large.
To allow for this dependence, we bound a higher moment of $M$.
For $w>0$ write $n\defeq n_v^-$, let $\xi$ be the increment of $M$,
and take $p\defeq\lceil\log(mQ)\rceil$.
Since $\xi$ has conditional mean zero, convexity gives
\[
 \E_d[(M+\xi)^{2p}\mid\text{past, other signs}]
 \le \tfrac12\big[(M+\alpha\sqrt w)^{2p}+(M-\alpha\sqrt w)^{2p}\big]
 \le (M^2+2p\alpha^2 w)^p .
\]
The last step follows by expanding and using
$\binom{2p}{2j}\le\binom pj(2p)^j$.

Dividing by $(n+w)^{p-1}$ and applying convexity with weights
$n/(n+w)$ and $w/(n+w)$, we see that the conditional expected
increase of $M^{2p}/n^{p-1}$ is at most $(2p\alpha^2)^p w$, noting
that $M=0$ whenever $n=0$ (taking $0/0=0$). Hence at each query time
$\E_d[M^{2p}/n^{p-1}]\le(2p\alpha^2)^p\E_d[n]$.

We sum over all queries and even-depth nonleaves, writing
$\delta\defeq|\pi_v^+-\pi_v^-|$; after termination we keep $M,n$
fixed and take $\delta=0$ up to time $Q$. By~\eqref{eq:mat-var},
$\sum\delta n\le\sum wh\le KT$, whereas $\sum n\le mQT$ since each
query has $m$ such ancestors. Using H\"older's inequality and
$\delta\le1$,
\[
 \E_d\left[\sum \delta M^2\right]
 \le \left(\E_d\left[\sum \delta n\right]\right)^{1-1/p}
      \left(\E_d\left[\sum M^{2p}/n^{p-1}\right]\right)^{1/p}
 \le 2p\alpha^2 K^{1-1/p}(mQ)^{1/p}\E_d[T].
\]

\begin{proof}[Proof of Lemma~\ref{lem:mat-aff}]
Summing the telescoping identity over internal prefixes bounds
$H^2(P_0,P_1)/2$ by the answer and share-change losses. Since
$(mQ)^{1/p}\le\mathrm e$ and $p=O(K)$ (as $m\le Q$), the
share-change loss in~\eqref{eq:mat-share-cost} sums to
$O(\alpha^2 K^2)\sum_d\E_d[T]$, as does the answer loss. Finally,
$\alpha=O(\ell^2/\sqrt m)$ and $K=O(\ell^2)$ give
$\alpha^2 K^2=O(\ell^8/m)$.
\end{proof}
\end{document}